\RequirePackage{fix-cm}
\PassOptionsToPackage{numbers,sort&compress}{natbib}
\documentclass[twocolumn,natbib,epjc3]{svjour3}

\usepackage[utf8]{inputenc}
\usepackage{amsmath}
\IfFileExists{newtxmath.sty}{\usepackage{newtxtext,newtxmath}}{\usepackage{txfonts}}
\usepackage{bm}
\usepackage{graphicx}
\usepackage[dvipsnames]{xcolor}
\usepackage{xspace}
\usepackage{booktabs}
\usepackage{array}

\usepackage[utf8]{inputenc}
\usepackage[T1]{fontenc}
\usepackage[caption=false]{subfig}
\usepackage{cuted}
\usepackage[hidelinks]{hyperref}
\hypersetup{
  colorlinks,
  linkcolor={blue!50!black},
  citecolor={blue!50!black},
  urlcolor={blue!80!black}
}
\setcitestyle{numbers,square,sort&compress,comma}
\newcommand{\ce}[1]{Eq.~(\ref{#1})}
\newcommand{\cf}[1]{Fig.~\ref{#1}}
\newcommand{\ct}[1]{Table~\ref{#1}}

\DeclareMathAlphabet{\pazocal}{OMS}{zplm}{m}{n}
\newcommand{\Q}{\ensuremath{\pazocal{Q}}}
\newcommand{\QQ}{\ensuremath{Q\bar{Q}}}
\newcommand{\jpsi}{\ensuremath{J/\psi}\xspace}
\newcommand{\psip}{\ensuremath{\psi(2S)}\xspace}
\newcommand{\alphas}{\ensuremath{\alpha_s}}
\newcommand{\aem}{\ensuremath{\alpha}}
\newcommand{\xB}{x_{\scriptscriptstyle B}}
\newcommand{\sT}{{\scriptscriptstyle T}}
\newcommand{\PQT}{\mathbf{P}_{\Q\sT}}

\newcommand{\bT}{\mathbf{b}_\sT}
\newcommand{\kT}{\mathbf{k}_\sT}
\newcommand{\rmd}{\mathrm{d}}
\newcommand{\nn}{\nonumber}
\newcommand{\LQCD}{\Lambda_{\rm QCD}}

\newcommand{\Op}{\mathcal{O}}
\newcommand{\LDME}[2]{\ensuremath{\langle\mathcal{O}^{#1}[#2]\rangle}}

\newcommand{\Wl}{\mathcal{W}}
\newcommand{\Yl}{\mathcal{Y}}
\newcommand{\MN}{\mathcal{N}}
\newcommand{\MQ}{\mathcal{D}}
\newcommand{\sandwich}[3]{\left\langle #1 \right| #2 \left| #3 \right\rangle}
\newcommand{\threeSone}[1]{{}^3S_1^{[#1]}}
\newcommand{\oneSzero}[1]{{}^1S_0^{[#1]}}
\newcommand{\threePJ}[1]{{}^3P_J^{[#1]}}

\newcommand{\mgshort}{{\tt MG5\_aMC}\xspace}
\newcommand{\madgraph}{{\tt MadGraph5\_aMC@NLO}\xspace}
\newcommand{\pythia}{{\tt Pythia}\xspace}
\newcommand{\pythiaversion}{{\tt Pythia}~v8.3.17\xspace}

\journalname{Eur. Phys. J. C}

\makeatletter
\newcommand\apptoc{%
  \renewcommand*\l@section{\@dottedtocline{1}{0pt}{5.6em}}%
  \renewcommand*\l@subsection{\@dottedtocline{2}{1.5em}{6.6em}}}
\makeatother

\begin{document}

\title{Is low-$p_T$, high-$z$ quarkonium leptoproduction sensitive to TMDs or to GPDs?}

\author{Chris~A.~Flett\thanksref{e1,addr1}
  \and Jean-Philippe~Lansberg\thanksref{e2,addr2}
  \and Luca~Maxia\thanksref{e3,addr3}
  \and Cristian~Pisano\thanksref{e4,addr4,addr5}
  \and Samuel~F. Romera\thanksref{e5,addr6}
  \and Pieter~Taels\thanksref{e6,addr4,addr7}
  \and Charlotte~Van~Hulse\thanksref{e7,addr8}
}

\thankstext{e1}{e-mail: christopher.flett@uclouvain.be}
\thankstext{e2}{e-mail: jean-philippe.lansberg@in2p3.fr}
\thankstext{e3}{e-mail: maxia@lpthe.jussieu.fr}
\thankstext{e4}{e-mail: cristian.pisano@unica.it}
\thankstext{e5}{e-mail: samuel.fernandez@ehu.eus}
\thankstext{e6}{e-mail: pieter.taels@uantwerpen.be}
\thankstext{e7}{e-mail: charlotte.barbara.van.hulse@cern.ch}

\institute{Centre for Cosmology, Particle Physics and Phenomenology (CP3), Universit\'e Catholique de Louvain, Chemin du Cyclotron, Louvain-la-Neuve, B-1348, Belgium\label{addr1}
  \and Universit\'e Paris-Saclay, CNRS, IJCLab, 91405 Orsay, France\label{addr2}
  \and Laboratoire de Physique Th\'eorique et Hautes Energies (LPTHE), UMR 7589, Sorbonne Universit\'e et CNRS, 4 place Jussieu, 75252 Paris Cedex 05, France\label{addr3}
  \and Dipartimento di Fisica, Universit\`a di Cagliari, Cittadella Universitaria, I-09042 Monserrato (CA), Italy\label{addr4}
  \and INFN, Sezione di Cagliari, Cittadella Universitaria, I-09042 Monserrato (CA), Italy\label{addr5}
  \and Department of Physics and EHU Quantum Center, University of the Basque Country EHU, 48940 Leioa, Spain\label{addr6}
  \and Departement fysica, Universiteit Antwerpen, Groenenborgerlaan 171, 2020 Antwerpen, Belgium\label{addr7}
  \and Inter-University Institute for High Energies (IIHE) -- VUB, Pleinlaan 2, 1050 Brussel, Belgium\label{addr8}
}

\date{Received: date / Accepted: date}

\maketitle
\setcounter{tocdepth}{1}%
\tableofcontents
\begin{abstract}
In several recent works, ``semi-inclusive'' $J/\psi$ {lepto}production at low transverse momentum has been proposed as the {gluon analogue of light-hadron semi-inclusive deep-inelastic scattering (SIDIS), which is the reference process for quark TMDs.}
Such an extraction would, however, have to be carried out at high $z$, where the very large quasi-exclusive signal is located, whose exclusive part, with an intact nucleon, is sensitive to gluon GPDs. We discuss how both can be disentangled via their $Q^2$ spectrum, polarisation analyses or exclusivity cuts, and whether a joint theory description can be envisioned. We also review the terminology used for these reactions in the experimental and theoretical literature.
\end{abstract}

\section{Introduction}
\label{sec:intro}

Leptoproduction of heavy quarkonia provides a theoretically rich setting in which different descriptions of the nucleon structure can be explored. It can be studied in different kinematic regimes in terms of collinear parton distribution functions (PDFs), transverse-momentum-dependent parton distribution functions (TMD PDFs, or TMDs for short), or generalised parton distributions (GPDs). Understanding the relation between these descriptions, and the kinematic domains in which each is applicable, is particularly important for quarkonium production at low $p_T$. In this kinematic region, different production mechanisms compete, denoted in the literature by different terms (elastic, diffractive, exclusive, inclusive, ...) which carry different meanings in different communities. We will use the term \emph{quasi-exclusive} to denote reactions where the target side is the nucleon or a low-mass excitation of it (thus including proton dissociation). In contrast, \emph{semi-inclusive} reactions are those in which a heavy hadronic system is produced whose mass grows with the photon--nucleon centre-of-mass energy. Exclusive reactions are a subset of the quasi-exclusive ones, in which the nucleon stays intact. Only they can be described in terms of GPDs. When the nucleon dissociates into a resonance or another low-mass state that is experimentally identified, the formalism of transition GPDs is applicable. For semi-inclusive reactions, TMD factorisation is the relevant framework when the transverse momentum of the quarkonium state is measured. When no such measurement is made, collinear factorisation in terms of PDFs is the appropriate formalism.

The possibility of using low-$p_T$ quarkonium leptoproduction to probe gluon TMDs was proposed in Refs.~\cite{Mukherjee:2016qxa,Bacchetta:2018ivt}. The motivation is in part the apparent analogy with (light-hadron) semi-inclusive deep-inelastic scattering (SIDIS) at small $p_T$, one of the standard processes used to extract quark TMDs.\footnote{In this work, we always use SIDIS to refer to the leptoproduction of \emph{light} hadrons.} Quarkonium production, nevertheless, differs from SIDIS in several important respects.
In SIDIS, the outgoing {(light)} quark loses energy and momentum through collinear gluon emissions, encoded in the TMD fragmentation function (FF) of the light hadron. {In quarkonium production, the hadronisation of the heavy-quark pair into a bound state involves only soft radiation which, unlike collinear radiation, takes away only a small fraction of the energy. This hadronisation mechanism is encoded in long-distance matrix elements (LDMEs), or in TMD shape functions (TMD ShFs), which generalise the LDMEs to low transverse momenta.}%

\begin{figure}[hbt!]
  \centering
  \subfloat[]{\includegraphics[width=0.49\linewidth]{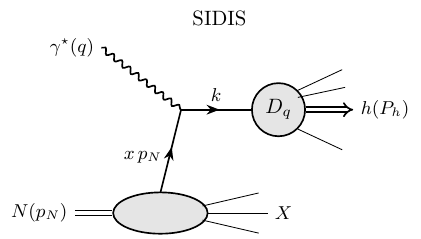}}\hfill
  \subfloat[]{\includegraphics[width=0.49\linewidth]{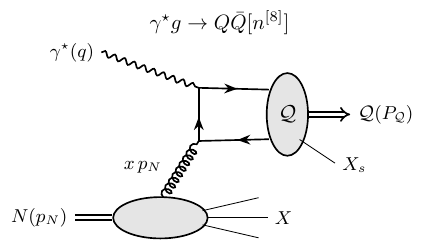}}\\
  \subfloat[]{\includegraphics[width=0.49\linewidth]{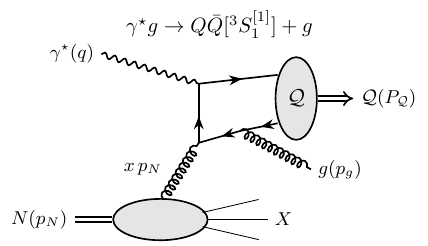}}\hfill
  \subfloat[]{\includegraphics[width=0.49\linewidth]{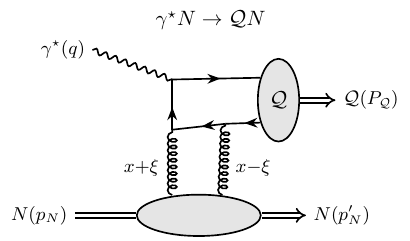}}
  \caption{{Representative diagrams for (a) light-hadron SIDIS and the heavy-quarkonium leptoproduction mechanisms discussed in this work: (b) colour-octet $\gamma^*g\to\QQ[n^{[8]}]$ at $\alpha\alphas v^{3,4}$ with $n^{[8]}=\oneSzero{8},\threePJ{8}$, (c) colour-singlet $\gamma^*g\to\QQ[\threeSone{1}]+g$ at $\alpha\alphas^2 v^0$ and (d) $\gamma^* N\to\QQ[\threeSone{1}] N$ at $\alpha\alphas^2 v^{0}$.
  The leptonic part common to all the graphs is not shown.}}

  \label{fig:sidisvscojpsi}
\end{figure}

The difference in hadronisation mechanisms has an important consequence for the variable $z$ (see~\ce{eq:zdef}), which measures the fraction of the virtual-photon energy carried by the observed hadron in the proton rest frame. At the \emph{partonic} level and at leading twist, both SIDIS and the expected dominant mechanism for quarkonium leptoproduction in~\cite{Fleming:1997fq,Mukherjee:2016qxa,Bacchetta:2018ivt}  are $2\to1$ processes (see \cf{fig:sidisvscojpsi}a,b), implying $z\simeq1$ up to small mass corrections.
At the \emph{hadronic} level, however, the typical values of $z$ differ drastically between the two processes. In SIDIS, the soft-collinear radiation and the subsequent energy loss of the quark set $z=\tilde z$, where $\tilde z$ is the momentum fraction of the quark inherited by the light hadron, i.e., the argument of the TMD fragmentation function $D_1^q(\tilde z,p_T^2;\mu)$ with which the partonic cross section is convolved. In quarkonium production, on the other hand, the energy lost during hadronisation is small, of the order of the typical energy $m_Q v^2$ of soft gluons.
Here, $v$ is the relative velocity of the heavy quarks (of mass $m_Q$) in the quarkonium rest frame, with $v^2\!\simeq\!0.3$ for charmonium and $v^2\!\simeq\!0.1$ for bottomonium. As a result, $z\!\simeq\!1\!-\!\mathcal{O}(v^2)$.

A second important difference between SIDIS and quarkonium leptoproduction is specific to vector quarkonia, for which the quasi-exclusive (elastic and proton-dissociative) cross sections are very large and concentrated in the same region of high $z$ and small transverse momentum. In SIDIS, most analyses avoid this region of phase space by selecting the current-fragmentation region $0.2\!\lesssim\! z\!\lesssim\!0.7$--$0.8$, which still contains a sizeable part of the cross section. Applying the same cut to quarkonium leptoproduction would arguably remove the bulk of the TMD signal.

The overlap between the quasi-exclusive and semi-inclusive contributions raises several questions concerning the separation of the production mechanisms.
\begin{enumerate}
\item What does $1-\mathcal{O}(v^2)$ mean in terms of actual values of $z$, i.e., over which range in $z$ should TMD factorisation apply? Conversely, over which range do the quasi-exclusive reactions contribute?
\item Can the semi-inclusive and quasi-exclusive contributions be disentangled experimentally, through their $Q^2$ dependence, the quarkonium polarisation or exclusivity cuts? Or does the quasi-exclusive contribution dominate the relevant kinematic region?
\item Since TMD factorisation is formulated for an inclusive final state, is the quasi-exclusive contribution separate, or is it already contained, after the inclusive sum over final states, in the TMD description? This question is related to the broader connection between partonic and hadronic descriptions of inclusive observables, as illustrated by Bloom--Gilman duality in inclusive electron-proton scattering~\cite{Bloom:1970xb}.\footnote{In the region of large $\xB$ and relatively small $Q^2$, the description of DIS in terms of PDFs gives, on average, the same result as a form-factor description summing over hadronic resonances such as $\Delta$ baryons. This is remarkable since collinear factorisation is, formally, defined in the Bjorken limit $Q^2\to\infty$, where it is not conceivable that the proton does not break up.}
\end{enumerate}

The purpose of this work is to investigate these issues within a common description of quarkonium leptoproduction. We study the kinematic regions associated with the PDF, TMD and GPD descriptions, examine their respective $z$, transverse-momentum and $Q^2$ dependences, and quantify the additional contributions that can obscure a clean separation of the quasi-exclusive and semi-inclusive contributions.

{It is important to note that, whenever the quarkonium mass can be neglected with respect to the virtuality, the differences between light-hadron SIDIS and heavy-quarkonium leptoproduction cease to exist. Indeed, the production channels of leading power in $1/Q^2$ are then those in which the quarkonium is produced by the fragmentation of a light quark or of a charm quark (\cf{fig:frag}). The light-hadron fragmentation function (FF) is then simply replaced by $D_{q\to\Q}$ or $D_{c\to\Q}$, and the process is sensitive to the corresponding \emph{quark} PDFs and TMDs. According to the evaluation of Ref.~\cite{Copeland:2023qed}, which however neglects evolution effects, the fragmentation of a light quark into a $\threeSone{8}$ state only becomes larger than colour-octet (CO) and colour-singlet (CS) photon-gluon fusion for $Q^2\gtrsim100$~GeV$^2$ and at large $\xB$.}
{This kinematic region, $Q^2\gtrsim100$~GeV$^2$, lies outside the range in which the EIC is expected to collect enough events to measure the $P_{\Q T}$-differential distributions needed to study TMDs: with 10~fb$^{-1}$, fewer than one event is expected above $Q^2=100$~GeV$^2$ (see Sec.~\ref{sec:q2_eic}). We therefore do not consider the fragmentation channels further.
}

The paper is organised as follows. After introducing the kinematics (Sec.~\ref{sec:kinematics}), we review in Sec.~\ref{sec:terminology} the terminology used in the experimental and theoretical literature, and define the quasi-exclusive and semi-inclusive classes used throughout. We then write the hadronic tensor in the four factorisation formalisms in a common notation and spell out what each says about the $z$ dependence (Sec.~\ref{sec:factorisation}). The range in $z$ over which each formalism applies is discussed in Sec.~\ref{sec:z}, on the basis of earlier endpoint-resummation studies, of a Monte Carlo simulation, and of the feed-down and target effects that smear the exclusive signal. The existing measurements at high $z$ are reviewed in Sec.~\ref{sec:experiment}. The $Q^2$ dependence is discussed in Sec.~\ref{sec:q2_pol}, the polarisation of the semi-inclusive CO and exclusive contributions are compared in Sec.~\ref{sec:polarisation} and a discussion on azimuthal modulations is in Sec.~\ref{sec:azimuthal}. We conclude in Sec.~\ref{sec:conclusions}. The parametrisation of the nucleon matrix elements is recalled in \ref{sec:param}, kinematic derivations are collected in \ref{sec:kin_tmc} and \ref{sec:excl_z}.

\section{Kinematics}
\label{sec:kinematics}

We consider the leptoproduction of a quarkonium state $\Q$ off a nucleon $N$,
\begin{equation}
\ell(l)+N(p_N)\to\ell(l')+\Q(P_\Q)+X(p_X)\;.
\label{eq:process}
\end{equation}
We define $q=l-l'$, the momentum of the exchanged virtual photon, and $Q^2\equiv-q^2$, its virtuality. The other relevant kinematic variables are the masses $M_N$ and $M_\Q$, the photon-nucleon invariant mass squared $W^2\equiv(p_N+q)^2$, the energy fraction
\begin{equation}
z\equiv\frac{p_N\cdot P_\Q}{p_N\cdot q}\;,
\label{eq:zdef}
\end{equation}
and the quarkonium transverse momentum $\PQT$. $X$ stands for all the final-state hadrons other than the quarkonium.\footnote{{As regards feed-down, ``quarkonium'' refers to the directly produced parent state, unless stated otherwise.}} Its momentum, $p_X\!=\!p_N\!+\!q\!-\!P_\Q$, and the square of its invariant mass $M_X^2\!\equiv\! p_X^2$, are fixed by the scattered lepton and the quarkonium, whether or not $X$ is detected.

Finally, although not strictly necessary, introducing Bjorken $x$:
\begin{equation}
\xB\equiv\frac{Q^2}{2p_N\cdot q}=\frac{Q^2}{W^2+Q^2-M_N^2}\;,
\label{eq:def_Bjorkenx}
\end{equation}
allows for more compact expressions.

We choose a frame in which $p_N$ and $q$ have no transverse components. With two light-cone vectors $n^\mu$ and $\bar n^\mu$, normalised as $n\cdot\bar n=1$, we perform the Sudakov decomposition
\begin{equation}
\begin{aligned}
p_N^{\mu} & =p_N^{+}n^{\mu}+\frac{M_{N}^2}{2p_N^{+}}\bar{n}^{\mu}\;,\\
q^{\mu} & =-x_N\,p_N^{+}n^{\mu}+\frac{Q^{2}}{2x_N\,p_N^{+}}\bar{n}^{\mu}\;,\\
P^{\mu}_{\Q} & =\frac{M^{2}_{\Q\sT}}{2P^{-}_{\Q}}n^{\mu}+P^{-}_{\Q}\bar{n}^{\mu}+P^{\mu}_{\Q\sT}\;,
\end{aligned}
\label{eq:momenta}
\end{equation}
where $M_{\Q\sT}\equiv \sqrt{M_\Q^2+\PQT^2}$ is the quarkonium transverse mass. Here, $x_N=2\xB/(1+\sqrt{1+\gamma^2})$ is the Nachtmann variable, with $\gamma^2\equiv4M_N^2\xB^2/Q^2$. It equals $\xB$ up to target-mass corrections of relative order $\gamma^2$; exact relations are given in \ref{sec:kin_tmc}.\footnote{{It should not be confused with the momentum fraction $x$ of the parton, which is introduced in Sec.~\ref{sec:factorisation} and is in general larger, see \ce{eq:LO21}.}}

{The mass of $X$ squared, $M_X^2=(p_N+q-P_\Q)^2$, is fixed by $W$, $z$ and $\PQT$. At large $W$, i.e., for $W^2\gg M_{\Q\sT}^2/z$, we find the simple relation:
\begin{equation}
1-z\simeq\frac{\big(M_X^2-M_N^2\big)+\PQT^2}{W^2}\;.
\label{eq:zMX}
\end{equation}
The exact expression is given in \ref{sec:kin_tmc}. Eq.~\eqref{eq:zMX} underlies most of the discussion of Secs.~\ref{sec:factorisation} and~\ref{sec:z}. {Throughout this paper, we adopt a classification based on $M_X$, in which \ce{eq:zMX} plays an important role.} Indeed, in \emph{quasi-exclusive} production, $X$ is the nucleon or one of its low-mass excitations, and $M_X^2$ stays of the order of the squared masses of the nucleon resonances, independently of $W$, so that:
\begin{equation}
1-z=\mathcal{O}\Big(\frac{1}{W^2}\Big)\;.
\label{eq:quasiexclusive}
\end{equation}
Exclusive reactions are the special case $X\!=\!N$, for which $M_X\!=\!M_N$.
In \emph{semi-inclusive} production, on the other hand, $M_X$ grows with $W$ at fixed $z$, such that:
\begin{equation}
M_X^2\simeq W^2(1-z)\;.
\label{eq:semiinclusive}
\end{equation}
Since $M_X\geq M_N$, both terms in the numerator of \ce{eq:zMX} are positive or zero. The endpoint $z\!=\!1$ is therefore reached only if both vanish, i.e., if the nucleon does not break up and the quarkonium carries no transverse momentum (see Eq.~\eqref{eq:zexcl} for the exact relation in the exclusive case). However, despite the fact that $z$ is often called the ``elasticity'', a value of $z$ close but not equal to unity does not distinguish between quasi-exclusive and semi-inclusive production. Indeed, at large $W$, Eq.~\eqref{eq:semiinclusive} gives $z$ close to one whenever $M_X^2\ll W^2$, even for $M_X$ far above the masses of the nucleon resonances.}

In the approximation of single virtual-photon exchange, and {after integration over the azimuthal angle of the outgoing lepton\footnote{{This integration is over the orientation of the whole event around the beam axis. The azimuthal angle $\phi$ of the lepton plane relative to the plane of the virtual photon and the $\Q$, in a frame where $q$ and $p_N$ are collinear, is not integrated over: $L_{\mu\nu}W^{\mu\nu}$ contains terms in $\cos\phi$ and $\cos2\phi$~\cite{Korner:1982fm}. They only drop out after integration over $\phi$ if the cuts do not depend on $\phi$, i.e., if they are defined in such a frame. If the transverse momentum or the rapidity of the $\Q$ is cut on in the laboratory frame, they do not, and keeping only the transverse- and longitudinal-photon contributions gives wrong results~\cite{Zhang:2017dia,Sun:2017nly}.}}}, the differential cross section reads:
\begin{equation}
\frac{\rmd\sigma}{\rmd W\,\rmd Q\,\rmd z\,\rmd^2\PQT}
=\frac{2\pi\aem^2\,W}{z\,Q^3\,(s-M_N^2)^2}\,L_{\mu\nu}W^{\mu\nu}\;,
\label{eq:xsec}
\end{equation}
where $s\equiv(p_N+l)^2$, $L_{\mu\nu}=2\,(l_\mu l'_\nu+l'_\mu l_\nu-g_{\mu\nu}\,l\cdot l')$ is the leptonic tensor and $W^{\mu\nu}$ the hadronic tensor. The latter contains the complete information on the transition from the initial nucleon to the quarkonium $\Q$ and the remaining final state $X$~\cite{Boglione:2019nwk}:
\begin{align}
W^{\mu\nu} & =
\sum_X
\int\!\frac{\rmd^3\mathbf{p}_X}{(2\pi)^3\,2E_X}
\delta^{(4)}(p_N+q-P_\Q-p_X)
\nn\\
& \phantom{=}\times
\sandwich{N}{J^{\mu\dagger}(0)}{\Q,X}
\sandwich{\Q,X}{J^\nu(0)}{N}\;.
\label{eq:hadronictensor}
\end{align}
The electromagnetic current $J$ has mass dimension 3, and all asymptotic states
are normalised relativistically, so that $[W^{\mu\nu}]=-2$ as required by
Eq.~\eqref{eq:xsec}.

The four factorisation formalisms considered in this work are different approximations of this single object. They differ by the final states $X$ they retain, and by the components of the parton and soft-radiation momenta they resolve. This is the subject of
Sec.~\ref{sec:factorisation}.

\section{Terminology: a critical review}
\label{sec:terminology}
The reactions discussed in this paper are labelled in the literature in at least five different ways: as elastic or inelastic, as diffractive or non-diffractive, as exclusive or inclusive, as having an ``elasticity'' $z$ close to or away from unity, and finally as colour singlet or colour octet. These labels are not interchangeable. They refer, respectively, to whether the target remains intact, to the quantum numbers exchanged in the $t$ channel, to whether the final state is fully determined, to the value of a kinematic variable, and to the colour of the heavy-quark pair. Moreover, the same term is often used with different meanings by different communities; Table~\ref{tab:terminology}  of \ref{sec:terminology_table} collects the usages found in the works we rely on. In this section, we explain why none of these distinctions is the one we need. We use instead the terms \emph{quasi-exclusive} and \emph{semi-inclusive}, defined by the mass $M_X$ of the hadronic system produced together with the quarkonium.

\subsection{A reaction with $z$ close to unity is not necessarily elastic}
\label{sec:term_z}

{The energy fraction $z$, \ce{eq:zdef}, has no settled name in the literature.
H1 calls it the ``elasticity''~\cite{H1:1996kyo,H1:1999ujo,H1:2010udv}, or the ``elasticity parameter''~\cite{H1:1994nbr}, like NMC~\cite{NewMuonNMC:1990trn}, and so do several theory papers~\cite{Flore:2020jau,Lansberg:2023kzf} and the recent community review on the physics case for quarkonium studies at the EIC~\cite{Boer:2024ylx}, which keeps ``inelasticity'' for $y$, in line with the DIS convention.
ZEUS instead calls $z$ the ``inelasticity''~\cite{ZEUS:1997wrc,ZEUS:2005gxx,ZEUS:2012qog}, as do the NLO colour-singlet study of Ref.~\cite{Artoisenet:2009xh} and the global NLO NRQCD analysis of Ref.~\cite{Butenschoen:2011yh}, and Ref.~\cite{Jung:1993cd} introduces $z$ ``to describe the inelasticity'' of the process.
The same authors may even use both names: in two papers of the same year, Zhang and Sun call $z$ the ``elasticity coefficient''~\cite{Zhang:2017dia} and the ``inelasticity coefficient''~\cite{Sun:2017nly,Sun:2017wxk}.
Elsewhere, $z$ is simply described as the fraction of the photon energy taken by the quarkonium, in the early leptoproduction calculations~\cite{Korner:1982fm,Baier:1981zz,Merabet:1994sm} as in the first complete NLO NRQCD calculation of photoproduction~\cite{Butenschoen:2009zy}; Ref.~\cite{Chang:2009uj} calls it the ``energy fraction'', and Kr\"amer's review the ``$J/\psi$ energy variable'', the ``scaling variable'' and, once, the ``inelasticity''~\cite{Kramer:2001hh}.
In the older literature, the inelasticity is moreover a property of the event rather than a variable: Baier and R\"uckl select small $z$ to ensure ``large inelasticity''~\cite{Baier:1981zz}, and Merabet et al.\ distinguish experiments in which ``the inelasticity of the events is decided by the presence of other particle tracks''~\cite{Merabet:1994sm}.}

Whatever the label, the underlying idea is the same: $z\simeq1$ is taken to identify elastic events.
For example, Ref.~\cite{Cacciari:1996dg} refers to the $z\!\to\!1$ region as
``elastic-diffractive'' and removes it by restricting the analysis to
``the inelastic domain'' $z\!\le\!0.9$ and $|\PQT|\!\geq\!1$~GeV.
At fixed-target energies, this was indeed a working definition: the EMC
collaboration called the events with $z\geq0.95$ ``diffractive''~\cite{EuropeanMuon:1982fow}. Some experiments defined an event as ``elastic'' whenever $z\geq0.95$, others by a cut on the visible hadronic energy (see Ref.~\cite{Jung:1993cd}). In both cases, ``elastic'' samples did, in fact, also contain inelastic events.

The kinematics shows why the identification of $z\simeq1$ with elastic events fails, and why the failure worsens as the energy grows. By \ce{eq:zMX}, the shift of $z$ away from unity caused by a system $X$ of given mass is suppressed by $1/W^2$. In photoproduction at $W=100$~GeV and $\PQT^2\simeq0.2$~GeV$^2$, which is then also the momentum transfer $|t|$ to the nucleon, an intact proton, an $N(1440)$ resonance or a system of mass $2$~GeV give $1-z\simeq2\times10^{-5}$, $1.4\times10^{-4}$ and $3\times10^{-4}$, respectively. {Shifts of the size $\mathcal{O}(10^{-4})$} are far below any experimental resolution. At collider energies, $z\simeq1$ therefore does not distinguish elastic from low-mass dissociative production. Only at low $W$ is the shift large enough to be seen: at $W\simeq15$~GeV, $M_X=3$--$5$~GeV gives $1-z\simeq0.04$--$0.1$, which is why target-dissociative events at fixed-target energies were found at $0.9\!<z\!<1$~\cite{Jung:1993cd}. Conversely, $z$ well below unity does not imply an inelastic reaction: in exclusive $\psip$ production followed by $\psip\to\jpsi\pi\pi$, where $X$ consists of the intact proton and the two pions, one finds $0.72\lesssim z\lesssim0.98$ (\ref{sec:excl_z}). Finally, \ce{eq:semiinclusive} shows that, at large $W$, semi-inclusive production also approaches $z=1$ whenever $M_X^2\ll W^2$. {These observations have a common origin. Up to target-mass corrections, $1-z=\sum_h p_h^-/q^-$, where the sum runs over the hadrons in $X$. A hadron of transverse mass $m_{h\sT}$, at a rapidity distance $\Delta y_h$ from the quarkonium in the direction of the nucleon, contributes a term of order $(m_{h\sT}/M_\Q)\,e^{-\Delta y_h}$. This is about $0.1$ for a pion next to the $\jpsi$, but only of order $m_{h\sT}M_N/W^2$, i.e., less than $10^{-3}$ for $W\geq30$~GeV, for a hadron at the rapidity of the nucleon. The variable $z$, like $M_X$, thus measures how far $X$ extends in rapidity towards the quarkonium, and not whether the nucleon stays intact.}

The same cut in $z$ is, moreover, used for opposite purposes. {Most HERA ``inelastic'' analyses impose $z<0.9$ to remove ``diffractive'' events~\cite{ZEUS:1997wrc,H1:2002voc,H1:2002xeb,ZEUS:2005gxx,H1:2010udv,ZEUS:2012qog} (Table~\ref{tab:data}),} whereas the TMD study of Ref.~\cite{Bacchetta:2018ivt} proposes $z\geq0.9$ to suppress the colour-singlet contribution with respect to the CO one. The region selected for a TMD analysis is thus precisely the one that the experiments discarded as ``diffractive''.

We therefore call $z$ the energy fraction of the quarkonium, and use it as a kinematic variable only. By \ce{eq:zMX}, it is a proxy for the mass of $X$ in units of $W^2$, not for the nature of the final state.

\subsection{Diffraction}
\label{sec:term_diff}
Two definitions of diffraction are commonly used~\cite{Barone:2002cv}. According to the first, diffraction is the contribution that dominates, at asymptotically high energies, the reactions in which no quantum numbers are exchanged between the colliding particles. These are elastic scattering and the reactions in which one or both of the colliding particles dissociate into a system carrying their quantum numbers. At finite energies, such reactions also receive contributions that decrease with energy, such as the exchange of meson Regge trajectories, which are not called diffractive. The second, operational, definition, which Ref.~\cite{Barone:2002cv} attributes to Bjorken~\cite{Bjorken:1992er}, requires a large rapidity gap in the final state that is not exponentially suppressed. In Regge theory, both definitions amount to identifying diffraction with Pomeron exchange, as long as the Pomeron is the only exchange whose contribution does not decrease with energy. If there is a second one, the two definitions can disagree, as in the exclusive photoproduction of a $C$-even quarkonium.\footnote{The candidate is the odderon, the $C\!=\!P\!=\!-1$ partner of the Pomeron~\cite{Ewerz:2003xi}, for which evidence has been reported in elastic $pp$ and $p\bar p$ scattering~\cite{D0:2020tig}. Its intercept has not been measured; in perturbative QCD, it is equal or close to one~\cite{Ewerz:2003xi}. If so, its exchange in $\gamma p\to\eta_c\,p$ leaves a rapidity gap that is not exponentially suppressed, and is diffractive according to the second definition. It is not according to the first, since the $\eta_c$ does not carry the quantum numbers of the photon~\cite{Ma:2003py,Benic:2023ybl}. For $\gamma^{(*)}p\to\jpsi\,p$, $C$-parity conservation requires a $C$-even exchange, so that this ambiguity does not affect the reactions considered here.} Both definitions are theory-laden~\cite{Barone:2002cv}: separating diffractive from non-diffractive contributions requires theoretical input and holds only asymptotically. Neither, therefore, provides a criterion that can be applied to an individual event. {In particular, according to Bjorken's definition,  an event featuring a large rapidity gap does not mean that it is a diffractive event.}

In quarkonium leptoproduction, the word ``diffractive'' has acquired further meanings. It denotes (i) the events at $z\!\geq\!0.95$~\cite{EuropeanMuon:1982fow}; (ii) the events that are meant to be removed by a cut $z\!<\!0.9$, by a minimum track multiplicity, or by a minimum energy in the forward direction (Table~\ref{tab:data}); (iii) the production of a low-mass hadronic system, $M_N\!<\!M_X\!\lesssim\!3$--$5$~GeV, as distinct from elastic production~\cite{Jung:1993cd}; and (iv) the exclusive reaction $\ell N\to \ell \Q N$ itself~\cite{Brodsky:1994kf}, or the class of reactions to which it belongs~\cite{Flett:2021ghh}. In NRQCD and TMD studies, diffractive production is identified by its rapidity gap, which is absent in CO production. It is treated there as a background, to be suppressed by selecting large $Q^2$~\cite{Fleming:1997fq,Bacchetta:2018ivt}. The endpoint resummation of Ref.~\cite{Fleming:2006cd} takes the opposite view: it assumes that the diffractive contribution is part of the sum over final states, so that its result should be compared with data from which this contribution has not been removed.

None of these usages coincides with the distinction we need. First, according to both definitions, diffraction includes photon dissociation, $\gamma^*N\to(\Q+X_\gamma)\,N$, in which the quarkonium is accompanied by hadrons in the photon hemisphere. Such events have a gap, but their system $X$ is heavy, {and they are not described by GPDs but in terms of the partonic content of the Pomeron~\cite{Ingelman:1984ns,Berger:1986iu}, i.e., of diffractive parton distributions~\cite{Berera:1995fj,Collins:1997sr,H1:2006zyl}, as was done for $\jpsi$ production in Ref.~\cite{Jung:1993cd}.} Second, the first definition is asymptotic.
{At low energies, both the notions of ``large rapidity gaps'' or of ``contributions dominating at asymptotically large energies'' are unnatural. As such,
the exclusive reaction $\ell N\to \ell \Q N$ described in terms of gluon GPDs, akin to a pomeron exchange, but also quark GPDs at higher orders~\cite{Chen:2019uit,Flett:2021ghh,Flett:2025chf}
cannot be referred to as ``diffractive'' whereas the exchange is colourless and the nucleon remains intact. }

Third, a gap is a property of the final state, not of the production mechanism. On the one hand, soft colour interactions after the hard scattering, which change the colour state of the partons, were proposed as the origin of the rapidity gaps observed in DIS, without Pomeron exchange~\cite{Edin:1995gi,Edin:1996mw}.\footnote{{The same model was applied to quarkonium production~\cite{Edin:1997zb} at large transverse momentum, and compared with the ``inclusive'' $\jpsi$ data of H1~\cite{H1:1999ujo}. There, the colour exchange serves to turn the heavy-quark pair into a colour singlet, as in the colour-evaporation model, not to produce a gap (see Ref.~\cite{Lansberg:2006dh} for a review).}} On the other hand, interactions between the spectators can fill the gap of a diffractive event~\cite{Bjorken:1992er,Barone:2002cv}. We therefore use ``diffractive'' only when reporting the selections of the experiments, in quotation marks.

\subsection{Exclusive and inclusive}
\label{sec:term_excl}
In the $S$-matrix sense~\cite{Barone:2002cv}, a reaction is exclusive when its complete final state is specified, and inclusive when the final state is summed over. In this sense, $\ell N\to \ell \Q X$ is exclusive for any given $X$. As in the GPD literature, we use the word in a narrower sense, for the channel in which the nucleon stays intact, $X=N$. Exclusive and inclusive are not alternatives. The exclusive channel is one term of the sum over $X$ in the hadronic tensor, \ce{eq:hadronictensor}, and an inclusive cross section contains the exclusive one by construction. Speaking of an ``inclusive'' and an ``exclusive'' contribution, as is common, implies a subtraction that is usually left unspecified.

This subtraction is handled differently by different communities. In the case of quarkonium leptoproduction, the experiments remove the exclusive channel, together with low-mass target dissociation, by a cut in $z$ or by a selection on the final state (Sec.~\ref{sec:experiment}). On the theory side, Ref.~\cite{Jung:1993cd} treats the two differently: low-mass target dissociation is taken to be already contained in the inclusive calculation, whereas the exclusive channel, there called ``elastic'', is added to it separately. Ref.~\cite{Fleming:2006cd} notes that its endpoint resummation of the inclusive cross section, which sums over the soft radiation, ceases to be valid when $M_\Q(1-z)\sim\LQCD$, where ``the cross section is dominated by exclusive final states''. This refers to the hadrons that accompany the quarkonium, not to the exclusive channel $X=N$: at collider energies, $M_X$ is still large in this region. The TMD studies of Refs.~\cite{Mukherjee:2016qxa,Bacchetta:2018ivt,Copeland:2023qed,Echevarria:2024idp} do not discuss the exclusive channel, apart from the mention of a ``diffractive'' background in Ref.~\cite{Bacchetta:2018ivt}.

As we will discuss in Sec.~\ref{sec:factorisation_relations}, the factorisation formulae for the inclusive cross section, in which a single gluon is taken from the proton, do not contain the exclusive channel. The latter requires the exchange of two gluons with the proton, and first appears at twist four, i.e., suppressed by a power of the hard scale. {This suppression holds for cross sections integrated over $z$; close to $z=1$, it is lost (Sec.~\ref{sec:factorisation_relations}).} This leaves open whether a cross section measured at high $z$ should be compared with an inclusive prediction with or without the exclusive part. This is precisely the third question raised in the introduction.

Two further points concern the words themselves. In DIS, ``inclusive'' refers to the measurement of the scattered lepton only, {and the requirement of at least one additional observed particle, often a hadron, makes the process semi-inclusive.} Quarkonium leptoproduction, $\ell N\to\ell\,\Q X$, is semi-inclusive in this sense, and is called so in Refs.~\cite{Mukherjee:2016qxa,Copeland:2023qed}, whereas Ref.~\cite{Fleming:1997fq} speaks of inclusive quarkonium production, and Refs.~\cite{Bacchetta:2018ivt,Echevarria:2024idp} use both terms. Moreover, none of the HERA measurements of $\jpsi$ production is exclusive in the strict sense: the outgoing proton escaped undetected down the beam pipe~\cite{H1:1999ujo,H1:2005dtp,H1:2013okq,ZEUS:2002wfj,ZEUS:2004yeh}. Instead, the events were required to contain only the decay leptons of the quarkonium, and the scattered lepton in electroproduction, with no activity in the forward detectors. This restricts $M_Y$, the mass of a dissociated proton system, to $M_Y\lesssim1.6$~GeV in H1 and $M_Y\lesssim3$~GeV in ZEUS; the remaining proton-dissociative contribution was subtracted with a Monte Carlo model or unfolded.

\subsection{Elastic and inelastic}
\label{sec:term_elastic}

The word ``elastic'' means different things depending on which part of the reaction one looks at. (i) Viewed as lepton--nucleon scattering, all the processes considered here are inelastic, since a quarkonium is produced. (ii) For the photon, the terminology depends on the picture. In vector-meson dominance, {$\gamma N\to VN$} is the elastic scattering of the hadronic component of the photon, while in the picture of Good and Walker it is a diffractive transition of the photon to a different state~\cite{Good:1960ba,Barone:2002cv}. (iii) On the target side, H1 calls the process ``elastic'' if $X$ is a proton~\cite{H1:1999ujo}, as opposed to proton-dissociative production~\cite{H1:1996kyo,H1:2013okq}. (iv) In quarkonium phenomenology, ``inelastic $\jpsi$'' denotes the photon-gluon-fusion events, selected by $z<0.9$ and a cut in $|\PQT|$~\cite{H1:2002xeb,H1:2010udv}. (v) The four-fold classification used in Ref.~\cite{Jung:1993cd}, taken from low-energy experiments, combines ``beam elastic'' or ``beam inelastic'' with ``target elastic'' or ``target inelastic'', and thus makes explicit that the photon side and the target side can be elastic independently of each other.

Since the proton was not detected, the HERA $\jpsi$ samples called ``elastic'' rely on a model for the proton-dissociative background. In the early H1 photoproduction data, the elastic and inelastic contributions could not be separated at all~\cite{H1:1994nbr}. Later analyses vetoed forward activity, and subtracted the residual dissociation with a Monte Carlo model in which the spectrum falls as $1/M_Y^2$ with the mass $M_Y$ of the dissociated proton system. The elastic and proton-dissociative cross sections were then already found to be of nearly the same size~\cite{H1:1996kyo}. H1 used the term ``quasi-elastic'' for events in which only the decay leptons are seen in the main detector~\cite{H1:1999ujo}. {The most complete analysis unfolds the two cross sections simultaneously, and confirms that they are comparable~\cite{H1:2013okq}. It also states the limitation plainly: with the H1 detector, elastic and proton-dissociative events cannot be told apart unambiguously event by event. A dissociated proton can escape the forward detectors, and an elastic event can show forward activity due to beam-induced background, so that the two cross sections can only be separated on a statistical basis. At HERA, ``elastic'' is thus a property of a sample, and not of an event.}

The terminology of elastic versus inelastic thus mixes a target-side criterion with a criterion in $z$, and neither coincides with the distinction between the GPD and TMD descriptions.

\subsection{Colour-singlet and colour-octet exchange}
\label{sec:term_colour}
Yet another way to distinguish the mechanisms of quarkonium leptoproduction is by their colour flow. When the nucleon does not break up or is merely excited: $X=N$ or $X=N^*$, the reaction is mediated by a colourless system of at least two gluons. For example, in the $2\!\to\! 1$ process $\gamma^* g\!\to\!\QQ[\oneSzero{8}]$, a single gluon is taken from the target, whose remnant is colour connected to the CO pair, so that hadrons fill the rapidity interval between them. This picture is useful at leading order, but it cannot serve as a definition, for two reasons. First, the colour exchange is not observable. What can be observed is its consequence, the presence or absence of a rapidity gap, and a gap does not unambiguously identify the mechanism (Sec.~\ref{sec:term_diff}). Second, in NRQCD ``colour singlet'' (CS) and ``colour octet'' (CO) are labels referring to the heavy-quark pair, not to the exchange with the target. An example of why these are not interchangeable is the colour-singlet process $\gamma^*g\!\to\!\QQ[\threeSone{1}]\!+\!g$, which involves a single gluon from the target, and hence a colour connection with the nucleon remnant.

\subsection{Our choice: quasi-exclusive and semi-inclusive}
\label{sec:term_choice}

We classify the reactions by the invariant mass $M_X$ of the hadronic system $X$ produced together with the quarkonium (Sec.~\ref{sec:kinematics}):
\begin{itemize}
\item \emph{quasi-exclusive}: $M_X$ is of the order of the masses of the nucleon resonances, independently of $W$. This class contains exclusive production, $X=N$ with $M_X=M_N$, and low-mass target dissociation, in which the nucleon is excited into a resonance, $X=N^*$, or into a low-mass continuum;
\item \emph{semi-inclusive}: $M_X$ grows with $W$ at fixed $z$. Away from the edges of phase space, i.e., for $z\gg M_{\Q\sT}^2/W^2$ and $1-z\gg(M_N^2+\PQT^2)/W^2$, one has $M_X^2\simeq W^2(1-z)$, \ce{eq:semiinclusive}.
\end{itemize}
We note that $M_X$ is an observable, and is related to $z$ by \ce{eq:zMX}.

{Feed-down needs separate mention. In exclusive $\psip$ production followed by $\psip\to\jpsi\pi\pi$, the system $X$ that accompanies the $\jpsi$ consists of the nucleon and the two pions. Its invariant mass grows with $W$, so that these events would be semi-inclusive by the above criterion, although the underlying reaction is exclusive. We do not count them as semi-inclusive: this contribution can be computed from the measured exclusive $\psip$ cross section and the known decay, and subtracted, as the HERA experiments do in their analyses of exclusive $\jpsi$ production~\cite{H1:1996kyo,H1:2005dtp,H1:2013okq}. Our classification thus refers to the \emph{directly} produced quarkonium. If the pions are reconstructed, this is manifest: the reconstructed quarkonium is the $\psip$ and $X=N$ (\ref{sec:excl_z}).
Photon dissociation, in which the quarkonium is accompanied by hadrons close to it in rapidity, is semi-inclusive, although it is usually called ``diffractive''.}

{Our} classification of quasi-exclusive versus semi-inclusive has three advantages. First, it is based on an observable, the mass $M_X$.  Ref.~\cite{Fleming:1997fq} already proposed to isolate CO production from ``diffractive'' events by requiring $M_X\!\gg\!1$~GeV and the absence of a rapidity gap. H1 defined their ``inelastic'' sample in this way, through an indirect cut that corresponds to $M_X\!>\!10$~GeV after correction with a Monte-Carlo simulation~\cite{H1:1999ujo}.

Second, it is defined by the kinematics alone, without reference to a factorisation theorem. Which description applies within each class is then a separate question. In the quasi-exclusive class, the exclusive channel, with an intact nucleon, is described by the nucleon GPDs.
{Transition GPDs can in principle also describe the low-mass dissociation of the target~\cite{Goeke:2001tz,Diehl:2024bmd}. These are off-forward matrix elements of the same light-cone operators as the nucleon GPDs, taken between the nucleon and the hadronic state~$X$ produced from it. This state can be a nucleon resonance, or a non-resonant state such as $N\pi$~\cite{Diehl:2024bmd}. For a continuum state, the transition GPDs depend on $M_X$ and on the variables that describe its internal kinematics, in addition to $x$, $\xi$ and~$t$~\cite{Goeke:2001tz}. This description requires the mass $M_X$ to be small compared with the hard scale, here $\sqrt{Q^2+M_\Q^2}$, i.e., $M_X^2 \ll Q^2+M_\Q^2$.}
{So far, transition GPDs have been studied mainly for quark operators, in particular for the $N\to\Delta$ transition~\cite{Frankfurt:1999fp,Diehl:2024bmd}. Quarkonium production probes the gluon transition GPDs instead.
Dynamical models of these gluon transition GPDs remain to be developed~\cite{Diehl:2024bmd}.}

In the semi-inclusive class, the TMD and collinear factorisation formulae apply to the events in which $M_X$ grows with $W$, away from the endpoint (Sec.~\ref{sec:z}). This class also contains the photon-dissociation events mentioned above, which are described instead by diffractive parton distributions (Sec.~\ref{sec:term_diff}).

Third, it uses a single, continuous variable. The two classes are then not separated by a gap: they merge where $M_X^2\simeq W^2(1-z)$ comes down to hadronic masses (Sec.~\ref{sec:factorisation_relations}), and the two descriptions can at best be related on average there~\cite{Bloom:1970xb}. The boundary between low and high masses is therefore visibly a convention, set in practice by the experimental selection. The forward detectors of H1 tag proton dissociation above $M_Y\!\simeq\!1.6$~GeV~\cite{H1:1996kyo,H1:1999ujo}, so that lighter systems cannot be told apart from an intact proton. At the other end, H1 used $10$~GeV both as the lower limit in $M_X$ of its inelastic sample~\cite{H1:1999ujo} and as the upper limit in the mass of the dissociated proton system of its proton-dissociative sample~\cite{H1:2013okq}.

Throughout this paper, we therefore use \emph{quasi-exclusive} and \emph{semi-inclusive} for the two classes of reactions defined above. ``Exclusive'' is used only for the channel $X=N$, and ``inclusive'' only for the sum over all $X$ and for the corresponding factorisation formulae. {Outside this section, the terms ``elastic'', ``inelastic'', ``quasi-elastic'' and ``diffractive'' are only used in quotation marks, when we report how an experiment labels its samples, or in established names such as diffractive parton distributions.} For each of the terms discussed in this section, Table~\ref{tab:terminology} in \ref{sec:terminology_table} summarises how it is used in scattering theory, by the experiments, in GPD studies and in quarkonium phenomenology, and to which of our terms it corresponds.
\section{Factorisation formalisms}
\label{sec:factorisation}

In this section, we write the hadronic tensor \ce{eq:hadronictensor} in the {four} factorisation formalisms relevant at high $z$, in a form that makes them directly comparable.
The exclusive case, although factorised at the level of the amplitude, can be cast in the same form once the amplitude is multiplied by its complex conjugate.

\subsection{Production mechanisms and power counting}
\label{sec:powercounting}

Several mechanisms contribute to quarkonium leptoproduction at low $p_T$ and high $z$, such as the CO $2\to1$ process~\cite{Fleming:1997fq} starting at $\alpha \alpha_s v^{3,4}$ (\cf{fig:sidisvscojpsi} (b)), the CS $2\to2$ process~\cite{Baier:1981zz,Korner:1982fm,Guillet:1987xr,Merabet:1994sm,Fleming:1997fq,Sun:2017nly,Sun:2017wxk} starting at $\alpha \alpha^2_s v^{0}$ (\cf{fig:sidisvscojpsi} (c)) and quasi-exclusive production~\cite{Brodsky:1994kf,Collins:1996fb,Frankfurt:1997fj,Martin:1999wb,Chen:2019uit,Flett:2021ghh,Flett:2025chf} at $\alpha \alpha^2_s v^{0}$ (\cf{fig:sidisvscojpsi} (d)), see \ct{tab:powercounting} of \ref{sec:scaling_table}.

{The LO CS cross section at finite $Q^2$, which reduces to the photoproduction result of Ref.~\cite{Berger:1980ni} for $Q^2\to0$, was computed for the analysis of the EMC and BFP muoproduction data~\cite{Baier:1981zz}. Its decomposition into the transverse and longitudinal structure functions and the two interference terms responsible for the $\cos\phi$ and $\cos2\phi$ modulations, with $\phi$ the angle between the lepton plane and the plane of the virtual photon and the $\Q$, was given in Ref.~\cite{Korner:1982fm}, and re-derived in Ref.~\cite{Merabet:1994sm}, whose result was later confirmed numerically in Ref.~\cite{Fleming:1997fq}. The transverse and longitudinal contributions were also obtained in Ref.~\cite{Guillet:1987xr}, together with the double-spin asymmetry for a longitudinally polarised lepton and nucleon, which is sensitive to the helicity distribution of the gluon. {The perturbative description is not reliable for $z\to1$ and $\PQT\to0$, where the final-state gluon becomes soft: the heavy-quark propagator from which it is emitted approaches its mass shell, and multiple soft-gluon emission can take place~\cite{Berger:1980ni,Baier:1981zz,Merabet:1994sm}.} For the extraction of the gluon density, the ``inelastic domain'' was thus conservatively restricted to $z<0.8$ and $\PQT^2>0.1\,M_\psi^2$~\cite{Martin:1987ww}.}

{Quasi-exclusive production requires the exchange of at least two gluons with the nucleon, in a CS state. It is therefore of twist four, i.e., suppressed by a power of $\LQCD^2/(Q^2+M_\Q^2)$ with respect to the mechanisms of \cf{fig:sidisvscojpsi}(b) and (c). At small $x$, this is partly compensated by its dependence on the gluon density, which is quadratic rather than linear. The consequences for the separation of the mechanisms are discussed in Sec.~\ref{sec:q2_pol}.}

As mentioned before, quarkonium can also be produced through fragmentation, as shown in \cf{fig:frag} of \ref{sec:fragmentation_graphs}. Parton fragmentation is the true analogue of light-hadron SIDIS: the hard process is the same, and the quarkonium comes from a fragmentation function whose argument is $z$ at LO. Its $z$ distribution is therefore spread over $0\!<\!z\!<\!1$, instead of being concentrated at $z\simeq1$. For $Q^2\gg M_\Q^2$, the fragmentation cross section falls as $1/Q^2$, whereas the CO and CS mechanisms of \cf{fig:sidisvscojpsi}(b) and (c), in which the heavy-quark pair is produced in the hard scattering itself, are suppressed by a further factor $M_\Q^2/Q^2$. Away from the endpoint $z\to1$, light-quark fragmentation and the CS mechanism are estimated to be of comparable size for $Q\simeq M_\Q/v^2$~\cite{Echevarria:2020qjk,Copeland:2023qed}, i.e., for $Q^2\approx100$~GeV$^2$ in the case of the $J/\psi$. In the numerical study of Ref.~\cite{Copeland:2023qed} for the EIC, {which we can consider as conservatively high in favour of the fragmentation contribution since FF evolution is neglected, at $\sqrt{s}=63$~GeV and $100<Q^2<900$~GeV$^2$, fragmentation dominates for $\xB>0.5$. On the contrary, the CS $2\to 2$ and CO $2\to 1$ mechanisms dominate for $0.1<\xB<\!0.5$ and at lower $Q^2$. As we will show later, we do not anticipate that the EIC will probe $Q^2$ values much higher than 100~GeV$^2$. In addition since we focus on $W\gtrsim30$~GeV, we have $\xB\lesssim0.1$. We do not therefore consider such a fragmentation mechanism as relevant in practice for EIC.}

\subsection{The two correlators}

\subsubsection{Nucleon correlator} We define the gluon correlator between an incoming nucleon of momentum $p_N$ and an outgoing nucleon of momentum $p_N'$, for field operators separated by $b=(b^+,b^-,\bT)=(0,b^-,\bT)$, as~\cite{Meissner:2009ww,Lorce:2013pza}:
\begin{equation}
\begin{aligned}
&\MN^{\alpha\beta}(x,\bT;p_N',p_N)\,=\\
&\quad\int\frac{\rmd b^-}{2\pi}\,e^{ixP^+b^-}\sandwich{p_N'}{F^{+\alpha}_a\big(-\tfrac{b}{2}\big)\Wl_{ab}F^{+\beta}_b\big(\tfrac{b}{2}\big)}{p_N}\,,
\end{aligned}
\label{eq:MNgen}
\end{equation}
with $P\equiv(p_N+p_N')/2$. The Wilson line $\Wl$ in the adjoint representation is straight and light-like for $\bT=\mathbf{0}$, and staple-like, $\Wl^{[+]}$, for $\bT\neq\mathbf{0}$, as appropriate for final-state interactions. The quark correlator $\MN_q$ is defined analogously, with $F^{+\alpha}\cdots F^{+\beta}$ replaced by $\bar\psi_q\gamma^+\cdots\psi_q$. We suppress the nucleon spin labels and consider an unpolarised target throughout. The forward correlators, $p_N'=p_N$, are averaged over the nucleon spin, while in the exclusive case the cross section is averaged over the spin of the incoming nucleon and summed over the spin of the outgoing one. Our arguments carry over to the polarised case.

\subsubsection{Quarkonium correlator} With $\Op_n^\dagger\equiv\psi^\dagger\mathcal{K}_n\chi$ the NRQCD operator creating a heavy-quark pair in the state $n={}^{2S+1}L_J^{[1,8]}$~\cite{Bodwin:1994jh}, we define
\begin{equation}
\begin{aligned}
&\MQ_{\mathcal Q}[n](b)\,=\sum_{X_s} \\&\sandwich{0}{\big[\Op_n\Yl\big]_a(b)}{\Q+X_s}\sandwich{\Q+X_s}{\big[\Yl^\dagger\Op_n^\dagger\big]_a(0)}{0}\,,
\end{aligned}
\label{eq:MQgen}
\end{equation}

{where $X_s$ is the radiation emitted during the hadronisation of the pair into $\Q$, and $\Yl$ are soft Wilson lines in the adjoint representation, which make the CO matrix elements gauge-invariant~\cite{Echevarria:2024idp}; for CS $n$, the Wilson lines and the colour index $a$ are absent. We do not display the polarisation of the quarkonium. Here and in what follows, a sum over it is implied. In the quarkonium rest frame, the momentum of $X_s$ is of order $m_Qv$ (soft radiation) or $m_Qv^2$ (ultrasoft radiation). Note that we call it soft radiation in both cases, unless the distinction matters.

At $b=(0,0,\mathbf 0)$, \ce{eq:MQgen} is the LDME of NRQCD for the production of $\Q$ from a pair in the state $n$, $\MQ_{\mathcal Q}[n](0,0,\mathbf{0})=\LDME{\Q}{n}$. The sum over $X_s$ contains two kinds of terms. The term without radiation, $X_s=\emptyset$, is the square of the amplitude-level matrix element, $|\langle\Q|\Op_n^\dagger|0\rangle|^2$. For the CS operator with the quantum numbers of $\Q$, this term dominates, and the terms with radiation only contribute at relative order {$v^{4}$}~\cite{Bodwin:1994jh}. This is the vacuum-saturation approximation, which for a ${}^3S_1$ quarkonium reads
\begin{equation}
\big|\langle\Q|\Op^\dagger[\threeSone{1}]|0\rangle\big|^2=\LDME{\Q}{\threeSone{1}}\,\big[1+\mathcal{O}(v^4)\big]\;.
\label{eq:vacsat}
\end{equation}
For the CO operators, on the contrary, the $X_s=\emptyset$ term of $\MQ_{\mathcal Q}[n]$ vanishes, since the vacuum and the quarkonium are both colour singlets: their LDMEs come entirely from the terms with radiation.
}

\subsection{The four factorisation formulae}

With the definitions in Eqs.~(\ref{eq:MNgen}) and (\ref{eq:MQgen}), the four factorised hadronic tensors can be written in a common form. {Each formula has its own hard part, labelled accordingly, into which we absorb the overall normalisation factors (powers of $x$ and $p_N^+$, colour and spin averages). The hard parts also depend on $q$ and $P_\Q$ and, like the two correlators, on the factorisation and renormalisation scales; in the TMD case, rapidity scales appear as well. For readability, we only display the dependence on the variables that matter for our arguments.} For gluon-initiated production,
\begingroup
\allowdisplaybreaks[1]
\setlength{\jot}{1pt}%
\begin{subequations}
\label{eq:W}
\begin{align}
W^{\mu\nu}_{\mathrm{coll}} &= \sum_n\int\!\rmd x \notag\\*
 &\quad\times H^{\mu\nu}_{\mathrm{coll},\alpha\beta}[n](x) \notag\\*
 &\quad\times \MN^{\alpha\beta}(x,\mathbf 0;p_N,p_N) \notag\\*
 &\quad\times \MQ_{\mathcal Q}[n](0,0,\mathbf{0})
 \label{eq:Wcoll}\\[5pt]
W^{\mu\nu}_{\mathrm{coll},z} &= \sum_n\int\!\rmd x'\!\int_{x'}^1\!\frac{\rmd x}{x}\int\!\frac{\rmd b^+}{2\pi}\,q^-e^{+i(1-z)q^-b^+} \notag\\*
 &\quad\times \hat H^{\mu\nu}_{\mathrm{coll},\alpha\beta}[n](x')\,\mathcal J\Big(\frac{x'}{x},b^+\Big) \notag\\*
 &\quad\times \MN^{\alpha\beta}(x,\mathbf 0;p_N,p_N) \notag\\*
 &\quad\times \MQ_{\mathcal Q}[n](b^+,0,\mathbf{0})
 \label{eq:Wcollz}\\[5pt]
W^{\mu\nu}_{\mathrm{TMD}} &= \sum_n\int\!\rmd x\,\frac{\rmd^2\bT}{(2\pi)^2}\,e^{-i\PQT\cdot\bT} \notag\\*
 &\quad\times H^{\mu\nu}_{\mathrm{TMD},\alpha\beta}[n](x) \notag\\*
 &\quad\times \MN^{\alpha\beta}(x,\bT;p_N,p_N) \notag\\*
 &\quad\times \MQ_{\mathcal Q}[n](0,0,\bT)
 \label{eq:WTMD}\\[5pt]
W^{\mu\nu}_{\mathrm{excl}} &= \int\!\rmd x\,\rmd x' \notag\\*
 &\quad\times H^{\mu\nu}_{\mathrm{excl},\alpha\beta,\alpha'\beta'}(x,x';\xi) \notag\\*
 &\quad\times \MN^{\alpha\beta}(x,\mathbf 0;p_N',p_N)\,\MN^{\alpha'\beta'*}(x',\mathbf 0;p_N',p_N) \notag\\*
 &\quad\times \MQ_{\mathcal Q}[\threeSone{1}](0,0,\mathbf 0)\,.
 \label{eq:Wexcl}
\end{align}
\end{subequations}
\endgroup

These four formulae differ in three respects. The first is the nucleon correlator. In the three semi-inclusive cases, the final states $X$ are summed over. This leaves a single forward correlator, $p_N'=p_N$, in which the cross section is linear. In the exclusive case, the nucleon stays intact and the amplitude contains the off-forward correlator, $p_N'\neq p_N$, with $\Delta=p_N'-p_N$, $t=\Delta^2$ and $\xi=-\Delta^+/(2P^+)$. The cross section is then quadratic in the correlator, with the nucleon spins averaged and summed over as stated below \ce{eq:MNgen}. The momentum fractions $x$ and $x'$, in the amplitude and in its conjugate, are integrated independently over $[-1,1]$, which covers both the DGLAP ($\xi<|x|<1$) and the ERBL ($|x|<\xi$) regions.

{The second is the quarkonium correlator. In the semi-inclusive cases, the radiation $X_s$ is summed over. The heavy-quark pair can therefore be produced in a CO state, its colour being carried away by $X_s$. In the exclusive case, the final state contains only the quarkonium and the nucleon. No radiation is summed over, and the cross section contains the square of the amplitude-level matrix element, i.e., the left-hand side of \ce{eq:vacsat}: the pair must be produced in a CS state with the quantum numbers of $\Q$. In \ce{eq:Wexcl}, we have used \ce{eq:vacsat} to write this square as the LDME, $\MQ_{\mathcal Q}[\threeSone{1}](0,0,\mathbf 0)$, which holds up to corrections of relative order $v^4$.}

The third is the separation between the field operators. Only the TMD formula \ce{eq:WTMD} resolves $\bT$, and it does so in both correlators at once. The second collinear formula, \eqref{eq:Wcollz}, resolves $b^+$, the separation conjugate to the momentum component that shifts $z$. On the quarkonium side, this $b^+$-dependence is non-perturbative and is kept in the correlator. On the nucleon side, the collinear radiation from the incoming gluon shifts $z$ as well; its effect is perturbative and is contained in $\mathcal J$, so that the nucleon correlator itself remains the collinear one.

The quark contributions to the hadronic tensors \eqref{eq:W} have the same structure. They enter the exclusive amplitude at NLO~\cite{Ivanov:2004vd,Flett:2021ghh}, and the inclusive cross section beyond the $2\to1$ process.

The parametrisations of the nucleon correlators in terms of the gluon PDF, the gluon TMDs and the GPDs are recalled in \ref{sec:param}.

\subsubsection{Collinear, inclusive} \ce{eq:Wcoll} holds at leading power in $\LQCD/m_Q$ and $\LQCD/Q$, provided that $\PQT$ and $z$ are either integrated over or do not introduce a new small scale: $|\PQT|$ of the order of the hard scale, and $z$ away from the endpoint. When the hard scale is much larger than the quarkonium mass, i.e., for $Q^2\gg M_\Q^2$ or $\PQT^2\gg M_\Q^2$, the fragmentation channels of Sec.~\ref{sec:powercounting} dominate. At $\mathcal{O}(\aem\alphas)$, i.e., for the $2\to1$ process $\gamma^*g\to\QQ[n]$, only the CO states $\oneSzero{8}$ and $\threePJ{8}$ contribute~\cite{Fleming:1997fq}. The hard part $H_{\mathrm{coll}}$ is then proportional to $\delta^{(4)}(x\,p_N+q-P_\Q)$, which fixes
\begin{equation}
x=\xB\Big(1+\frac{M_\Q^2}{Q^2}\Big)\;,\qquad z=1\;,\qquad\PQT=\mathbf{0}\;,
\label{eq:LO21}
\end{equation}
up to target-mass corrections of relative order $\gamma^2$. The hard coefficients can be found, e.g., in Refs.~\cite{Fleming:1997fq,Bacchetta:2018ivt}. The CS $\threeSone{1}$ state enters at $\mathcal{O}(\aem\alphas^2)$, through the $2\to2$ process $\gamma^*g\to\QQ[\threeSone{1}]+g$ (\cf{fig:sidisvscojpsi}c), which populates $z<1$ and $\PQT\neq0$. Next-to-leading-order computations are available for specific cases~\cite{Butenschoen:2009zy,Sun:2017wxk,Qiu:2020xum}.

\subsubsection{Collinear, inclusive, with a shape function in $z$}
In \ce{eq:Wcoll}, the $2\to1$ process puts all events at $z=1$. In reality, two kinds of radiation carry away a small part of the light-cone momentum $q^-$ of the photon, and move $z$ below unity: the radiation $X_s$ emitted during the hadronisation, and the collinear radiation from the incoming gluon, which is part of the target-side system $X_c$. Up to target-mass corrections, $z = P_{\mathcal Q}^-/q^-$ and
\begin{equation}
p_{X_s}^-+p_{X_c}^-=(1-z)\,q^-\;.
\label{eq:minus_sharing}
\end{equation}
\ce{eq:Wcollz} keeps track of this momentum component through the conjugate separation $b^+$.

The radiation $X_s$ in \ce{eq:Wcollz} is ultrasoft. Its momentum in the quarkonium rest frame is of order $m_Qv^2$, the typical kinetic energy of the heavy quarks in the quarkonium~\cite{Bodwin:1994jh}. It shifts $z$ by an amount of order $v^2$, is non-perturbative, and is described by the quarkonium correlator at $b=(b^+,0,\mathbf{0})$. The shape function~\cite{Beneke:1997qw,Fleming:2006cd} is the Fourier transform of this correlator,
\begin{equation}
q^- \int \frac{\rmd b^+}{2\pi}\, e^{+i(1-z) q^-b^+}\,\MQ_{\mathcal Q}[n](b^+,0,\mathbf{0})\;,
\label{eq:Sz}
\end{equation}
a function of $z$ that takes the place of the LDME and integrates to it. The shape function resums the NRQCD corrections of relative order $v^2/(1-z)$, which are enhanced near the endpoint~\cite{Beneke:1997qw}.

The collinear radiation is perturbative: its virtuality is of order $M_\Q^2(1-z)$~\cite{Fleming:2006cd}, i.e., about $(1.7~\mathrm{GeV})^2$ for the $\jpsi$ at $1-z\sim v^2$. It is described by the function $\mathcal J$, which also accounts for the momentum that this radiation takes from the gluon: the gluon leaves the nucleon with the momentum fraction $x$ and enters the hard scattering with the fraction $x'\leq x$. The hard part $\hat H_{\mathrm{coll}}$ is $H_{\mathrm{coll}}$ for the $2\to1$ process, integrated over $\PQT$ and without its $\delta(1-z)$.

At lowest order, there is no collinear radiation, $\mathcal J=\delta(1-x'/x)$, and the correlator does not depend on $b^+$, so that \ce{eq:Sz} is the LDME times $\delta(1-z)$: \ce{eq:Wcoll} is recovered.

\ce{eq:Wcollz} is the factorisation theorem derived for photoproduction in Ref.~\cite{Fleming:2006cd}, written with our correlators. It holds near the endpoint, for the cross section integrated over $\PQT$. We expect it to hold for $Q^2$ of the order of $M_\Q^2$ as well: the photon is colourless, so that its virtuality only enters the kinematics and the hard part.

\subsubsection{TMD, inclusive} In the TMD regime, $\PQT^2\ll Q^2\sim m_Q^2$, standard NRQCD factorisation becomes insufficient, because soft gluons emitted during hadronisation modify the transverse momentum of the final state. The LDME is then replaced by the TMD shape function $\MQ_{\mathcal Q}[n](0,0,\bT)$~\cite{Echevarria:2019ynx,Fleming:2019pzj}. \ce{eq:WTMD} holds when the relative velocity $v$ is comparable to $\lambda\equiv|\PQT|/Q$, up to $\mathcal{O}(\lambda\sim v)$ corrections~\cite{Echevarria:2024idp}. The hard part $H_{\mathrm{TMD}}$ is $H_{\mathrm{coll}}$ for the $2\to1$ process without its $\delta^{(2)}(\PQT)$: it contains $\delta(1-z)\,\delta(x\,p_N^++q^+-P^+_\Q)$; $n$ runs over $\oneSzero{8}$ and $\threePJ{8}$.\footnote{For the $\threePJ{8}$ states, the shape functions carry open spatial indices, which are contracted with the hard part. We do not write them explicitly.} The integral of \ce{eq:WTMD} over $\PQT$ sets $\bT=\mathbf{0}$. At tree level, $\MN^{\alpha\beta}(x,\mathbf{0};p_N,p_N)$ and $\MQ_{\mathcal Q}[n](0,0,\mathbf{0})$ are the collinear correlators, and one recovers \ce{eq:Wcoll} at $\mathcal{O}(\aem\alphas)$.

For $J/\psi$ leptoproduction, the smearing of the transverse momentum in the formation of the quarkonium was first considered in Ref.~\cite{Bacchetta:2018ivt}. After the TMD shape functions were introduced in Refs.~\cite{Echevarria:2019ynx,Fleming:2019pzj}, their perturbative tails were determined for this process by matching the cross sections at low and at high $|\PQT|$~\cite{Boer:2020bbd,DAlesio:2021yws}; the result was corrected in Ref.~\cite{Boer:2023zit}. The factorisation theorem \eqref{eq:WTMD} was derived in Ref.~\cite{Echevarria:2024idp}, where the TMD shape functions were computed at NLO and their evolution was established. For the choice $\zeta_B=Q_H^2/M_\Q^2$ of the rapidity scale of the TMD shape function, with $Q_H$ the hard scale, their perturbative tail agrees with the one obtained from the matching~\cite{Boer:2023zit}. Phenomenological studies for the EIC were performed in Refs.~\cite{Bor:2022fga,Maxia:2025zee,Echevarria:2025oab}. Ref.~\cite{Copeland:2025vop} pointed out that the TMD shape functions only describe pairs that are produced and hadronise in the same CO state. A pair produced as a colour octet can also turn into a $\threeSone{1}$ state through the emission of soft gluons. This transition is described by different non-perturbative objects, the TMD soft transition functions, which are of lower order in $v$ than the CO TMD shape functions, and which were recently expressed in terms of state-independent gluon correlators~\cite{Copeland:2026yqa}. A comprehensive phenomenological analysis remains to be performed.

\subsubsection{Collinear, exclusive} \label{sec:Wexcl_text}

{For $\ell N\to \ell \Q N$, \ce{eq:Wexcl} is the square of the amplitude $\langle N(p_N');\Q|J^\nu|N(p_N)\rangle$, which factorises in terms of GPDs~\cite{Ivanov:2004vd,Flett:2021ghh}.
Two gluons appear in this amplitude because a single gluon carries colour and cannot be exchanged between CS states. Indeed, $\langle N(p_N')|F^a|N(p_N)\rangle=0$. The resulting power suppression with respect to the CO mechanism is discussed in Sec.~\ref{sec:factorisation_relations}.}

{The two gluons carry the fractions $x+\xi$ and $x-\xi$ of the average momentum $P^+$. At high energy, the amplitude is dominated by its imaginary part, which at lowest order is sensitive to the gluon GPD at $x=\xi$ (see \ref{sec:param}): one gluon carries the fraction $2\xi$ of $P^+$, while the fraction carried by the other vanishes. With respect to the momentum of the incoming nucleon, $p_N^+=(1+\xi)P^+$, the first gluon carries the fraction $2\xi/(1+\xi)\simeq(Q^2+M_\Q^2)/W^2$, by \ce{eq:xi}. This is the momentum fraction of the LO semi-inclusive process, \ce{eq:LO21}: the two mechanisms probe the gluon content of the nucleon at the same momentum fraction.}

The hard amplitudes, whose product is the hard part $H_{\mathrm{excl}}$ of \ce{eq:Wexcl}, depend on $\xi/x$, $m_Q^2/Q^2$ and the factorisation and renormalisation scales.
At NLO, the corrections to the $J/\psi$ photoproduction amplitude are larger than the Born term and of opposite sign~\cite{Ivanov:2004vd}, and the predictions depend strongly on the factorisation scale~\cite{Jones:2015nna}. {This dependence decreases as $Q^2$ increases~\cite{Chen:2019uit,Flett:2025chf}: for $Q^2\gtrsim20$~GeV$^2$, the LO and NLO predictions for the $\jpsi$ are in line with each other~\cite{Flett:2025chf}.}

\subsection{What each formalism says about $z$}
\label{sec:factorisation_z}
{
The four formulae of \ce{eq:W} lead to different statements on the $z$ dependence, which we collect here.

In exclusive production, the momenta of all outgoing particles are known, so that $z$ is fixed by the kinematics. With $X=N$, momentum conservation gives (see \ref{sec:excl_z}):
\begin{equation}
z=1+\frac{t}{W^2+Q^2-M_N^2}\;.
\label{eq:zexcl}
\end{equation}
For $|t|\lesssim1$~GeV$^2$, where the exclusive cross section is concentrated~\cite{ZEUS:2002wfj,H1:2005dtp}, $1-z\lesssim10^{-4}$} at $W\simeq100$~GeV, as at HERA, and $1-z\lesssim10^{-3}$ at $W\simeq30$~GeV. The exclusive signal is thus a sharp peak at $z=1$. The dissociation of the target into a low-mass system does not broaden it: by \ce{eq:zMX}, it shifts $z$ by an amount of the same size. Only the feed-down from excited states, in which the observed quarkonium carries a fraction of the momentum of its parent, populates lower values of $z$ (Sec.~\ref{sec:z_excl}).

In the collinear formula \eqref{eq:Wcoll}, the $2\to1$ CO contribution sits at $z=1$, and \ce{eq:Wcollz} describes how it is spread: the ultrasoft radiation $X_s$ moves the peak to $1-z\sim v^2$ and gives it a width of the same order, while the collinear radiation from the incoming gluon adds a perturbative tail towards lower $z$ (Sec.~\ref{sec:z_incl}). {The CS $2\to2$ contribution to \ce{eq:Wcoll} populates $z<1$ and $\PQT\neq\mathbf 0$. {By \ce{eq:zMX}, $\PQT^2\lesssim(1-z)W^2$. The limit $z\to1$ implies $\PQT\to0$ and hence $\hat t\to0$ (see Eqs.~(21) and (27) of Ref.~\cite{Merabet:1994sm}), i.e., a final-state gluon collinear to the initial-state one. The LO CS matrix element stays finite in this limit.} Integrated over $\PQT$, the LO CS $\rmd\sigma/\rmd z$ therefore tends to a finite value at $z=1$, at any $Q^2$. In photoproduction, it rises steeply towards this value~\cite{Fleming:2006cd}. We find that this rise flattens as $Q^2$ increases~(see Fig.~\ref{fig:cs_lo_endpoint}).

{Near $z=1$, this LO fixed-order CS result is nevertheless not very reliable: the existing NLO computation was not extended there~\cite{Sun:2017wxk}, relativistic corrections are probably significant (as found in photoproduction~\cite{Jung:1993cd}), and multiple soft-gluon emission near the endpoint~\cite{Kramer:1995nb} likely yields corrections which should be resummed. Such a resummation is expected to suppress the CS cross section near the endpoint, though less dramatically than in CO production~\cite{Fleming:2006cd}.}
}

The TMD formula \eqref{eq:WTMD} describes the smearing in $\PQT$, but keeps the factor $\delta(1-z)$. The soft radiation responsible for this smearing has a momentum of order $m_Qv\sim|\PQT|$, and carries away a fraction of order $v\sim\lambda$ of the longitudinal momentum of the pair as well. The events are thus spread over $1-z\sim\lambda$, and not located at $z=1$. The TMD formula, which holds at leading power in $\lambda$, does not describe this spread. Likewise, the ultrasoft radiation of \ce{eq:Wcollz} shifts $z$ by $v^2$ and $\PQT$ by $m_Qv^2$~\cite{Beneke:1997qw}. A description of both distributions at once requires a shape function that is differential in both variables, i.e., the quarkonium correlator \eqref{eq:MQgen} at $b=(b^+,0,\bT)$.
Even such a shape function does not give the $z$ spectrum in detail: the NRQCD expansion only converges for the spectrum averaged over an interval $\Delta z\sim v^2\simeq0.3$~\cite{Beneke:1997qw}. Within $1-z\lesssim v^2$, the theory thus gives the size of the CO contribution, but not its distribution in $z$.

\subsection{{Is the exclusive contribution part of the inclusive formulae?}}
\label{sec:factorisation_relations}

{We now return to the third question of the introduction.} The exclusive channel is part of the complete sum over $X$ in \ce{eq:hadronictensor}, as the term with $X=N$. With four gluon fields between nucleon states instead of two, it enters the inclusive expansion through a correlator of twist four, $\sum_{X_c}\langle N|FF|X_c\rangle\langle X_c|FF|N\rangle$, restricted to $X_c=N$. This is the origin of the power suppression of Sec.~\ref{sec:powercounting}. The exclusive term is therefore absent from the inclusive formulae at leading power, and there is no double counting between the two descriptions at this accuracy. {Its large size in practice is due to the squared gluon density and to the CS LDME, which does not suffer from the $v^{3,4}$ suppression of the CO LDMEs.}

{A simple calculation allows us to estimate where the leading-twist semi-inclusive picture breaks down. A parton distribution function is integrated over the minus component $k^-$ of the incoming parton. In our case, this integral is cut off by the kinematics. By Eqs.~\eqref{eq:minus_sharing} and \eqref{eq:momenta},
\begin{equation}
    |k^-|\leq|k^-|_{\mathrm{max}}=(1-z)\,\frac{Q^2}{2\xB\,p^+_N}\;.
    \label{eq:kminmax}
\end{equation}
A gluon with a virtuality and an intrinsic transverse momentum of the order of $\LQCD$ typically has $|k^-|\sim\LQCD^2/(2x\,p^+_N)$, since $k^2=2x\,p_N^+k^--\mathbf{k}_{\sT}^2$. The limit of Eq.~\eqref{eq:kminmax} lies well above this value only if
\begin{equation}
    1-z\gg\frac{\LQCD^2}{Q^2+M_\Q^2}\;,
    \label{eq:LT_breakdown}
\end{equation}
where we have made use of the relation between $x$ and $\xB$ from Eq.~\eqref{eq:LO21}. When this condition is violated, the integral over $k^-$ is cut inside its non-perturbative region. We then expect the assumptions behind the leading-twist factorisation to be no longer valid, and the quasi-exclusive picture can take over (Sec.~\ref{sec:z_excl}). The same happens in inclusive DIS at large $\xB$~\cite{DeRujula:1976baf} and in light-hadron SIDIS at large $z$~\cite{Berger:1979kz}. With the help of Eq.~\eqref{eq:semiinclusive}, and of $x\simeq(Q^2+M_\Q^2)/W^2$ from Eqs.~\eqref{eq:def_Bjorkenx} and \eqref{eq:LO21}, Eq.~\eqref{eq:LT_breakdown} translates into $M_X^2\gg\LQCD^2/x$. At HERA energies, the breakdown then corresponds to $M_X$ of several GeV.}

\section{The range in $z$ where each formalism applies}
\label{sec:z}

{As shown in Sec.~\ref{sec:factorisation_z}, the exclusive signal is a sharp peak at $z=1$, whereas the semi-inclusive $2\to1$ contribution only sits at $z=1$ in the fixed-order collinear and TMD formulae. In reality it is spread over $1-z\sim v^2$, as described by \ce{eq:Wcollz} in terms of a shape function that is not known from first principles. The semi-inclusive $2\to2$ contributions have a different shape: they extend over the whole range $z<1$.

In this section, we review what is known about the smearing of the semi-inclusive $2\to1$ contribution over $1-z\sim v^2$ (Sec.~\ref{sec:z_incl}). We estimate it with a Monte Carlo simulation (Sec.~\ref{sec:z_mc}), compare it with the $2\to2$ CS contributions, and examine how feed-down and target dissociation affect the quasi-exclusive signal (Sec.~\ref{sec:z_excl}). The resulting picture is summarised in Sec.~\ref{sec:z_summary}.}

\subsection{Semi-inclusive production: soft-gluon emission and endpoint resummation}
\label{sec:z_incl}

\subsubsection{Parametric estimate}

{As we have seen before, the radiation $X_s$ shifts the semi-inclusive CO $2\to1$ contribution to $1-z\sim v^2$ (Sec.~\ref{sec:factorisation_z}). By \ce{eq:semiinclusive}, this corresponds to a large invariant mass, $M_X\simeq vW$~\cite{Fleming:1997fq}: for $v^2\simeq0.3$ and $W\geq30$~GeV, $M_X\gtrsim16$~GeV. Quasi-exclusive production, in contrast, has $M_X\lesssim2$~GeV, i.e., $1-z\lesssim4\times10^{-3}$. Therefore, although the leading-order calculation predicts $z=1$ for both the CO $2\to1$ and for the quasi-exclusive mechanism, in practice they are well separated both in $z$ and, equivalently, in $M_X$.

In addition, the two production mechanisms lead to different final states. A CO pair is colour-connected to the nucleon remnant, so that hadrons fill the rapidity interval between the two. In quasi-exclusive events, on the contrary, the small $M_X$ implies that all hadrons in $X$ are separated from the quarkonium by a (large) rapidity gap (Sec.~\ref{sec:term_z}). Ref.~\cite{Fleming:1997fq} therefore proposed to select the CO contribution by requiring $M_X\gg1$~GeV and no rapidity gap. A cut on $M_X$ was applied by H1~\cite{H1:1999ujo} (Sec.~\ref{sec:experiment}). }

\subsubsection{Shape-function models}

{The effect of the radiation $X_s$ on the $z$ distribution was first quantified in Ref.~\cite{Beneke:1999gq}, for inclusive $\jpsi$ {\it photoproduction}, with a model for the momentum distribution of $X_s$. In this model, the pair is produced with the momentum $P_\Q+p_{X_s}$, so that its invariant mass always exceeds the quarkonium mass, and $X_s$ is described by a radiation function with a scale $\Lambda\sim m_cv^2$. This scale is fixed to $\Lambda=300^{+50}_{-100}$~MeV from the CLEO $B\to\jpsi X$ momentum spectrum. By \ce{eq:minus_sharing}, it corresponds to a shift of $z$ of order $\Lambda/M_\psi\approx0.1$. For $1-z\sim v^2$, the model reproduces the shape-function resummation of Ref.~\cite{Beneke:1997qw}; for $1-z\ll v^2$, where no systematic expansion exists, it is an extrapolation.

In Ref.~\cite{Beneke:1999gq}, the model is applied to the $2\to2$ CO processes in photoproduction, not to the $2\to1$ one, which is removed by a cut on the transverse momentum of the $\jpsi$. The authors note that the cut of $1$~GeV used at HERA is too low for this, since the $2\to1$ contribution is smeared in transverse momentum and in $z$, by the radiation $X_s$ and by initial-state radiation: for $z>0.7$, the comparison with data is then beyond theoretical control, even with the shape function.}

\subsubsection{Effective-theory resummation}

{The factorisation theorem of Ref.~\cite{Fleming:2006cd}, written in \ce{eq:Wcollz}, places the smearing of the $2\to1$ contribution in $z$ on a field-theoretical footing. It combines two effects. First, the shape function of \ce{eq:Sz} resums the non-perturbative corrections of relative order $v^2/(1-z)$~\cite{Beneke:1997qw}. Second, the function $\mathcal J$ and the evolution between the scales $M_\Q$, $M_\Q\sqrt{1-z}$ and $M_\Q(1-z)$ resum the logarithms of $1-z$. For photoproduction at $W=100$~GeV and with a model for the shape function, Ref.~\cite{Fleming:2006cd} finds that either effect alone gives a spectrum that is sharply peaked near the endpoint, whereas their combination gives a broader and lower spectrum, shifted to smaller $z$. No comparison with data is made there, since the CS contribution, included at LO only, would have to be resummed as well {according to the authors. As we have already discussed, integrated over $p_T<M_\Q$, its $\rmd\sigma/\rmd z$ rises steeply towards a finite value at $z=1$, where it dominates the sum (see Ref.~\cite{Fleming:2006cd}). Unfortunately such a resummation, planned more than twenty years ago, has not yet been achieved.}

The theorem has three limits. First, it relies on the sum over the states of $X_s$, which requires $M_\Q(1-z)\gg\LQCD$: the authors estimate that it fails for $z\gtrsim0.9$. This agrees with Sec.~\ref{sec:term_z}, where a single pion next to the $\jpsi$ was found to cost $1-z\simeq0.1$. This limit is reached long before the quasi-exclusive region, $1-z\lesssim4\times10^{-3}$. Second, the theorem holds for the cross section integrated over $\PQT$, whereas most data have a lower cut on it. Third, it assumes that ``diffractive'' events are part of the sum over final states, whereas they are usually subtracted from the data.}

\subsection{A Monte Carlo estimate {of final-state-radiation effects on the semi-inclusive yield}}
\label{sec:z_mc}

Higher-order computations involving quarkonia are carried out on a case-by-case basis. For electron-proton collisions {at finite $Q^2$,
the first NLO computation was carried out by Sun and Zhang~\cite{Sun:2017wxk} but only for the CS vector channel up to $\alpha \alpha^3_s v^{0}$ and in the region $z < 0.9$.
The first complete NRQCD NLO computation including all the relevant CO channels for $ep\to\jpsi X$ up to $\alpha \alpha^2_s v^{3,4}$ with the final-state electron integrated out was presented in~\cite{Qiu:2020xum}. In Ref.~\cite{Echevarria:2025oab}, the one-loop hard function needed for $\alpha \alpha^2_s v^{3,4}$ computations was derived analytically. None of these computations however includes the smearing effect of the $2\to1$ contribution in $z$.}

We estimate this smearing with a different approach {than those explained above}. We generate parton-level events with \madgraph (\mgshort for short), which now allows for the production of bound states~\cite{ColpaniSerri:2025vdz,Maxia:2026ved}. The automation is limited to LO accuracy, but the generated events can be passed to general-purpose Monte Carlo tools such as \pythiaversion to simulate showering and hadronisation. Since we are interested in the smearing induced by the hadronisation of the $c\bar c$ pair into the $\jpsi$, we switch off initial-state radiation in \pythia, and keep all other settings at their default values. We use the {\tt NNPDF4.0} PDFs~\cite{NNPDF:2021njg} and the LDMEs of Ref.~\cite{Butenschoen:2011yh} (BK11-B) {which is the only NLO LDME set that can roughly account for the $J/\psi$ HERA data above $z > 0.6$~\cite{Sun:2017nly,Boer:2024ylx}. The other NLO LDME sets~\cite{Han:2014jya,Zhang:2014ybe,Gong:2012ug,Chao:2012iv,Bodwin:2014gia,Brambilla:2022rjd,Brambilla:2022ayc} generate  an excess compared to, for instance, the H1 HERA2 photoproduction data~\cite{H1:2010udv} starting from $z>0.5$ up to $z \lesssim 0.9$  where they deviate by up to one order of magnitude. At finite $Q^2$, comparisons can only be done at LO but the LDME fits of~\cite{Chao:2012iv,Zhang:2014ybe} were also shown to generate an excess compared to the leptoproduction H1 data~\cite{H1:2002xeb} at high $z$.} In our computations, the central scale is $\mu_{R,0}=\mu_{F,0}=\sqrt{M_\psi^2+Q^2}$, and the uncertainty bands correspond to the 7-point scale variation of \mgshort.

{Before showing predictions for EIC, we perform a comparison with the only attempt (made by H1 in 1999~\cite{H1:1999ujo}) to separate out the quasi-exclusive and semi-inclusive contributions, other than by a $z$ cut. Their approach was to set a minimum value of $M_X$ meant to reject most of the quasi-exclusive events. We refer to the next section for a complete discussion. \cf{fig:dz_mc_hera} shows this H1 dataset compared to the smeared $2\to1$ $\alpha \alpha_s v^{3,4}$ contribution along with a LO CS $\alpha \alpha^2_s v^{0}$ computation using the recently fit CS LDME of~\cite{Bertone:2026lhv}.}

\begin{figure}[!hbt]
  \centering
  \includegraphics[width=\linewidth]{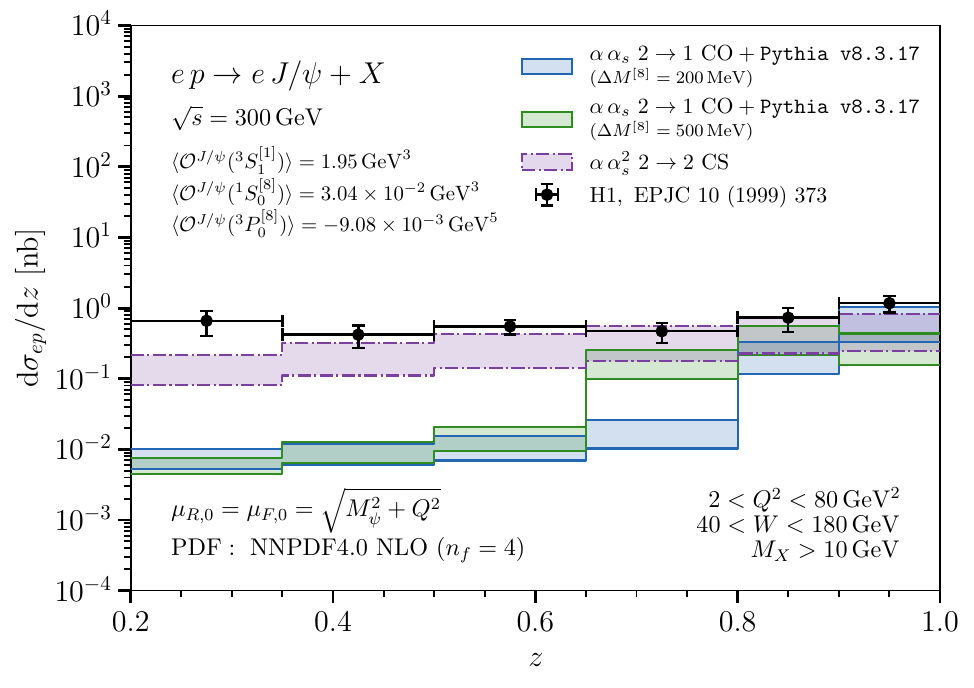}
  \vspace{-1.5em}
  \caption{{${\rm d}\sigma_{ep}/{\rm d}z$ for $\jpsi$ semi-inclusive production with a cut on the invariant mass of the residual $M_X$ at $\sqrt{s}=300$~GeV at HERA from H1~\cite{H1:1999ujo} compared to (blue and green band) LO ($\alpha \alpha_s$)+Parton Shower distributions from the $^1S_0^{[8]}$ and $^3P_J^{[8]}$ $2\to1$ channels, evaluated with \mgshort and \pythiaversion, without initial-state radiation and for two values of the CO masses
 and to a LO  ($\alpha \alpha_s^2$) CS $2\to2$ computation (purple band).
  The bands reflect the 7-point scale variation in both cases.
 }
  }
  \label{fig:dz_mc_hera}
\end{figure}

{\cf{fig:dz_mc_hera} shows three important features. First, the CO $2\to 1$ $\alpha \alpha_s v^{3,4}$ contributions (green or blue bands) using the BK11-B LDME set~\cite{Butenschoen:2011yh}  are compatible with the H1 data (with the $M_X$ cut) at the largest $z$, which is a prerequisite to use them for EIC projections. We however stress again that the hard scattering should in principle be considered at NLO ($\alpha \alpha_s^2$) but this is not yet available in the literature.

Second, the final-radiation effects of \pythiaversion smear the $\delta(1-z)$ peak of the CO contributions in line with the parametric estimates of Section \ref{sec:z_incl} depending on the assumed mass of the octet states, $M^{[8]}$. A sizeable smearing of the $z$ spectrum is indeed observed. While the parton-level events sit at $z=1$, as required by \ce{eq:LO21}, the energy fraction carried by the $\jpsi$ is modified during showering and hadronisation. This generates a plateau, particularly visible on \cf{fig:dz_mc_hera} for $\Delta M^{[8]}\equiv M^{[8]}_\psi-M_\psi=500$ MeV, a little less for 200 MeV. The plateau is a feature of the hadronisation model. It reflects the isotropy of the gluon emission in the bound-state rest frame, and its lower edge is set by $\Delta M^{[8]}$.
This smearing is very similar to that {occurring in feed-down} from heavier quarkonia (\ref{sec:excl_z}). For the CO state, the mass is a model parameter, and a larger mass generates a larger smearing. Ref.~\cite{Fleming:1997fq} suggests a smearing of the order of $v^2$; we checked that setting $\Delta M^{[8]}=600$~MeV places the lower edge of the plateau around $z\simeq0.7$.

Third, the CS $2\to 2$ $\alpha \alpha^2_s v^0$ contributions (without any smearing) also account well for the data at high $z$ as well as down to $z \simeq 0.4$. At low $z$, the LO CS contribution may be increased by feed-down from $\psip$ and $b$ hadrons, by resolved-photon contributions, which are however suppressed at $Q^2>2$~GeV$^2$, and by NLO corrections enhanced at large $\hat s$, which LO kinematics, $\hat s\geq M^2/z$, ties to low $z$~\cite{Lansberg:2023kzf}. This raises the outstanding question of how to disentangle them, but we leave this for a separate work.}

\begin{figure}[!hbt]
  \centering
  \includegraphics[width=\linewidth]{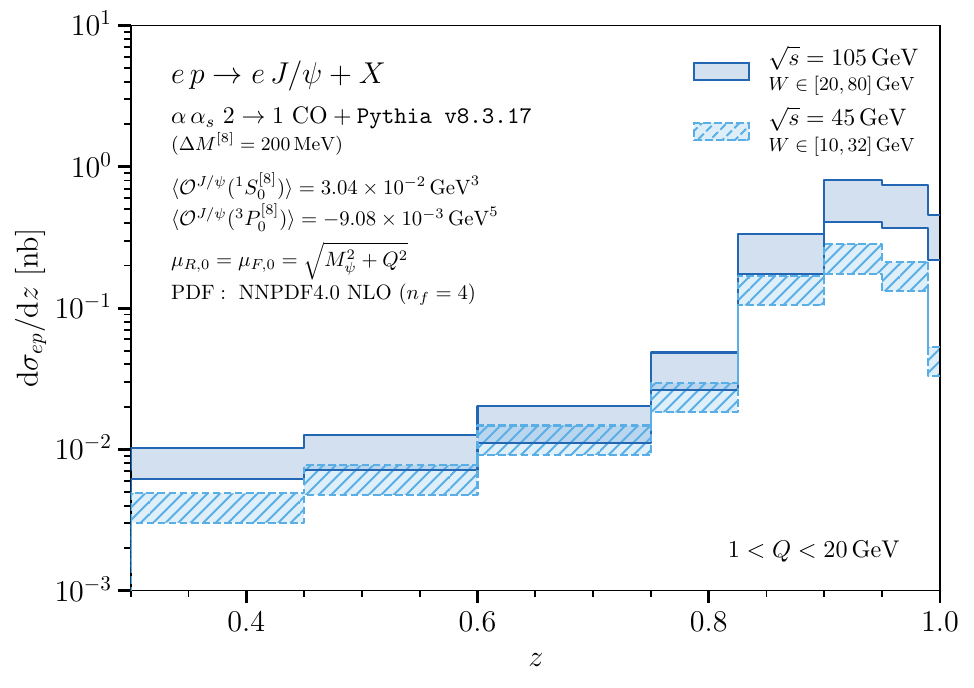}
  \vspace{-1.5em}
  \caption{Same as fig.~\ref{fig:dz_mc_hera} but at $\sqrt{s}=105$~GeV and $45$~GeV with $\Delta M^{[8]} = 200~{\rm MeV}$ only. The fiducial regions, given in the figure, are compatible with the EIC.
  }
  \label{fig:dz_mc}
\end{figure}

{Figure~\ref{fig:dz_mc} shows the resulting $z$ distributions for two EIC energies, $\sqrt{s}=105$~GeV and $45$~GeV, with the cuts in $Q$ and $W$ given in the figure. The same {observations can be made as for} the HERA plot. One small addition is that we have computed the cross section for the bin $0.99<z<1$ which shows the disappearance of the  peak at $z=1$ for the $\alpha \alpha_s v^{3,4}$ CO contributions. The cross sections shown in this plot are meant to guide future studies at the EIC without overlooking the presence of the CS contributions.}

{We note that the same smearing in $z$} is expected to affect the TMD observables, since it is an intrinsic feature of the {semi-inclusive} process, not a consequence of collinear factorisation. In TMD factorisation, it corresponds to the light-cone component of the soft momentum that \ce{eq:WTMD} neglects at leading power (Sec.~\ref{sec:factorisation_z}).

\subsection{From exclusive to quasi-exclusive production: feed-down and target effects}
\label{sec:z_excl}

By \ce{eq:zexcl} for $W > 30$ GeV, the strictly exclusive signal sits at $1-z\lesssim10^{-3}$.
Two classes of events that are not strictly exclusive {but quasi-exclusive (see Sec.~\ref{sec:terminology})} can nevertheless be selected as such {while they might populate lower $z$. Their kinematics is derived in \ref{sec:excl_z} and we discuss them here.}

\subsubsection{Feed-down from excited states}
The process $eN\to e\psip N$, followed by $\psip\to\jpsi\pi\pi$, is exclusive at the production level, but the soft pions may go unreconstructed. Up to corrections that are negligible at the energies considered here, the observed $\jpsi$ has
\begin{equation}
0.72\lesssim\frac{z_\psi}{z_{\psi(2S)}}\lesssim0.98\;,
\label{eq:zfeeddown}
\end{equation}
where the bounds correspond to the $\jpsi$ emitted backward and forward in the $\psip$ rest frame, for the dipion mass at threshold. This smearing is much larger than that of \ce{eq:zexcl}, and it is not suppressed by $1/W^2$. It completely overlaps with the region $1-z\sim v^2$ of the {semi-inclusive} CO contribution. It can nevertheless be removed by vetoing the pions or subtracted since the exclusive $\psip$ cross section is measurable and its decay is known, so that this feed-down contribution can be computed. {The fact that the ``elastic'' production of heavier charmonia followed by their decay into a $\jpsi$ can mimic semi-inclusive events at high $z$ was already noted in Refs.~\cite{Baier:1981zz,Merabet:1994sm}. We refer to Sec.~\ref{sec:experiment} for a summary of experimental data.}

Owing to $s$-channel helicity conservation, exclusively produced $\psip$ are polarised. The dominant decay, $\psip\to J/\psi\,\pi\pi$, proceeds mainly through an $S$ wave, so that the $J/\psi$ direction in the $\psip$ rest frame is nearly isotropic and the $z_\psi$ distribution is essentially insensitive to the polarisation of the $\psip$. The $J/\psi$ largely inherits it, however, which matters for the angular observables of Sec.~\ref{sec:polarisation}.

{In exclusive photoproduction, $\sigma(\psip)/\sigma(\jpsi)=0.146\pm0.010\,^{+0.016}_{-0.020}$~\cite{ZEUS:2022sxn}. In leptoproduction, the ratio rises with $Q^2$, to about $0.5$ for $24<Q^2<80$~GeV$^2$~\cite{ZEUS:2016awm}. With the branching fractions $\mathcal B(\psip\to\jpsi\pi\pi)=52.9\%$ and $\mathcal B(\psip\to\jpsi X)=61.5\%$~\cite{ParticleDataGroup:2024cfk}, the {feed-down} fraction amounts to $8$--$9\%$ of the directly produced exclusive $\jpsi$ yield in photoproduction, and to about {$25$--$30\%$} at the largest $Q^2$.}

\subsubsection{Target dissociation} For $\ell N\to \ell \Q Y$, with $Y$ a baryonic system of mass $M_Y$, the quarkonium is produced directly and
\begin{equation}
1-z=\frac{M_Y^2-M_N^2-t}{W^2+Q^2-M_N^2}\;.
\label{eq:zdiss}
\end{equation}

{For low-mass dissociation, $M_Y\lesssim2$~GeV, this shift is $\Delta z\simeq(M_Y^2-M_N^2)/W^2$${}\lesssim4\times10^{-3}$ for $W\gtrsim30$~GeV,  far below the width of the $z$ bins of any measurement. Target effects therefore do not smear the exclusive peak in any relevant way.}
Yet, the size of such contributions is not small. At HERA, low-mass proton dissociation rates are comparable to the exclusive (``elastic'') rates (Sec.~\ref{sec:experiment}).

{Overall, these events sit at $z\simeq1$ but are not described by the nucleon GPDs of \ce{eq:Wexcl}. As discussed in Sec.~\ref{sec:term_choice}, they can in principle be described by transition GPDs. For a single resonance, i.e. for $e N\to e \Q N^*$, the hadronic tensor has the same form as \ce{eq:Wexcl}. One should only replace the nucleon correlator by the transition correlator between $N$ and $N^*$~\cite{Diehl:2003ny,Frankfurt:1999fp,Diehl:2024bmd}. The same holds for a continuum state such as $N\pi$, whose transition GPDs contain the resonances as poles in $M_Y$~\cite{Diehl:2024bmd}. These transition GPDs are essentially unknown for gluons. In the spirit of Bloom--Gilman duality~\cite{Bloom:1970xb}, one nevertheless expects the resonance contributions, averaged over $M_Y$, to follow a smooth curve, but this has not been studied for gluon transition GPDs, and low-mass dissociation is described by models.}

\subsection{Summary}
\label{sec:z_summary}

{The different contributions populate the following regions in $z$:
\begin{itemize}
\item $1-z=\mathcal{O}(1)$, i.e., $M_X^2\sim W^2$, where sit the semi-inclusive $2\to2$ processes, including the CS one, described by collinear factorisation at finite $\PQT$, or by TMD factorisation for $\jpsi+$jet with a small imbalance. We however stress that the CS contribution matches the semi-inclusive data up to the next region;
\item $1-z\sim v^2$, i.e., $M_X^2\sim v^2W^2$, where sits the semi-inclusive CO $2\to1$ contribution, smeared by soft radiation. This is the region where TMD factorisation can apply, provided the shape functions resolve the light-cone component of the soft momentum. The feed-down from exclusive $\psip$ production populates the same region, $0.72\lesssim z\lesssim0.98$;
\item $1-z\lesssim\LQCD^2/(Q^2+M_\Q^2)$, i.e., $M_X^2\lesssim\LQCD^2/x$, where the twist expansion of the inclusive formulae breaks down (Sec.~\ref{sec:factorisation_relations});
\item $1-z$ of the order of a few GeV$^2/W^2$, i.e., $M_X^2$ of a few GeV$^2$, where sits quasi-exclusive production, i.e., exclusive production (GPDs) and low-mass target dissociation.
\end{itemize}

At HERA energies and low $Q^2$, the second region corresponds to $0.7\lesssim z\lesssim0.95$, the third one to $z\gtrsim0.99$ and the last one to $z\gtrsim0.999$. Provided that a solution is found to treat the CS semi-inclusive contribution, the inclusive leading-power formulae can therefore be compared with data only in $z$ bins that stay away from the last two regions, and are wide enough to average over many final states, i.e., $M_\Q(1-z)\gg\LQCD$.}%

\section{Existing measurements at high $z$}
\label{sec:experiment}

{High}-$z$ $\jpsi$ production has been measured in photoproduction and leptoproduction at fixed-target energies and at HERA. Table~\ref{tab:data} lists the measurements and their selections. For the purpose of this work, the key point is how each experiment separates ``inelastic'' from ``elastic'' (or ``diffractive'') events, since this decides which of the mechanisms of Sec.~\ref{sec:z} the data constrain. We keep the experiments' own terms in quotation marks; their relation to our quasi-exclusive and semi-inclusive classes is discussed in Sec.~\ref{sec:terminology}. {The most useful selections for us are those that constrain the target side, through the mass of the hadronic system or a rapidity gap, independently of $z$.} Three kinds of selection are in use:
\begin{enumerate}
\item[(a)] a cut in $z$, typically $z<0.9$ for the ``inelastic'' sample (or $z\geq0.95$ for the ``diffractive'' one), {with at most a minimum requirement on additional tracks or on the forward energy, which suppresses {``diffractive'' events} but is not converted into a constraint on the hadronic mass};
\item[(b)] a multiplicity or veto requirement: only the decay leptons in the main detector, and no activity in the forward detectors {, i.e., those close to the beam line on the nucleon side}. This bounds the mass $M_X$ of the unobserved system from above, at roughly the detector threshold;
\item[(c)] a direct constraint on the target side: a recoil detector, or a forward-energy cut converted into a cut on the mass $M_X$ of the hadronic system.
\end{enumerate}
Only (b) and (c) constrain the target. {Apart from the events whose recoil proton was identified in the recoil detectors of FTPS and E401 (Sec.~\ref{sec:fixedtarget}),} no measurement is exclusive in the strict sense $X=N$: the ``elastic'' samples are quasi-exclusive, and contain a residual proton dissociation, mostly with $M_X\lesssim1.6$~GeV, the threshold above which the dissociated system is seen in the forward detectors of H1~\cite{H1:2005dtp}. This remainder, $14\%$ on average in Ref.~\cite{H1:2005dtp}, {rising from $8\%$ at $t\simeq0$ to $35\%$ at $|t|\simeq1.2$~GeV$^2$, is subtracted with a Monte-Carlo simulation tuned to the forward detectors, in which $\rmd\sigma/\rmd M_X^2\propto M_X^{-\beta}$ above $M_X^2=3.6$~GeV$^2$~\cite{H1:2005dtp}. ZEUS restricts the dissociated system to $M_X\lesssim3$~GeV with its forward plug calorimeter, and subtracts a remainder of $(14.2\pm2.0^{+6.8}_{-3.6})\%$~\cite{ZEUS:2004yeh}.}

\subsection{Fixed-target experiments}
\label{sec:fixedtarget}

{The fixed-target data have limited statistics, cover small $Q^2$ (e.g.\ $\langle Q^2\rangle=1.5$~GeV$^2$ for the New Muon Collaboration (NMC)~\cite{NewMuonNMC:1990trn}), and were partly taken on nuclear targets. We therefore only summarise them, and single out the selections made on the target side independently of $z$: the recoil detectors of the Fermilab Tagged Photon Spectrometer (FTPS) and E401, and the track-based selection of NA14.}

{The European Muon Collaboration (EMC) (Fe, NH$_3$) and NA14 ($^6$Li) used nuclear targets.} {For a nucleus, production is called coherent when the nucleus remains in its ground state, and incoherent when its state changes~\cite{Bauer:1977iq}.} {Coherent production, the nuclear analogue of exclusive production, appears as a narrow forward peak in the $p_T^2$ distribution, with a slope set by the size of the nucleus, on top of the broader incoherent one~\cite{Bauer:1977iq,Klein:2019qfb}.}
\subsubsection{EMC}
{EMC measured $\jpsi$ production in $250$~GeV $\mu^+$--Fe~\cite{EuropeanMuon:1982fow} and $200$~GeV $\mu$--NH$_3$~\cite{EuropeanMuon:1991pgf} interactions. Events with $z\geq0.95$ were called ``diffractive''{~\cite{EuropeanMuon:1982fow}. In the NH$_3$ analysis, the ``inelastic'' region was defined by $z<0.95$ and $\PQT^2>0.1$~GeV$^2$~\cite{EuropeanMuon:1991pgf}.} About half of the Fe cross section lies at $z\geq0.95$. Coherent production on iron was subtracted in the bin $z\geq0.95$, $p_T^2<0.18$~GeV$^2$, where it amounts to $72\%$ of the incoherent cross section~\cite{EuropeanMuon:1982fow}. On the contrary, the NH$_3$ data are not corrected for coherence~\cite{EuropeanMuon:1991pgf}. For about $70\%$ of the Fe events, the scattered muon was not measured and $z$ relies on energy balance, i.e., on the hadronic energy measured in the calorimeter target~\cite{EuropeanMuon:1982fow}, whose poor resolution smears coherent events down to $z\simeq0.8$ at low $p_T^2$~\cite{EuropeanMuon:1991pgf}. No correction for this smearing was made~\cite{NA14:1986mdd}. The $\psip$ feed-down was not subtracted in either data set. With a nuclear target and a finite resolution in $z$, these data cannot discriminate between the mechanisms of Sec.~\ref{sec:z}; they are the only ones, however, to give $\rmd^2\sigma/\rmd z\,\rmd p_T^2$ up to $z=1$.}

The $Q^2$ dependence of the cross section was fitted with $1/(1+Q^2/M^2)^2$. The fitted mass depends on both $W$ and $z$: $M=2.9\pm0.3$ and $3.6\pm0.4$~GeV for $z\geq0.95$, and $2.3\pm0.2$ and $2.7\pm0.3$~GeV for $z<0.95$, at $\langle W\rangle\simeq13$ and $17$~GeV respectively~\cite{EuropeanMuon:1982fow}. A $z$ dependence of the dipole mass was also found by the Berkeley--Fermilab--Princeton (BFP) experiment, and is reproduced by the LO CS calculation~\cite{Baier:1981zz}. Indeed, the $Q^2$ dependence of the CS cross section does not factorise from that on $z$, $\PQT$ and $W$~\cite{Merabet:1994sm}.

\begin{table*}[!htb]
\centering\small
\renewcommand{\arraystretch}{1.4}
\begin{tabular}{@{}>{\raggedright}p{1.2cm}>{\raggedright}p{3.2cm}>{\raggedright}p{5.4cm}>{\raggedright\arraybackslash}p{6.4cm}@{}}
\toprule
Experiment & Process, range & Target-side constraint & High-$z$ content \\
\midrule
EMC~\cite{EuropeanMuon:1982fow} & $\mu$Fe, $E_\mu=250$~GeV, $10.7<W<19.4$~GeV & none; ``diffractive'' $\equiv z\geq0.95$; coherent nuclear correction at high $z$ & (a); acceptance from an iterative MC including resolution, no separate unfolding in $z$; $\psip$ not subtracted; half of the yield at $z\geq0.95$ \\
EMC~\cite{EuropeanMuon:1991pgf} & $\mu$NH$_3$, $E_\mu=200$~GeV, $9.7<W<18.4$~GeV & none & (a); $\rmd^2\sigma/\rmd z\,\rmd\PQT^2$ up to $z=1$, not corrected for coherence; ``inelastic'' range $z<0.95$, $\PQT^2>0.1$~GeV$^2$, chosen where the extracted gluon density is stable against the $z$ and $\PQT^2$ cuts; $\psip$ not subtracted (0--40\%) \\
NMC~\cite{NewMuonNMC:1990trn} & $\mu$H$_2$, $\mu$D$_2$, $E_\mu=280$~GeV, $10.7\leq W\leq21.2$~GeV & none; $0.2\leq z\leq0.9$, $0.1\leq\PQT^2\leq10$~GeV$^2$ & (a); $\psip$ ($<15\%$) and radiative effects not corrected \\
FTPS~\cite{Denby:1983az} & $\gamma$H, $10.7<W<17.4$~GeV, $\langle W\rangle\simeq14$~GeV & forward spectrometer (accompanying particles) and recoil detector & (b)+(c), and a category ``inelastic, $z<0.9$'' for comparison; $31\pm6\%$ of forward-elastic events are recoil-inelastic; efficiencies from MC; at high $z$, $z$ corrected on average for undetected energy; given with and without $\psip$ subtraction \\
NA14~\cite{NA14:1986mdd} & $\gamma\,^6$Li, $\langle W\rangle\simeq13$~GeV & accompanying particles: ``inelastic'' $\equiv$ at least one accompanying charged or neutral track & (b); $z$ distribution up to $z=1$, corrected for the smearing in $z$; $\psip\to\jpsi\pi\pi$ removed \\
H1~\cite{H1:1994nbr,H1:1996kyo} & $\gamma p$; $30<W<180$~GeV~\cite{H1:1994nbr}, $30<W<150$~GeV~\cite{H1:1996kyo} & only the two decay leptons in the trackers; Ref.~\cite{H1:1996kyo}: forward tags (LAr $>0.75$~GeV, proton tagger, forward muon detector) separate ``elastic'' from ``p-dissociative'' & (b); Ref.~\cite{H1:1994nbr}: ``elastic'' and p-dissociative not separated; Ref.~\cite{H1:1996kyo}: ``inelastic'' $\equiv$ $\geq1$ extra track and $0.45\leq z\leq0.9$, extrapolated to $z<0.9$ \\
ZEUS~\cite{ZEUS:1997wrc} & $\gamma p$, $50<W<180$~GeV ($90<W<180$~GeV for $ee$) & $0.4<z<0.9$ ($\mu\mu$) \& $0.5<z<0.9$ ($ee$); both channels: $>1$~GeV in a $35^\circ$ cone around the outgoing proton & (a); ``diffractive'' background ($8\pm2\%$ for $\mu\mu$, $4\pm1\%$ for $ee$) subtracted, as is resolved photoproduction; $\psip$ not subtracted \\
H1~\cite{H1:1999ujo} & DIS, $2<Q^2<80$~GeV$^2$, $40<W<180$~GeV ($40<W<160$~GeV for ``quasi-elastic'') & ``quasi-elastic'': two tracks, forward tagged or untagged; ``inelastic'': $M_X>10$~GeV & (b) for ``quasi-elastic'', (c) for ``inelastic''; only high-$z$ data with an $M_X$ cut instead of a $z$ cut \\
H1~\cite{H1:2002voc,H1:2002xeb} & $\gamma p$, $Q^2<1$~GeV$^2$, $60<W<240$~GeV; DIS, $2<Q^2<100$~GeV$^2$, $50<W<225$~GeV & $0.3<z<0.9$ ($\gamma p$: also $0.05<z<0.45$ at $120<W<260$~GeV); $\gamma p$: $\geq3$ extra tracks, $|\PQT|>1$~GeV; DIS: $\PQT^2>1$~GeV$^2$ & (a); ``diffractive'' $\psip$ not subtracted ($\gamma p$: 3\%, DIS: 6--20\% in $0.75<z<0.9$) \\
ZEUS~\cite{ZEUS:2002src} & $\gamma p$, $50<W<180$~GeV & $0.1<z<0.9$; $>1$~GeV in a $35^\circ$ cone around the outgoing proton & (a); visible cross section in $0.9<z<1$ for $|\PQT|>0$, 1 and 2~GeV, including the ``diffractive'' contribution \\
ZEUS~\cite{ZEUS:2005gxx} & DIS, $2<Q^2<80$~GeV$^2$, $50<W<250$~GeV & $0.2<z<0.9$; $>1$~GeV in a $35^\circ$ cone around the outgoing proton, and $\geq1$ extra track & (a); p-dissociative background ($6\pm1\%$) subtracted; also $\rmd\sigma/\rmd\log M_X^2$ \\
H1~\cite{H1:2010udv} & $\gamma p$, $Q^2<2.5$~GeV$^2$; DIS, $3.6<Q^2<100$~GeV$^2$; $60<W<240$~GeV & $0.3<z<0.9$, $|\PQT|>1$~GeV, $N_{\rm trk}\geq5$ & (a); backgrounds not subtracted \\
ZEUS~\cite{ZEUS:2012qog} & $\gamma p$, $60<W<240$~GeV & $0.1<z<0.9$, $|\PQT|>1$~GeV; $>1$~GeV in a $35^\circ$ cone around the outgoing proton, and $\geq1$ extra track & (a); ``diffractive'' background ($4.6\pm1.6\%$) subtracted \\
H1~\cite{H1:2013okq} & $\gamma p$, $25<W<110$~GeV, ``elastic'' and ``p-dissociative'' & two tracks only, calorimeter isolation; forward detectors and $|t|$; $M_Y<10$~GeV & (b)+(c) \\
\bottomrule
\end{tabular}
\caption{Existing measurements of $\jpsi$ leptoproduction and their selections or cuts. The selection types (a)--(c) are defined in the text. $W$ is the photon--nucleon centre-of-mass energy. For the fixed-target experiments, the cuts on the photon energy in the target rest frame ($\nu$, equal to $E_\gamma$ for real photons) are converted into $W$ at $Q^2=0$. $\PQT$ is the quarkonium transverse momentum with respect to the photon direction.}
\label{tab:data}
\end{table*}

\subsubsection{NMC}
{NMC measured ``inelastic'' $\jpsi$ production in $\mu$H$_2$ and $\mu$D$_2$ scattering at $E_\mu=280$~GeV, {with the cuts $0.2\leq z\leq0.9$ and $0.1\leq\PQT^2\leq10$~GeV$^2$}~\cite{NewMuonNMC:1990trn}. The $\psip$ feed-down, estimated to be below 15\%, was not subtracted.}

{The NMC $z$ distribution shown in Ref.~\cite{Merabet:1994sm}, taken from an unpublished thesis, exceeds the LO CS prediction for $z\gtrsim0.7$. The authors estimated that the feed-down from ``elastic'' $\psip$ production accounts for one third to one half of this excess in $0.75<z<0.9$, and noted that the FTPS and NA14 data, in which {``inelastic''} events were identified by additional tracks, are compatible with the CS prediction even at high $z$.}

\subsubsection{FTPS and E401}
The FTPS experiment measured $\jpsi$ photoproduction on hydrogen, at a mean photon energy of $105$~GeV, i.e., $\langle W\rangle\simeq14$~GeV, with a recoil detector around the target~\cite{Denby:1983az}. It classified events independently on the quarkonium side, in the spectrometer, and on the target side, in the recoil detector, and found that $31\pm6\%$ of the ``forward-elastic'' events have an ``inelastic'' recoil, i.e., correspond to target dissociation, in agreement with the $(30\pm4)\%$ found with {a recoil detector} by the earlier experiment E401 {in its hydrogen data}, for photon energies of 60--300~GeV, i.e., $10.7<W<23.7$~GeV~\cite{Binkley:1981kv}. These are the only fixed-target measurements in which the target side was identified independently of $z$.

\subsubsection{NA14}
The NA14 experiment at the CERN SPS measured $\jpsi$ and $\psip$ photoproduction on $^6$Li~\cite{NA14:1986mdd}, and obtained a $z$ distribution of ``inelastic'' events, defined by the presence of at least one charged or neutral track accompanying the $\jpsi$. For ``elastic'' events, coherent and incoherent production were separated by their $p_T^2$ slopes.

\subsection{HERA: ``inelastic'' samples}
\label{herainelastic}

All the HERA ``inelastic'' analyses~\cite{ZEUS:1997wrc,H1:2002voc,H1:2002xeb,ZEUS:2005gxx,H1:2010udv,ZEUS:2012qog} apply an upper cut $z<0.9$, often with an additional requirement on the track multiplicity or on the forward energy, explicitly to remove the ``diffractive'' contribution. Some examples:
\begin{itemize}
\item H1 DIS 2002~\cite{H1:2002xeb}: $0.3<z<0.9$ and $\PQT^2>1$~GeV$^2$ in the $\gamma^*p$ frame. The remaining ``diffractive'' $\jpsi$ background is estimated to be below 2\% and neglected, but the ``diffractive'' $\psip$ feed-down is estimated to amount to 6--20\% in the $0.75<z<0.9$ bin, and is not subtracted;
\item ZEUS DIS 2005~\cite{ZEUS:2005gxx}: $0.2<z<0.9$, no cut on $\PQT$, an energy deposit above 1~GeV in a $35^\circ$ cone around the outgoing-proton direction, and at least one track besides the decay muons and the scattered electron. Within these cuts, the cross section is also given as a function of $\log M_X^2$, where $M_X$ is the mass of the final state without the $\jpsi$ and the scattered electron;
\item H1 2010~\cite{H1:2010udv}: $0.3<z<0.9$, $|\PQT|>1$~GeV, in the $\gamma^*p$ frame for the DIS sample, $3.6<Q^2<100$~GeV$^2$, and at least five reconstructed tracks in the central detector, to suppress {``diffractive'' production}.
\end{itemize}

The only HERA measurement at $z>0.9$ that is corrected to a fixed mass of the hadronic system is the H1 DIS analysis of Ref.~\cite{H1:1999ujo}. Its ``inelastic'' selection is based on a forward-energy deposit, $E_{\rm fwd}>5$~GeV, converted into $M_X>10$~GeV, rather than on a $z$ cut\footnote{In photoproduction, ZEUS required an energy deposit above 1~GeV in a $35^\circ$ cone around the outgoing-proton direction, which in their simulation corresponds to a mass of the dissociative system above 4.4~GeV. Motivated by the colour-octet contribution expected at high $z$, they gave the visible cross section in $0.9<z<1$ for $p_T>0$, 1 and 2~GeV~\cite{ZEUS:2002src}. Unlike the H1 $M_X>10$~GeV sample, this cross section is not unfolded to a fixed mass and includes the {``diffractive''} contribution, which ZEUS could not separate reliably at $z>0.9$. Their differential ``inelastic'' cross sections are restricted to $z<0.9$.}. In the bin $0.9<z<1$, for $2<Q^2<80$~GeV$^2$ and $40<W<180$~GeV, $\rmd\sigma/\rmd z=1170\pm110\pm280$~pb for $M_X>10$~GeV, against $8350\pm390\pm2000$~pb for the ``inclusive'' selection (Table~6 of Ref.~\cite{H1:1999ujo}): about 86\% of the cross section in this bin has $M_X<10$~GeV, i.e., is dominated by {exclusive} and proton-dissociative production.

{H1 compared the NRQCD prediction of Ref.~\cite{Fleming:1997fq} with the $M_X>10$~GeV cross sections differential in $Q^2$, $\PQT^2$ and $W$, i.e., integrated over $z>0.2$, but not with the $z$ distribution, which could not be predicted near the endpoint at this order~\cite{Fleming:1997fq,H1:1999ujo}.} {Our comparison with the H1 $z$ distribution is presented in Sec.~\ref{sec:z_mc}.}
Since a $2\to 1$ CO (or $2\to 2$ CS) event fills the rapidity interval up to the quarkonium, {$M_X^2\simeq W^2(1-z)$ gives $M_X\sim15$--30~GeV for $1-z\sim0.03$--0.1 at $W\simeq100$~GeV, but only 7--13~GeV at $W=40$~GeV:. Hence, except at the lowest $W$,} such events end up in the $M_X>10$~GeV sample, and are absent from the ``quasi-elastic'' (two-track) one.

\subsection{HERA: ``elastic'' (quasi-exclusive) samples}

At HERA, exclusive $\jpsi$ production is identified by reconstructing the $\jpsi$ in its dilepton decay channels, mainly $\jpsi\to\mu^+\mu^-$, and by requiring the event to be consistent with $ep\to e\jpsi p$ with no additional particles~\cite{ZEUS:2004yeh,H1:2005dtp,H1:2013okq}. In electroproduction, the scattered electron is detected and used to reconstruct $Q^2$; in photoproduction, it escapes along the beam pipe. The outgoing proton is {not detected in these analyses}. Exclusivity is instead established by vetoing additional tracks and calorimetric activity, together with the requirement of little or no energy in the forward detectors, which signals a large rapidity gap. Since the proton receives only a small momentum transfer, the $\jpsi$ has a small transverse momentum, $p_T^2\simeq-t$, which provides an additional discriminator against semi-inclusive events. The residual proton dissociation, $ep\to e\jpsi Y$, is estimated with the forward detectors and Monte Carlo simulations, and subtracted. The selected samples are therefore quasi-exclusive, and the quoted ``elastic'' cross sections are exclusive only after a model-dependent subtraction.

Two points matter for the comparison with GPD-based predictions. First, {proton dissociation} is large: in H1 photoproduction~\cite{H1:2013okq}, {the ratio of the proton-dissociative cross section, for $M_X<10$~GeV (called $M_Y$ there), to the ``elastic'' one} decreases from about 1 to 0.8 between $W=30$ and $100$~GeV. A GPD-based prediction must therefore be compared with the ``elastic'' (MC-corrected) cross section, not with the ``quasi-elastic'' one, i.e., ``elastic'' plus low-{$M_X$} dissociation. Second, none of these analyses applies a $z$ cut: the selection is topological. {The one exception we found is the helicity analysis of Ref.~\cite{H1:2005dtp}, which adds proton-dissociative events, tagged in the forward detectors, and rejects ``non-diffractive'' ones by requiring $z>0.95$.} The measured $Q^2$ dependence~\cite{ZEUS:2004yeh,H1:2005dtp} and polarisation of these samples are used in Secs.~\ref{sec:q2_pol} and \ref{sec:polarisation}.

\subsection{Implications for future measurements}

{Apart from the single bin $0.9<z<1$ of the H1 $M_X>10$~GeV sample~\cite{H1:1999ujo},} no existing measurement separates the regions of Sec.~\ref{sec:z_summary} cleanly at $z>0.9$: the ``inelastic'' samples {otherwise} stop at $z=0.9$, and the exclusive ones are defined by topology, not by $z$. At the EIC, the region $z>0.9$ should therefore be measured without a $z$ cut, and split according to the mass of the hadronic system, i.e., into quasi-exclusive and semi-inclusive samples, or to the presence of a rapidity gap next to the quarkonium.
{The far-forward detectors give access to the outgoing proton, and thereby to a genuinely exclusive sample~\cite{AbdulKhalek:2021gbh}. Roman pots detect protons that carry more than about $60\%$ of the beam momentum at polar angles $\theta<5$~mrad, down to ten beam widths from the beam, and a spectrometer inside the first dipole magnet covers $5.5<\theta<20$~mrad~\cite{ATHENA:2022hxb,Chang:2021jnu}. Since $|t|\simeq(\theta E_p)^2$, the Roman pots reach $|t|\simeq1.9$~GeV$^2$ for a proton beam energy $E_p=275$~GeV, and $0.25$~GeV$^2$ for $E_p=100$~GeV. Protons with $0.25<x_L<0.6$ of the beam momentum, and neutrons and photons at $\theta<5.5$~mrad, are registered by off-momentum detectors and by a zero-degree calorimeter~\cite{AbdulKhalek:2021gbh}. For a lead target, these detectors allow one to veto $80$--$99\%$ of the incoherent $\jpsi$ events, depending on $|t|$, which suffices to isolate coherent production up to its first diffractive minimum~\cite{Chang:2021jnu}.}

\section{Separating the mechanisms: $Q^2$ dependence}
\label{sec:q2_pol}

As discussed in Sec.~\ref{sec:powercounting} and summarised in Table~\ref{tab:powercounting}, the exclusive signal is of twist four, i.e., suppressed by one power of $Q^2+M_\psi^2$ relative to the $2\to1$ CO process~\cite{Fleming:1997fq}, the origin of this suppression being discussed in Sec.~\ref{sec:factorisation_relations}. The fragmentation contribution, although of leading power, is neglected for the reasons given in Sec.~\ref{sec:powercounting}. Because of this different scaling, the CO contribution is expected to dominate over the exclusive signal at sufficiently large $Q$. Where the crossover occurs depends on the relative normalisation of the two contributions. The key question is therefore whether it falls within the $Q^2$ range covered at experiments such as HERA and EIC, or only at values of $Q^2$ where the expected event rates are too small to be measured. Both scalings are, however, modified by the gluon density and by the LDMEs, which we now discuss for each contribution in turn (Secs.~\ref{sec:q2_semi} and \ref{sec:q2_excl}), before comparing them (Sec.~\ref{sec:q2_comparison}).

As shown in Sec.~\ref{sec:factorisation}, \ce{eq:LO21} and below \ce{eq:Wexcl}, the gluon density is probed at the same momentum fraction in both channels,
\begin{equation}
x=\frac{M_\psi^2+Q^2}{W^2+Q^2}=\xB\Big(1+\frac{M_\psi^2}{Q^2}\Big),\label{eq:x_highz}
\end{equation}
i.e., the gluon momentum fraction in the $2\to1$ process and $\simeq2\xi$ in the exclusive one, up to corrections in $M_N^2/W^2$, here at the scale $\mu_F^2=M_\psi^2+Q^2$.
At fixed $W$, increasing $Q$ therefore has two competing effects: it moves the gluon to larger $x$, where its density is smaller, and to a higher scale where, at the small $x$ typically probed at HERA, the density grows through evolution.

\subsection{Semi-inclusive production}
\label{sec:q2_semi}

\subsubsection{LDME combination and $Q^2$ dependence}
At LO, the $2\to1$ cross section reads
\begin{equation}
\begin{aligned}
\frac{{\rm d}\sigma^{2\to1}_{ep}}{{\rm d}y\,{\rm d}Q^2}={}&
\frac{2\pi^2e_c^2\aem^2\alphas}{m_c\,y\,Q^2\,(Q^2+4m_c^2)^2}\,x f_g(x,\mu_F)\\
&\times\bigg\{\big[1+(1-y)^2\big]\,\sigma_T+2(1-y)\,\sigma_L\bigg\}\,,
\end{aligned}
\label{eq:co21ep}
\end{equation}
with $x$ given by \ce{eq:x_highz}.
The terms proportional to $1+(1-y)^2$ and $2(1-y)$ are the contributions
of transversely and longitudinally polarised photons, respectively,
\begin{align}
    \sigma_T & = \LDME{\psi}{\oneSzero{8}}
+\frac{3Q^4+8Q^2m_c^2+112m_c^4}{(Q^2+4m_c^2)^2}\,
\frac{\LDME{\psi}{{}^3P_0^{[8]}}}{m_c^2}\,, \\
    \sigma_L & = \frac{32\,Q^2m_c^2}{(Q^2+4m_c^2)^2}\,
\frac{\LDME{\psi}{{}^3P_0^{[8]}}}{m_c^2}\, ,
\end{align}
where $\LDME{\psi}{{}^3P_J^{[8]}}=(2J+1)\,\LDME{\psi}{{}^3P_0^{[8]}}$ has been used.
The $2\to1$ cross section thus probes the combination
\begin{equation}
M_{0,r_0}\equiv\LDME{\psi}{\oneSzero{8}} + r_0(Q^2,y)\,\frac{\LDME{\psi}{{}^3P_0^{[8]}}}{m_c^2}\,,
\end{equation}
where $r_0(0,y)=7$ and $r_0(Q^2,y)\to3$ for $Q^2\gg m_c^2$, independently of $y$.
In the small-$y$ limit (i.e., neglecting the longitudinal-interference term of Ref.~\cite{Fleming:1997fq}), \ce{eq:co21ep} and the expressions of $\sigma_T$ and $\sigma_L$ give
\begin{equation}
\begin{aligned}
\sigma^{2\to1}_{\gamma^*p}={}&\frac{4\pi^3e_c^2\aem\alphas}{m_c\,(Q^2+4m_c^2)^2}\,x f_g(x,\mu_F)  M_{0,r_0(Q^2)}
\end{aligned}
\label{eq:co21}
\end{equation}
with $r_0(Q^2)\equiv\frac{3Q^2+28m_c^2}{Q^2+4m_c^2}$.

The LDME set we use, BK11-B~\cite{Butenschoen:2011yh}, extracted without feed-down contributions, gives $\langle {\cal O}_\psi[^1 S_0^{(8)}] \rangle = 3.04\cdot10^{-2}\,{\rm GeV}^3$ and $\langle {\cal O}_\psi[^3 P_0^{(8)}] \rangle = -9.08\cdot10^{-3}\,{\rm GeV}^5$; for the CS state we use $\langle {\cal O}_\psi[^3 S_1^{(1)}] \rangle = 1.95\,{\rm GeV}^3$~\cite{Bertone:2026lhv}. The adopted (NLO) set presents a sign difference between the $^1 S_0^{(8)}$ and $^3 P_0^{(8)}$ states, which is the only way to tune the NRQCD predictions to photoproduction and hadroproduction data simultaneously~\cite{Butenschoen:2011yh,Lansberg:2019adr,Boer:2024ylx}. {With $m_c=1.5$~GeV, the ${}^3P_0^{[8]}$ term cancels $93\%$ of the $\oneSzero{8}$ one at $Q^2=0$, $83\%$ at $Q^2=2$~GeV$^2$, $65\%$ at $10$~GeV$^2$ and $45\%$ at $80$~GeV$^2$: $M_{0,r_0}$ grows from $2.2\cdot10^{-3}$ to $5.1\cdot10^{-3}$, $1.1\cdot10^{-2}$ and $1.7\cdot10^{-2}$~GeV$^3$, i.e., by a factor of about 3 over the range $2\lesssim Q^2\lesssim80$~GeV$^2$ of the HERA electroproduction analyses~\cite{H1:2002xeb,ZEUS:2005gxx}. For a single CO state, the corresponding factor is $1$.} This lifting of the cancellation causes the semi-inclusive cross section to fall more slowly with $Q^2$ than expected. Hence, measurements of the $Q^2$ dependence at high $z$ would constrain $\LDME{\psi}{\oneSzero{8}}$ and $\LDME{\psi}{{}^3P_0^{[8]}}$ separately, which photoproduction alone cannot do. A word of caution is however needed, as NRQCD analyses {including the CO contributions} at finite $Q^2$ are only available at LO~\cite{Sun:2017nly}.

\subsubsection{$z$ dependence at large $Q^2$ and the CS contribution}
The CO yield is however not the only important semi-inclusive contribution at high $z$. The photon–gluon fusion cross sections in the limit $Q^2 \gg M_{\cal Q}^2$ and  $\PQT^2$ have been calculated in Ref.~\cite{Copeland:2023qed}. For the $2\to 1$ CO channel, they read
\begin{equation}
    \begin{aligned}
        \frac{{\rm d}\sigma( ^1S_0^{[8]})}{{\rm d}x \, {\rm d}z \, {\rm d}Q^2 \, {\rm d} \PQT^2} \approx & \; \frac{32\pi^3 z \aem^2 \alphas}{9MQ^6 (2-z)^3}\left(1-y+\frac{y^2}{2}\right)  \delta(1-z)  \\
        & \quad \times\delta^{(2)}(\PQT)  f_g(x (2-z),\mu_F)\\
        &\quad  \times \langle {\cal O} ^\psi [^1S_0^{[8]}]\rangle   \; ,
    \end{aligned}
    \label{eq:cop1S0}
\end{equation}
and
\begin{equation}
    \begin{aligned}
        \frac{{\rm d}\sigma(^3P_0^{[8]})}{{\rm d}x \, {\rm d}z \, {\rm d}Q^2 \, {\rm d}\PQT^2} \approx& \; \frac{64\pi^3 z \aem^2 \alphas}{9M^3 Q^6 (2-z)^5}\left[ y^2 \left(8+z(3z-8) \right) \right . \\
        & \left . \quad +8(1-y) (2-z) -2(1-y)z(2-z)^2 \right] \\
        & \quad \times \delta(1- z)\delta^{(2)}(\PQT)f_g(x(2-z),\mu_F) \\
        & \quad \times \langle {\cal O} ^\psi [^3P_0^{[8]}]\rangle  \, ,
    \end{aligned}
    \label{eq:cop3P0}
\end{equation}
{where $y$ and  $Q^2$ are related by $Q^2 = s y\xB$, which is valid when the nucleon and lepton masses are negligible  compared to $\sqrt{s}$}.
 The LO expression for the $2\to2$ CS channel is given by
\begin{equation}
    \begin{aligned}
        \frac{{\rm d}\sigma (^3S_1^{[1]})}{{\rm d}x \, {\rm d}z \, {\rm d}Q^2 \, {\rm d}\PQT^2} \approx& \; \frac{512\pi (1- z) \aem^2 \alphas^2}{243M Q^6 z (2-z)^2[\PQT^2+(1-z)^2M^2]^2} \\
        & \quad   \times   \left(1-y+\frac{y^2}{2} \right) \,f_g(x,\mu_F)  \langle {\cal O} ^\psi [^3S_1^{[1]}]\rangle\ \\
        & \quad \times\left\{\PQT^2+(1- z)^2M^2[(1-z)^2 +1 ]\right\}  \, .
    \end{aligned}
    \label{eq:copCS}
\end{equation}
{Two features matter here. First, as already listed in Table~\ref{tab:powercounting}, both contributions scale as $1/Q^6$ in $\rmd\sigma_{ep}/\rmd Q^2$. In turn, the CS contribution, of the same twist as the CO one, follows the same $Q^2$ dependence up to the LDME combination, the running of $\alphas$ and the gluon density. Second, as already discussed in Sec.~\ref{sec:z}, they populate different regions. While the CO contribution, which sits at $z=1$ and $\PQT=0$, is spread over $1-z\sim v^2$ by the shape functions, the CS contribution extends over $1-z=\mathcal{O}(1)$.

\ce{eq:copCS} is the leading term for $Q^2\gg M_\psi^2$ and $Q^2\gg\PQT^2$ at fixed $z$. It neglects $(1-z)Q^2$ compared with $\PQT^2$ in the propagators. As $z\to1$, the typical $\PQT^2$ is of order $(1-z)Q^2$, and \ce{eq:copCS} no longer applies. Near $z=1$, we have checked that the exact LO CS cross section, integrated over $\PQT$, tends to a finite value. Its $\PQT$ distribution peaks at $\PQT^2\sim(1-z)(M_\psi^2+Q^2)$. The resulting rise of $\rmd\sigma/\rmd z$ towards $z=1$ is steep at $Q^2\simeq0$ and flattens as $Q^2$ grows. The CS cross section vanishes as $1-z$ only at fixed $\PQT$, or with a lower cut on $\PQT$.  This LO endpoint behaviour is not a robust prediction.
In photoproduction, relativistic corrections enhance the high-$z$, low-$\PQT$ region~\cite{Jung:1993cd,Kramer:1995nb}, and the NLO CS computation is not under control for $z\to1$ and $\PQT\to0$. In this region, large negative NLO corrections dominate, and multiple soft-gluon emission must be resummed~\cite{Kramer:1995nb}. At finite $Q^2$, the NLO CS cross section is only known for $z<0.9$~\cite{Sun:2017wxk} and, to our knowledge, relativistic corrections to the CS cross section at finite $Q^2$ have not been computed. A CS prediction for the region of high $z$ and low $\PQT$ beyond LO in $\alpha_s$ or with $v^2$ corrections is therefore not available yet.
}

\subsection{Quasi-exclusive production}
\label{sec:q2_excl}
The exclusive cross section is computed with GPDs in collinear factorisation at NLO, following Ref.~\cite{Flett:2021ghh}, with {\tt CT18NLO}~\cite{Hou:2019efy} and the central scales $\mu_F = \mu_R = \sqrt{M_\psi^2 + Q^2}$.
As summarised in Table~\ref{tab:powercounting}, $\sigma^{\rm excl}_{\gamma^*p}$ falls as $1/(Q^2+M_\psi^2)^3$ at leading power~\cite{Brodsky:1994kf}, and depends quadratically on the gluon density, $\sim [x f_g(x,\mu_F)]^2$~\cite{Brodsky:1994kf,Frankfurt:1997fj}, as already noted in Sec.~\ref{sec:powercounting}.
The gluon-density effects described below \ce{eq:x_highz} therefore affect the exclusive $Q^2$ dependence twice as much as the semi-inclusive one.
The same counting applies to the other quasi-exclusive contributions: dissociation into a nucleon resonance, described by transition GPDs (Sec.~\ref{sec:term_choice}), and exclusive $\psip$ production followed by $\psip\to\jpsi\pi\pi$ (Sec.~\ref{sec:z}) are of the same twist, and differ only in their normalisation.

\subsection{Comparison}
\label{sec:q2_comparison}

{\cf{fig:Q2distribution_HERA} compares the $Q^2$ dependence of the semi-inclusive contributions with that of the exclusive one of Sec.~\ref{sec:q2_excl}, and with ZEUS~\cite{ZEUS:2004yeh} and H1~\cite{H1:2005dtp} data. The semi-inclusive $2\to1$ CO contribution is obtained at LO+PS with \mgshort\ and \pythia, as in Sec.~\ref{sec:z_mc}, and the $2\to2$ CS contribution at LO with \mgshort, both with {\tt NNPDF4.0}~\cite{NNPDF:2021njg} and the same central scales. For the CO contribution, we use the BK11-B LDMEs (Sec.~\ref{sec:q2_semi}) and again consider two values of the CO mass shift, $\Delta M^{[8]}=200$ and $500$~MeV. The semi-inclusive and exclusive CS predictions use the same CS LDME (Sec.~\ref{sec:q2_semi}).}

\begin{figure}[!hbt]
  \centering
  \includegraphics[width=\linewidth]{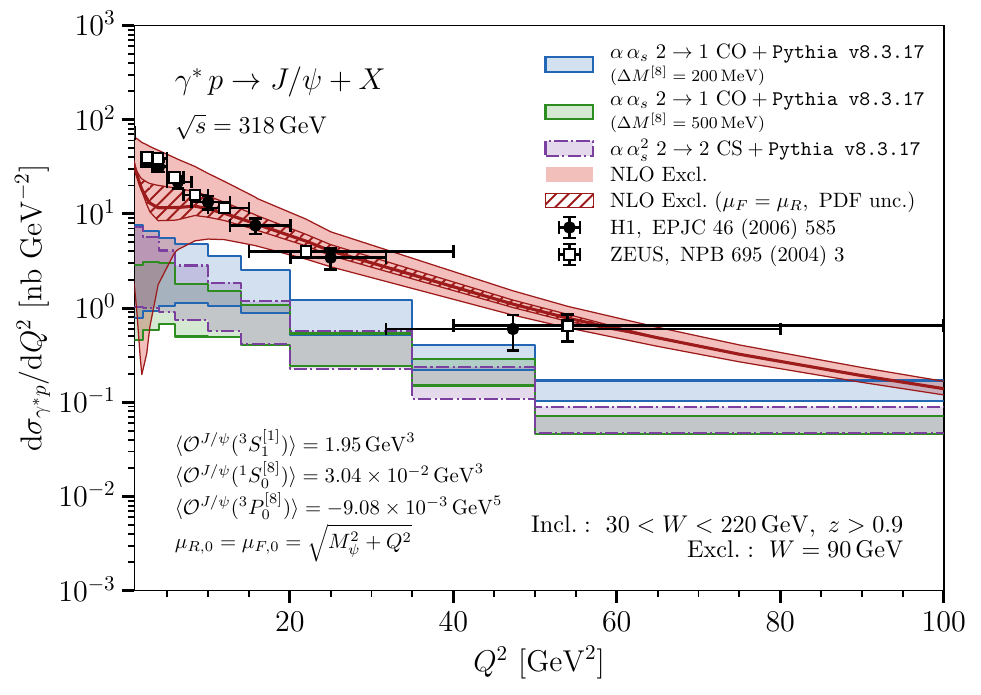}
  \vspace{-1.5em}
  \caption{
 $Q^2$ distributions of semi-inclusive and exclusive $\jpsi$ production in $\gamma^* p$ collisions at $\sqrt{s}=318$~GeV, compared with HERA exclusive data from ZEUS~\cite{ZEUS:2004yeh} and H1~\cite{H1:2005dtp}. The semi-inclusive bands are for $30<W<220$~GeV and $z>0.9$: $2\to1$ CO contribution, obtained with \mgshort\ and \pythia\ with the BK11-B LDMEs~\cite{Butenschoen:2011yh}, for $\Delta M^{[8]}=200$~MeV (blue) and $500$~MeV (green), and $2\to2$ CS contribution (purple), obtained with \mgshort\ at LO, with {\tt NNPDF4.0}; the bands show the 7-point scale variation. The exclusive prediction, at $W=90$~GeV, is based on Ref.~\cite{Flett:2021ghh} with {\tt CT18NLO}, including factorisation-scale (solid red) and PDF (hatched red) uncertainties. Both CS predictions use $\langle{\cal O}_\psi[{}^3S_1^{(1)}]\rangle=1.95$~GeV$^3$~\cite{Bertone:2026lhv}. All predictions use the central scales $\mu_R=\mu_F=\sqrt{M_\psi^2+Q^2}$.  }
  \label{fig:Q2distribution_HERA}
\end{figure}

{The fiducial regions differ slightly. For the semi-inclusive contributions, we take $30<W<220~{\rm GeV}$, the ZEUS fiducial region~\cite{ZEUS:2004yeh}, and impose $z>0.9$ to select the endpoint region. For the exclusive contribution, we take the central value $W = 90~{\rm GeV}$.}\footnote{The value $W = 90~{\rm GeV}$ is the average $\langle W\rangle$ quoted by ZEUS for its measurement in the range $30<W<220~{\rm GeV}$ ($J/\psi \to e^+e^-$ channel)~\cite{ZEUS:2004yeh}. The exclusive prediction is evaluated at this value, whereas the semi-inclusive predictions, obtained by Monte Carlo integration, are integrated over the full range.}
{The dependence of the comparison on this cut is discussed in App.~\ref{app:zcut}, with $z>0.7$, $0.8$ and $0.95$.}

We fit the power-law fall-off of both cross sections with the ansatz $\sigma(Q^2) = A\,(Q^2 + M_\psi^2)^{-n}$ for $Q^2 > 50~{\rm GeV}^2$.

For the exclusive cross section we find $n_{\rm NLO}^{\rm excl.} =  3.15$ at NLO,

while for the semi-inclusive cross section we take $Q^2 > 50~{\rm GeV}^2$ to have more statistical stability and find $n_{\rm LO+PS}^{\rm incl.} = 1.92~(2.00)$ for $\Delta M^{[8]} = 200~(500)~{\rm MeV}$.\footnote{For the semi-inclusive cross section we use finer binning than in the figure, to avoid bin-smearing effects that would distort the fitted slope.}

The deviation of these exponents from the naive power counting can be traced back to {the effects described below \ce{eq:x_highz}, and, for the semi-inclusive CO one, to the lifting of the LDME cancellation (Sec.~\ref{sec:q2_semi}).}

For the same reason, the exponents quoted above should be regarded as effective values. Both the gluon density and the running coupling, $\alphas(\mu_R)$ with $\mu_R^2=M_\psi^2+Q^2$, make the local slope depend on $Q$: at small $x$, the growth of $xf_g$ with $\mu_F$ flattens the $Q^2$ dependence, whereas each power of $\alphas(\mu_R)$ steepens it by $\Delta n\simeq\beta_0\alphas/(4\pi)\approx0.1$--$0.2$. The fitted $n$ therefore depends on the range used.

\subsection{A test of the LDME cancellation}
\label{sec:q2_cancellation}

The H1 measurement discussed in Sec.~\ref{herainelastic} constrains the $2\to1$ yield: the $M_X > 10$ GeV cross section in $0.9 < z < 1$ amounts to about 16\% of the low-$M_X$ (quasi-exclusive) remainder. H1 found the prediction of Ref.~\cite{Fleming:1997fq}, whose LDMEs have no cancellation, too large by up to a factor of 3 for $M_X>10$~GeV, with differences increasing towards low $Q^2$~\cite{H1:1999ujo}.%

{If a cancellation between $\oneSzero{8}$ and $\threePJ{8}$ is the only way for sizeable CO LDMEs to remain compatible with these data, the $Q^2$ dependence becomes a decisive test: the cancellation, effective at $Q^2\simeq0$, is undone at $Q^2\gg M_\psi^2$ (Sec.~\ref{sec:q2_semi}), and the CO $2\to1$ yield must then rise relative to the exclusive one.

The CS contribution, of the same twist as the CO one, also rises relative to the exclusive one as $Q^2$ grows, although less than the CO one, since it does not benefit from the lifting of the LDME cancellation. Only an excess over the CS prediction is therefore a CO signature.
This requires a sample from which the quasi-exclusive contribution has been removed (Sec.~\ref{sec:experiment}) but also robust CS predictions at high $z$ and low $\PQT$ that are still missing (Sec.~\ref{sec:q2_semi}). With such predictions, the $(z,\PQT)$ distribution, rather than a cut at $z>0.9$, would offer the best separation. At larger $x$, as probed at the EIC at its lower energies, $xf_g$ depends much less on the scale. The $Q^2$ dependence then reflects more directly the different twists of the semi-inclusive CO and exclusive contributions, and the change of the CO LDME combination, making $Q^2$ a cleaner discriminant between them.}

\subsection{$Q^2$ reach at the EIC}
\label{sec:q2_eic}
The expected number of reconstructed exclusive events in the $i$-th $Q^2$ bin can be estimated as
\begin{equation}
N_i=\mathcal{L}\,\Delta Q_i^2\,\Gamma(y_i,Q_i^2)\,\sigma_{\gamma^*p}(Q_i^2,W)\,\mathrm{Br}(\Q\to\mu^+\mu^-)\,\varepsilon\;,
\end{equation}
where $\mathcal{L}$ is the integrated $ep$ luminosity, $\Delta Q_i^2$ the bin width, $\sigma_{\gamma^*p}$ the cross section of \cf{fig:Q2distribution_HERA} at the bin centre, and $\varepsilon$ the overall acceptance and reconstruction efficiency. The differential cross section,
\begin{equation}
\frac{{\rm d}\sigma(ep\to e\Q p)}{{\rm d} Q^2 {\rm d} y}=\Gamma(y,Q^2)\,\sigma_T\,[1+\epsilon R(Q^2)],
\label{eq:excl_ep}
\end{equation}
where $R=\sigma_L/\sigma_T$ is the ratio of the longitudinal to transverse $\gamma^* p$ cross sections {in the helicity frame}, $\epsilon=2(1-y)/[1+(1-y)^2]$ is the photon polarisation parameter, $y=(W^2+Q^2-M_N^2)/(s-M_N^2)$, and
\begin{equation}
\Gamma(y,Q^2)=\frac{\aem}{2\pi}\Big(\frac{1+(1-y)^2}{y\,Q^2}-\frac{2m_e^2\,y}{Q^4}\Big)\;.
\end{equation}
We obtain the yields of Table~\ref{tab:EIC_events} for $\mathcal{L}=10$~fb$^{-1}$, $\mathrm{Br}=0.0596$, $\varepsilon=0.2$, $E_e=18$~GeV and $E_p=275$~GeV.\footnote{The constant efficiency $\varepsilon=20\%$ is a simplified proxy for the combined acceptance and reconstruction effects, which would otherwise be determined from a detector simulation. The event numbers should be regarded as indicative and conservative. The EIC Yellow Report~\cite{AbdulKhalek:2021gbh} gives the expected event counts for an integrated luminosity of $100~{\rm fb}^{-1}$.
}
At $Q^2=25$~GeV$^2$, about 50 events are expected per GeV$^2$.

\begin{table}[!h]
\centering\small
\begin{tabular}{@{}cc|cc@{}}
\toprule
$Q^2$ [GeV$^2$] & $N$ & $Q^2$ [GeV$^2$] & $N$\\
\midrule
8.4 & 464 & 25 & 50\\
10 & 362 & 47.3 & 7\\
12 & 269 & 50 & 6\\
16 & 152 & 75 & 2\\
22 & 73 & 100 & 0.4\\
\bottomrule
\end{tabular}
\caption{Expected number of reconstructed exclusive $\jpsi$ events per $1$~GeV$^2$ bin in $Q^2$, for $10$~fb$^{-1}$ at the EIC ($E_e=18$~GeV, $E_p=275$~GeV), using the NLO prediction.
}
\label{tab:EIC_events}
\end{table}

\section{Separating the mechanisms: polarisation}
\label{sec:polarisation}

\subsection{Exclusive production}
\begin{figure}[h!]
  \centering
  \includegraphics[width=\linewidth]{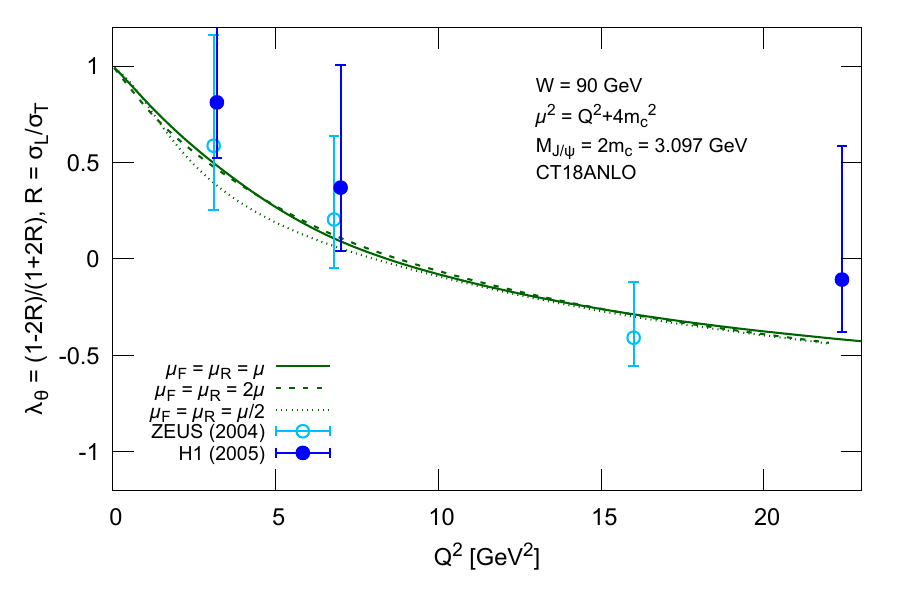}
  \caption{Polarisation parameter $\lambda_\theta=(1-2R)/(1+2R)$, with $R=\sigma_L/\sigma_T$, of exclusive $\jpsi$ electroproduction as a function of $Q^2$, compared with HERA data~\cite{ZEUS:2004yeh,H1:2005dtp}. The HERA samples have no $z$ cut: exclusivity is established by the experimental setup (rapidity gap).
  }
  \label{fig:Lambda}
\end{figure}

In exclusive production, the polarisation of the photon is transferred to the quarkonium $\Q$, by virtue of $s$-channel helicity conservation, established at HERA. In the helicity frame, the polar-angle parameter of the decay distribution is then $\lambda_\theta=(1-2R)/(1+2R)$, where $R$ is the ratio of the longitudinal to transverse cross sections {of \ce{eq:excl_ep}}. It tends to $-1$ as $R$ increases with $Q^2${: exclusive production is predicted to yield longitudinally polarised $\Q$ for $Q^2\gg M_\Q^2$~\cite{Brodsky:1994kf,Frankfurt:1997fj}, with $\sigma_L/\sigma_T\simeq Q^2/M_\Q^2$ in the nonrelativistic limit, up to corrections from the motion of the heavy quarks in the $\Q$~\cite{Frankfurt:1997fj}}. Figure~\ref{fig:Lambda} shows our prediction, compared with HERA data~\cite{ZEUS:2004yeh,H1:2005dtp}. In the ratio, the PDF uncertainty cancels, and the scale dependence of the coefficient functions largely cancels.

\subsection{Semi-inclusive production}
The semi-inclusive CO contribution behaves differently.
{The} $\mathcal{O}(\alphas)$ CO mechanism predicts unpolarised $\Q$ in this limit~\cite{Fleming:1997fq}. For the $\oneSzero{8}$ state, the $\Q$ is unpolarised at any $Q^2$: the pair has no spin, and the chromomagnetic and isotropic soft-gluon
transition to the $\threeSone{1}$ state does not, at leading order in $v$, single out a spin direction. For the $\threePJ{8}$ states, the polarisation at finite $Q^2$ depends on the photon polarisation and on the relative weights of $J=0,1,2$.

The polarisation of the CS contribution at finite $Q^2$ was predicted in Ref.~\cite{Baier:1981zz}, in the helicity frame, for $z<0.7$ and $0.7<z<0.9$. That work showed explicitly that the CS mechanism does not conserve $s$-channel helicity: $\lambda_\theta$ differs from the value obtained by transferring the photon helicity to the $\jpsi$. The prediction agreed with the central values of the BFP measurement, whose uncertainties were too large to be conclusive~\cite{Baier:1981zz}. EMC found decay distributions consistent with flat in the helicity frame, but a significant polarisation along the virtual-photon direction in the Gottfried--Jackson frame~\cite{EuropeanMuon:1982fow}. The relation $\lambda_\theta=(1-2R)/(1+2R)$, valid for the exclusive signal, thus does not apply to a semi-inclusive sample. A calculation of the polarisation also requires the full leptonic tensor~\cite{Sun:2017nly}. {In photoproduction, the NLO corrections change the CS polarisation qualitatively: the $\jpsi$, transverse at LO at large $\PQT$, becomes mostly longitudinal~\cite{Artoisenet:2009xh}, and the $z$ dependence of the polarisation parameters is not predicted reliably at this order~\cite{Chang:2009uj}.} Polarisation predictions in the CSM and NRQCD were given in~\cite{Boer:2024ylx}; however, they combine LO short-distance cross sections with LDMEs extracted at NLO. A consistent NLO polarisation calculation, and a full NLO NRQCD treatment, remain to be done.

\subsection{Discrimination}
{A measurement of $\lambda_\theta$ as a function of $Q^2$ at high $z$ would thus discriminate between quasi-exclusive production, with $\lambda_\theta$ following \cf{fig:Lambda}, and semi-inclusive production. At high $z$, the measured polarisation at HERA is consistent with exclusive production. Removing this contribution, e.g.\ with a cut $M_X > 10\,\mathrm{GeV}$, which eliminates quasi-exclusive production, together with a careful subtraction of the proton-dissociative events that survive the cut, would allow a comparison with semi-inclusive predictions. In the remaining high-$z$ region the CO and CS contributions are of similar size, see Fig.~\ref{fig:dz_mc_hera}, so the polarisation could in principle discriminate between them, once the CS polarisation is known at NLO in this region.}

\section{Separating the mechanisms: azimuthal modulations}
\label{sec:azimuthal}
{In the TMD description of the CO $2\to1$ process at $z=1$, a $\cos2\phi$ modulation arises from linearly polarised gluons~\cite{Mukherjee:2016qxa,Bacchetta:2018ivt,Bor:2022fga,Maxia:2025zee}, while the $\cos\phi$ modulation is suppressed by $|\PQT|/Q$~\cite{Boer:2020bbd}. The CS $2\to2$ process, however, produces both modulations with unpolarised gluons, through the recoil of the $\Q$ against the emitted gluon~\cite{Korner:1982fm,Merabet:1994sm}. Their coefficients vanish kinematically, that of $\cos2\phi$ as $\PQT^2$ and that of $\cos\phi$ as $(Q^2)^{1/2}|\PQT|$~\cite{Korner:1982fm}. For $\PQT^2\geq0.5$~GeV$^2$ and $z\leq0.95$, the $\cos2\phi$ coefficient stays small at all $Q^2$, whereas the $\cos\phi$ one grows in magnitude with $Q^2$~\cite{Korner:1982fm}. }

{Both were measured in fixed-target experiments: with $\rmd\sigma/\rmd\phi\propto1+B\cos\phi+C\cos2\phi$, NMC found $B=-0.13\pm0.08$ and $C=-0.02\pm0.08$ at $\langle Q^2\rangle=1.5$~GeV$^2$, in agreement with the LO CS prediction, $B=-0.14$ and $C=-0.08$~\cite{NewMuonNMC:1990trn,Korner:1982fm}, and EMC found values consistent with the CS model within larger uncertainties~\cite{EuropeanMuon:1982fow}. These terms also matter for azimuthally integrated cross sections whenever the transverse momentum or rapidity of the $\Q$ is constrained in the laboratory frame~\cite{Zhang:2017dia,Sun:2017nly}.

In light-hadron SIDIS, the descriptions of azimuthal modulations at low and high transverse momentum match for some observables but not for others, with consequences for factorisation beyond leading twist~\cite{Bacchetta:2008xw}. Note however, that for the $\Q$, the CS modulations live at $z<1$ and the TMD ones close to unity. }

{In quasi-exclusive production, $s$-channel helicity conservation, found to hold for exclusive $\jpsi$ production at HERA within uncertainties~\cite{H1:2005dtp}, implies a flat $\phi$ distribution, but double helicity-flip amplitudes, which involve the gluon helicity-flip GPDs~\cite{Hoodbhoy:1998vm}, i.e., the off-forward counterpart of $h_1^{\perp g}$, generate a $\cos2\phi$ term. Although suppressed by $|t|/Q^2$ in collinear factorisation, $\langle\cos2\phi\rangle$ is predicted to be of a few per cent at small $x$, where it arises from the elliptic gluon Wigner distribution~\cite{Hatta:2017cte,Boer:2024ylx}, and twist-three gluon GTMDs give further contributions~\cite{Bhattacharya:2026qnd}. Since the CS and CO contributions are of similar size at high $z$ (\cf{fig:dz_mc_hera}), and the quasi-exclusive one dominates at $z\simeq1$, a measurement of $\langle\cos2\phi\rangle$ at high $z$ can only be interpreted in terms of $h_1^{\perp g}$ once both the CS and the quasi-exclusive modulations are accounted for.}

\section{Conclusions}
\label{sec:conclusions}

Semi-inclusive $\jpsi$ (or more generally vector quarkonium) {lepto}production at low {$p_T$} has been proposed as the gluon analogue of SIDIS for the extraction of gluon TMDs. In this paper, we have examined whether, and where, this is compatible with the large quasi-exclusive signal located at the same small {$p_T$} and large $z$.

After having commented on the different usage of the associated terminology, we have discussed the hadronic tensor in the four relevant factorisation formalisms for such reactions (collinear inclusive, collinear inclusive with a shape function in $z$, TMD inclusive and collinear exclusive) in a common notation. They involve the same bilocal gluon operator on the nucleon side and the same NRQCD production operator on the quarkonium side, but differ in the states between which these are evaluated, and in the position of the final-state cut. The three inclusive formalisms based on NRQCD involve colour-octet states and the hadronic tensor is linear in the gluon density. The exclusive one is quadratic in the gluon GPD and involves the colour-singlet state. The two mechanisms nevertheless probe the gluon at the same momentum fraction, $x\simeq(Q^2+M_\Q^2)/W^2$. Since a colour-octet pair cannot lead to an intact nucleon without additional colour exchange, the exclusive contribution enters the inclusive expansion only at twist four, and is not double counted at leading power.

The four formalisms make different statements about $z$. In the exclusive case, $z$ is fixed by the kinematics, $1-z=|t|/W^2\lesssim10^{-3}$. Both collinear inclusive and TMD inclusive formulae carry a factor $\delta(1-z)$ at leading power, and are silent on how soft radiation spreads the $2\to1$ contribution in $z$, which is however {predicted} by the collinear inclusive formulation with a shape function in $z$. Earlier end-point-resummation studies and our \mgshort$+$\pythia simulation agree on the parametric answer, $1-z\sim v^2$, but its numerical translation, between $z\simeq0.7$ and $z\simeq0.9$, depends on non-perturbative input: the shape-function scale, or the colour-octet mass shift in the Monte Carlo. Since $1-z$ measures the mass of the unobserved system in units of $W^2$, the inclusive formulae can only be compared with data in $z$ bins that exclude the end-point region {$1-z\lesssim\LQCD^2/(Q^2+M_\Q^2)$}. There, the twist expansion breaks down, and the quasi-exclusive channels, i.e., the exclusive and low-mass-dissociative ones, dominate.

On the other hand, the exclusive signal is smeared in $z$ by two effects. Target dissociation into low-mass baryonic states shifts $z$ by $(M_Y^2-M_N^2)/W^2$, which is negligible, while its rate is comparable to the exclusive one. Exclusive $\psip$ production followed by $\psip\to\jpsi\pi\pi$ spreads the $\jpsi$ over $0.72\lesssim z\lesssim0.98$, i.e., over the region expected for the CO contribution. This feed-down is, however, measurable, and can be subtracted or vetoed.

None of the existing measurements isolates the CO contribution at $z>0.9$. The HERA ``inelastic'' analyses stop at $z=0.9$, and the ``elastic'' ones, which are quasi-exclusive, are defined by topology rather than by $z$. The only data set at $z>0.9$ with a cut on the hadronic mass, from H1, shows that about 86\% of the {cross section in $0.9<z<1$ has $M_X<10$~GeV}. Below $z=0.9$, the data leave little, if any, room for a  CO contribution. The sole LDME fit which does not overestimate the HERA data, even when the CS contributions are neglected, is that of BK11~\cite{Butenschoen:2011yh}.

The two mechanisms, {\it semi-inclusive} vs \textit{quasi-exclusive} according to our chosen terminology, can be in principle separated in three ways. First, one can cut on the mass of the unobserved hadronic system, or by a rapidity gap next to the quarkonium: CO semi-inclusive events fill this gap, quasi-exclusive ones do not. With its far-forward detectors, the EIC can also tag the outgoing proton. The issue is that, as we have shown, the CS yield is {compatible} with the existing HERA data~{\cite{H1:1999ujo}} with such a cut on the mass of {the} unobserved hadronic system to reject quasi-exclusive events and such a yield does not admit the same factorisation  in {terms of gluon} TMDs.

Second, one can study the $Q^2$ dependence of the $J/\psi$. Indeed, the exclusive contribution falls by one more power of $Q^2+M_\Q^2$ compared to the {semi-}inclusive CO contributions (and the CS ones). At small $\xB$, this suppression is largely compensated by the growth of the gluon density and we have found that the {semi-}inclusive contribution is not expected to dominate for $Q^2 < 100$ GeV$^2$ which we believe to be about the reach of the EIC.

Third, one can study the polarisation. Indeed the exclusive $\jpsi$ inherits the photon helicity and becomes longitudinally polarised at large $Q^2$ --in agreement with the existing data. On the contrary, the polarisation yield from CO $2\to1$ contribution is expected to vanish at large $Q^2$~\cite{Fleming:1997fq}, while the CS contribution does not conserve $s$-channel helicity~\cite{Baier:1981zz}, so that neither follows the exclusive pattern. However, given that such a measurement can only be carried out with a large statistical sample, thus at mid $Q^2$, we expect it to be vastly dominated by the exclusive signal.

In summary, a gluon TMD extraction from semi-inclusive $\jpsi$ leptoproduction likely requires combining these different ideas:
(i) a  determination of a $z$ range below the end-point region, chosen with an explicit treatment of the soft-radiation smearing, i.e., shape functions differential in both the light-cone and transverse components of the soft momentum;
(ii) a selection on the hadronic final state rather than on $z$ alone allowing to remove the quasi-exclusive contributions,
(iii) a focus {on} data at large enough $Q^2$, yet allowing for {(iv)} the measurement of the yield polarisation. In addition, this should be combined with
{(v)} a subtraction or veto of the exclusive $\psip$ feed-down which {populates} the same $z$ region. Note, however, that all these requirements may not suffice and they would not affect the semi-inclusive CS yield which, despite  being suppressed in $\alpha_s$ and not leading power in $1/p_T$, is compatible {with} the existing HERA data up to large $z$. Therefore, it seems that both these suppressions are not larger than the suppression of the CO LDMEs.

Finally, the $\cos2\phi$ modulation proposed as a probe of linearly polarised gluons is not specific to the CO $2\to1$ process: the CS $2\to2$ process produces $\cos\phi$ and $\cos2\phi$ modulations with unpolarised gluons, which were measured at fixed target~\cite{EuropeanMuon:1982fow,NewMuonNMC:1990trn}. Measured as a function of $z$ and $P_T$, they would complement the polarisation in separating the mechanisms, but their interpretation in terms of $h_1^{\perp g}$ requires the CS contribution to be under control.

\begin{acknowledgements}
~\\

We would like to warmly thank V.~Bertone, D.~Boer, S.~Fleming and J.W.~Qiu for useful discussions.

This project has received funding from the European Union’s Horizon Europe research and innovation programme under the grant agreement No.101292522 (HADRON-2030) in order to contribute to the EU Virtual Accesses NLOAccess.

This project has also received funding from the Agence Nationale de la Recherche (ANR) via the grants ANR-20-CE31-0015 (``PrecisOnium''), and via the IDEX Paris-Saclay ``Investissements d'Avenir" (ANR-11-IDEX-0003-01) through the GLUODYNAMICS project funded by the ``P2IO LabEx (ANR-10-LABX-0038)".
This work was also partly supported by the French CNRS via the IN2P3 projects ``GLUE@NLO" and ``QCDFactorisation@NLO".

CAF is supported by the Marie Sk\l{}odowska-Curie Action (“AutomOnium”), funded by the European
Union under grant agreement No. 101204057.

SFR acknowledges financial support from the fellowship PIF22/219 of the EHU.

The work of CVH is funded by the FWO Odysseus grant G0ASD25N.

The work of C.P.\ and P.T.\ is supported by Fondazione di Sardegna through the project {\it Studies of charmonia and bottomonia to understand quarkonium formation and transverse momentum dependent distributions in both collider and fixed-target modes at the Large Hadron Collider at CERN},
No.~F83C26000350007.

Views and opinions expressed are however those of the author(s) only and do not necessarily reflect those of the European Union or
the European Research Executive Agency (REA). Neither the European Union nor the granting authority can be held responsible for them

\end{acknowledgements}

\appendix
\appendix
\phantomsection
\addcontentsline{toc}{section}{Appendices}
\addtocontents{toc}{\protect\setcounter{tocdepth}{0}}
\section{Fragmentation graphs}\label{sec:fragmentation_graphs}
\begin{figure}[hbt!]
  \centering
  \subfloat[]{\includegraphics[width=0.49\linewidth]{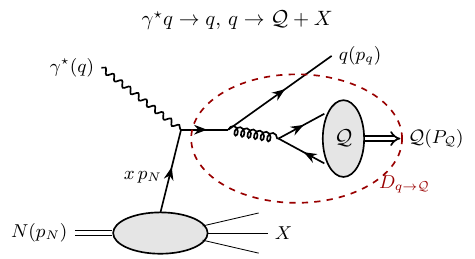}}\hfill
  \subfloat[]{\includegraphics[width=0.49\linewidth]{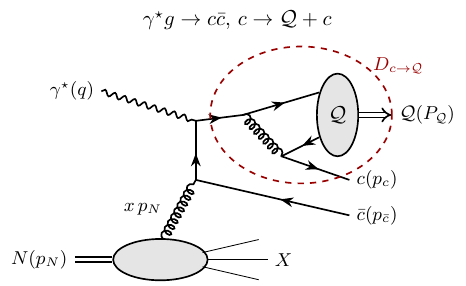}}\\
  \subfloat[]{\includegraphics[width=0.49\linewidth]{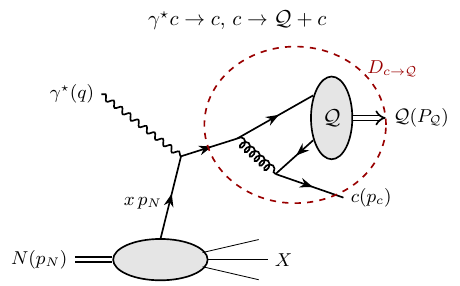}}
  \caption{(Strictly) leading power contribution in $1/Q^2$ from fragmentation: (a) light quark, $q\to\QQ[\threeSone{8}]+q$; charm quark after (b) photon-gluon fusion and (c) photon-charm scattering, $c\to\Q+c$. The dashed ellipses mark the fragmentation functions, analogues of $D_1$ in \cf{fig:sidisvscojpsi}(a). Not considered further in this work (Table~\ref{tab:powercounting}).
  }
  \label{fig:frag}
\end{figure}

Figure~\ref{fig:frag} shows the fragmentation channels that are of leading power in $1/Q^2$ for $Q^2\gg M_\Q^2$ (Sec.~\ref{sec:powercounting}): (a) a light quark struck by the photon fragments into a $Q\bar Q[\threeSone{8}]$ pair through $q\to q\,g^*$, $g^*\to Q\bar Q$; (b) and (c) a charm quark, produced by photon–gluon fusion or struck in the nucleon, fragments into the quarkonium through $c\to\Q+c$. In all three cases, the quarkonium is produced as a light hadron is in SIDIS, through a fragmentation function, $D_{q\to\Q}$ or $D_{c\to\Q}$. Channels (a) and (c) probe the light-quark and charm PDFs and TMDs. Channel (b) probes the gluon ones, as photon–gluon fusion does in light-hadron and open-charm SIDIS.

\section{Terminology table}\label{sec:terminology_table}
Table~\ref{tab:terminology} collects, for each term discussed in Sec.~\ref{sec:terminology}, its meaning in general scattering theory, in the experimental analyses, in GPD studies and in quarkonium phenomenology (CSM, NRQCD and TMD studies), with the references in which each usage is found. The last column gives the corresponding term or definition adopted in this work.
\begin{table*}[h!]
\centering\footnotesize
\renewcommand{\arraystretch}{1.25}
\setlength{\tabcolsep}{4pt}
\begin{tabular}{@{}>{\raggedright}p{1.6cm}>{\raggedright}p{2.4cm}>{\raggedright}p{4.3cm}>{\raggedright}p{1.9cm}>{\raggedright}p{2.6cm}>{\raggedright\arraybackslash}p{2.3cm}@{}}
\toprule
term & scattering theory & experiments & GPD studies & quarkonium phenomenology (CSM, NRQCD, TMD) & this work \\
\midrule
$z\simeq1$, ``elasticity'' & --- & ``elasticity'' (H1~\cite{H1:1996kyo}, NMC~\cite{NewMuonNMC:1990trn}) or ``inelasticity'' (ZEUS~\cite{ZEUS:1997wrc}); ``elastic'' or ``diffractive'' $\equiv z\gtrsim0.95$ at fixed-target energies (EMC~\cite{EuropeanMuon:1982fow}, see Ref.~\cite{Jung:1993cd}) & not used ($t$, $\xi$) & $z=1$ of the $2\to1$ process; cut $z\geq0.9$ proposed~\cite{Bacchetta:2018ivt} & energy fraction; proxy for $M_X^2/W^2$ \\
\midrule[0.2pt]
diffractive & no exchange of quantum numbers, asymptotically; large rapidity gap~\cite{Barone:2002cv,Good:1960ba,Bjorken:1992er} & $z\geq0.95$ (EMC~\cite{EuropeanMuon:1982fow}); ``elastic'' plus proton-dissociative (H1~\cite{H1:1996kyo}); removed by $z<0.9$, a minimum track multiplicity or a minimum forward energy (H1, ZEUS, Table~\ref{tab:data}) & $\gamma^*N\to\Q N$~\cite{Brodsky:1994kf}; class of reactions~\cite{Flett:2021ghh} & low-mass hadronic system~\cite{Jung:1993cd}; events with a rapidity gap~\cite{Fleming:1997fq}; background~\cite{Bacchetta:2018ivt} & only in quotation marks \\
\midrule[0.2pt]
exclusive & complete final state specified~\cite{Barone:2002cv} & $X=p$, term used by ZEUS~\cite{ZEUS:2002wfj,ZEUS:2004yeh} for the ``elastic'' of H1~\cite{H1:1996kyo}; at HERA selected by topology, proton not detected; recoil proton detected only by FTPS~\cite{Denby:1983az} and E401~\cite{Binkley:1981kv} (Sec.~\ref{sec:experiment}) & $\gamma^*N\to\Q N$~\cite{Ivanov:2004vd,Flett:2021ghh} & not discussed~\cite{Mukherjee:2016qxa,Echevarria:2024idp} & $X=N$, part of quasi-exclusive \\
\midrule[0.2pt]
inclusive, semi-inclusive & sum over final states~\cite{Barone:2002cv} & ``inclusive'': no selection on $X$ (H1~\cite{H1:1999ujo}) & --- & ``inclusive''~\cite{Fleming:1997fq,Bacchetta:2018ivt,Echevarria:2024idp}; ``semi-inclusive'', SIDIS~\cite{Mukherjee:2016qxa,Bacchetta:2018ivt,Copeland:2023qed,Echevarria:2024idp} & inclusive: sum over $X$; semi-inclusive: $M_X^2\simeq W^2(1-z)$ \\
\midrule[0.2pt]
elastic, quasi-elastic & final state $=$ initial state; $\gamma N\to VN$ in vector-meson dominance~\cite{Barone:2002cv} & $X=p$, after subtraction of dissociation (H1~\cite{H1:1996kyo,H1:1999ujo,H1:2005dtp,H1:2013okq}, ZEUS~\cite{ZEUS:2002wfj,ZEUS:2004yeh}); ``quasi-elastic'': only decay leptons seen (H1~\cite{H1:1999ujo}); no particle accompanying the $\jpsi$ (FTPS~\cite{Denby:1983az}, NA14~\cite{NA14:1986mdd}) & same as exclusive~\cite{Ivanov:2004vd} & the exclusive channel; beam/target elastic~\cite{Jung:1993cd} & exclusive ($X=N$); quasi-elastic: quasi-exclusive \\
\midrule[0.2pt]
inelastic, dissociative & dissociation is diffractive if the quantum numbers are kept~\cite{Barone:2002cv} & ``inelastic'': $z<0.9$ with a minimum track multiplicity, forward energy or $|\PQT|$ (H1~\cite{H1:1996kyo,H1:2002voc,H1:2002xeb,H1:2010udv}, ZEUS~\cite{ZEUS:1997wrc,ZEUS:2005gxx,ZEUS:2012qog}, NMC~\cite{NewMuonNMC:1990trn}); $z<0.95$ (EMC~\cite{EuropeanMuon:1991pgf}); accompanying particles (NA14~\cite{NA14:1986mdd}), or also an inconsistent recoil (FTPS~\cite{Denby:1983az}); $M_X>10$~GeV (H1~\cite{H1:1999ujo}); ``proton-dissociative'': forward tag, $M_Y<10$~GeV (H1~\cite{H1:2013okq}) & $N\to N^*$ transition GPDs~\cite{Diehl:2003ny,Diehl:2024bmd} & beam/target inelastic~\cite{Jung:1993cd} & semi-inclusive, or quasi-exclusive for low-mass dissociation \\
\midrule[0.2pt]
colour singlet, colour octet & colour-singlet exchange (Pomeron) & --- & $Q\bar Q$ pair in a colour singlet, two-gluon exchange & colour state of the $Q\bar Q$ pair (CS, CO) & as in NRQCD; not used for the exchange with the target \\
\bottomrule
\end{tabular}
\caption{Usage of the terms discussed in the works on which this paper relies and in this work.}
\label{tab:terminology}
\end{table*}

\section{Scaling table}\label{sec:scaling_table}
For each mechanism, Table~\ref{tab:powercounting} lists what follows from the corresponding factorisation formula at leading power: the order in $\alphas$, the velocity scaling of the quarkonium matrix element, the large-$Q^2$ behaviour of $\rmd\sigma_{ep}/\rmd Q^2$, the parton densities involved and the polarisation of the quarkonium at large $Q^2$. The velocity scaling is that of the NRQCD long-distance matrix element (LDME), onto which the shape functions are matched in the perturbative region. The table also gives the behaviour of the fixed-order result at small $\PQT$, for $z\to1$ and for $Q^2\gg M_\Q^2$. In these limits, the fixed-order result is no longer sufficient: logarithms have to be resummed, and the smearing in $\PQT$ and in $z$ requires non-perturbative input.

\begin{table*}[p]
\centering\rotatebox{90}{\begin{minipage}{0.97\textheight}\centering
\centering\footnotesize
\setlength{\tabcolsep}{4pt}
\renewcommand{\arraystretch}{1.05}
\begin{tabular}{@{}>{\raggedright}p{\dimexpr(\linewidth-10\tabcolsep-2\arrayrulewidth)*89/1000\relax}|>{\raggedright}p{\dimexpr(\linewidth-10\tabcolsep-2\arrayrulewidth)*268/1000\relax}>{\raggedright}p{\dimexpr(\linewidth-10\tabcolsep-2\arrayrulewidth)*161/1000\relax}>{\raggedright}p{\dimexpr(\linewidth-10\tabcolsep-2\arrayrulewidth)*163/1000\relax}|>{\raggedright}p{\dimexpr(\linewidth-10\tabcolsep-2\arrayrulewidth)*159/1000\relax}>{\raggedright\arraybackslash}p{\dimexpr(\linewidth-10\tabcolsep-2\arrayrulewidth)*160/1000\relax}@{}}
\toprule
 & \multicolumn{3}{c|}{considered in this work} & \multicolumn{2}{c}{leading power in $\frac{1}{Q^2}$, not considered}\\
\cmidrule(lr){2-4}\cmidrule(l){5-6}
 & colour singlet, $\gamma^*g\to\QQ[\threeSone{1}]+g$ & colour octet, $2\to1$, $\gamma^*g\to\QQ[\oneSzero{8},\threePJ{8}]$ & quasi-exclusive, $\gamma^*N\to\Q N$ & light-quark fragmentation, $\gamma^*q\to q\otimes D_{q\to\Q}$ & charm fragmentation, $\gamma^*g\to c\bar c\otimes D_{c\to\Q}$, $\gamma^*c\to c\otimes D_{c\to\Q}$\\
& Fig.~\ref{fig:sidisvscojpsi}(c) & Fig.~\ref{fig:sidisvscojpsi}(b) & Fig.~\ref{fig:sidisvscojpsi}(d) & Fig.~\ref{fig:frag}(a) & Fig.~\ref{fig:frag}(b,c)\\
\midrule
\multicolumn{6}{@{}l}{\emph{power counting}}\\
$\alphas$ & $\alphas^2(Q)$ & $\alphas(Q)$ & $\alphas^2(Q)$ & $\alphas(M_\Q)$ $\alphas(Q)$ & $\alphas^2(M_\Q)$ $\alphas(Q)$, $\alphas^2(M_\Q)$\\
LDME & $v^0$ & $v^{3,4}$ & $v^0$ & $v^4$ & $v^0$\\
$\rmd\sigma_{ep}/\rmd Q^2$ & $\frac{\alphas^2(Q)}{Q^6}\ln\frac{Q^2}{M_\Q^2}$ & $\frac{\alphas(Q)}{Q^6}$ & $\frac{\alphas^2(Q)}{Q^8}$ & $\frac{\alphas(Q)}{Q^4}$ to $\frac{\alphas^{3/2}(Q)}{\sqrt{\alphas(M_\Q)}\,Q^4}$ & $\frac{\alphas(M_\Q)\,\alphas(Q)}{Q^4}$ to $\frac{\sqrt{\alphas(M_\Q)}\,\alphas^{3/2}(Q)}{Q^4}$\\
parton density & $f_g(x,Q)$ & $f_g(x,Q)$ & $[xf_g(x,Q)]^2$ & $f_q(x,Q)$ & $f_c(x,Q)$\\
$\lambda_\theta$, $Q^2\gg M_\Q^2$ & transverse at small $\PQT$, for $z\lesssim0.8$ & $0$ & $\to-1$ ($\sigma_L$ dominates) & see Ref.~\cite{Copeland:2023qed} & $\simeq+0.05$, nearly unpolarised~\cite{Falk:1993rj,Bertone:2025jex}\\
\midrule
\multicolumn{6}{@{}l}{\emph{fixed order}}\\
$\PQT$ & $\propto\frac{1}{\PQT^2}$ for $(1-z)M_\Q$${}\ll|\PQT|\ll Q$; finite, subleading power as $\PQT\to0$ & $\delta^2(\PQT)$ & $\PQT^2\simeq|t|$, $e^{-B\PQT^2}$ from the GPD & broad, collinear enhancement for $\PQT\ll Q$ & broad, collinear enhancement for $\PQT\ll Q$\\
$z$ & $z\leq1$; $\PQT$-integrated: finite at $z\to1$; $\propto1-z$ only with a $\PQT$ cut & $\delta(1-z)$ & $1-z=\frac{|t|}{W^2+Q^2}\lesssim10^{-3}$ & broad, from the $q\to qg^*$ splitting; $D_{g\to\QQ[\threeSone{8}]}\propto\delta(1-z)$ at $\mu_0\simeq2m_Q$ & broad, $D_{c\to\Q}(z,\mu_0)$ computed in NRQCD\\
logarithms & $\ln\frac{Q^2}{(1-z)^2M_\Q^2}$ from the $\PQT$ integration; $\ln\frac1x$ & $\ln\frac{Q^2}{\PQT^2}$, $\ln(1-z)$ at NLO & $\ln\frac1\xi$; large NLO scale dependence & $\ln\frac{Q^2}{M_\Q^2}$, collinear $q\to qg^*$ & $\ln\frac{Q^2}{m_c^2}$, collinear $g\to c\bar c$, $c\to\Q$\\
\midrule
\multicolumn{6}{@{}l}{\emph{after resummation, evolution, smearing}}\\
$\PQT$ & no TMD factorisation at leading power (subleading as $\PQT\to0$) & TMD $\otimes$ shape function: $|\PQT|\sim\LQCD$, $m_Qv^2$ & no broadening: $\PQT^2\simeq|t|$ is kinematic, evolution acts at fixed $t$; $B$ varies weakly with the scale & TMD factorisation, SIDIS-like & TMD factorisation, SIDIS-like\\
$z$ & endpoint resummation of soft-gluon emission needed~\cite{Kramer:1995nb}, not available; expected to suppress the CS near $z=1$, less than for the CO~\cite{Fleming:2006cd} & shape function in $z$ $\otimes$ jet: $1-z\sim v^2$ & $\psip$ feed-down populates $0.72\lesssim z\lesssim0.98$; target dissociation shifts $z$ by $\lesssim4\times10^{-3}$ & $D_{q\to\Q}(z,Q)$, broad & $D_{c\to\Q}(z,Q)$, softened\\
framework & HEF for the $\ln\frac1x$ terms at NLO (normalisation) & TMD evolution; endpoint resummation & GPD evolution; small-$\xi$ resummation & DGLAP evolution, $q$--$g$ mixing & DGLAP evolution of $D_{c\to\Q}$\\
\bottomrule
\end{tabular}
\caption{Production mechanisms at low $\PQT$ and high $z$: one column per mechanism, rows grouped as power counting, fixed order, and after resummation, evolution or smearing. $\rmd\sigma_{ep}/\rmd Q^2$ at fixed $y$ and $\xB$. The $\threeSone{8}$ fragmentation function is taken before evolution in the fixed-order block. $\alphas(Q)$ stands for $\alphas$ at $\mu^2\simeq Q^2+M_\Q^2$. Fragmentation channels: leading-logarithmic evolution of the fragmentation functions from $\mu_0\simeq M_\Q$ to $Q$, for the Mellin moments $N\simeq\frac{1}{1-z_{\min}}\simeq5$ to $12$ relevant for $z\gtrsim0.8$--$0.92$ ($n_f=4$); $d=\frac{2|P_{qq}(N)|}{\beta_0}\simeq1$ for $N=5$ and $3/2$ for $N=12$, which give the two forms quoted in the table. Charm: $\alphas^2(M_\Q)\,\bigl[\frac{\alphas(Q)}{\alphas(M_\Q)}\bigr]^{d}=\alphas^{2-d}(M_\Q)\,\alphas^{d}(Q)$; $f_c(x,Q)$ resums the $\alphas(Q)\ln\frac{Q^2}{m_c^2}$ of $\gamma^*g\to c\bar c$. Light quarks: $D_{q\to\Q}$ vanishes at $\mu_0$ and is generated by mixing with $D_{g\to\QQ[\threeSone{8}]}\propto\alphas(M_\Q)\,\delta(1-z)$, giving $\alphas^{1-d}(M_\Q)\,\alphas^{d}(Q)\,\bigl\{1-\bigl[\frac{\alphas(Q)}{\alphas(M_\Q)}\bigr]^{d'-d}\bigr\}$ with $d'=\frac{2|P_{gg}(N)|}{\beta_0}\simeq2.2$ to $3.5$; the curly bracket, $1-\bigl[\frac{\alphas(Q)}{\alphas(M_\Q)}\bigr]^{1.2\,\text{to}\,1.9}$, tends to 1 for $Q\gg M_\Q$ and reduces to the fixed-order $\propto\alphas\ln\frac{Q^2}{M_\Q^2}$ for $Q\to M_\Q$.}
\label{tab:powercounting}
\end{minipage}}
\end{table*}

\section{Parametrisation of the nucleon matrix elements}
\label{sec:param}

We recall here how the nucleon matrix elements of Sec.~\ref{sec:factorisation} are parametrised for an unpolarised nucleon, at leading twist.

\paragraph{Collinear PDF} The forward correlator \eqref{eq:MNgen} at $\bT\!=\!\mathbf{0}$, $\MN^{\alpha\beta}(x)\!\equiv\!\MN^{\alpha\beta}(x,\mathbf{0};p_N,p_N)$, defines the gluon PDF,
\begin{equation}
\MN^{\alpha\beta}(x)=-\frac12\,g_\perp^{\alpha\beta}\,xp^+_N f_g(x)\;,
\label{eq:param_pdf}
\end{equation}
with $g^{\alpha\beta}_\perp\equiv g^{\alpha\beta}-n^\alpha\bar n^\beta-\bar n^\alpha n^\beta$. The forward quark correlator defines the quark PDF in the same way, $\MN_q(x)\equiv\MN_q(x,\mathbf{0};p_N,p_N)=2f_q(x)$.

\paragraph{TMDs} The forward correlator at $\bT\neq\mathbf{0}$, $\MN^{\alpha\beta}(x,\bT)\equiv\MN^{\alpha\beta}(x,\bT;p_N,p_N)$, is parametrised by the unpolarised and linearly polarised gluon TMDs, $f_1^g$ and $h_1^{\perp g}$~\cite{Mulders:2000sh}:
\begin{equation}
\begin{aligned}
&\MN^{\alpha\beta}(x,\bT;\mu)\\
&=xp^+_N\!\int\rmd^2\kT\,e^{i\kT\cdot\bT}\;\Big[-\frac{g^{\alpha\beta}_\perp}{2}f_1^g(x,\kT^2;\mu)\\
&\qquad\qquad+\frac{\kT^2}{2M_N^2}\Big(\frac{g^{\alpha\beta}_\perp}{2}+\frac{k^\alpha_\perp k^\beta_\perp}{\kT^2}\Big)h_1^{\perp g}(x,\kT^2;\mu)\Big]\;.
\end{aligned}
\label{eq:param_tmd}
\end{equation}
At tree level, $\int\rmd^2\kT\,f_1^g(x,\kT^2)=f_g(x)$, and the $h_1^{\perp g}$ term, being traceless, does not contribute to the collinear limit.

\begin{sloppypar}
\paragraph{GPDs} The off-forward correlators at $\bT=\mathbf{0}$, $\MN^{\alpha\beta}(x,\xi,t)\equiv\MN^{\alpha\beta}(x,\mathbf{0};p'_N,p_N)$ and $\MN_q(x,\xi,t)$, define the gluon GPD in the convention of Ref.~\cite{Diehl:2003ny} through $-g_{\perp\alpha\beta}\MN^{\alpha\beta}(x,\xi,t)=P^+F^g$, and the quark GPD through $\MN_q=2F^q$. The leading-twist, parton-helicity-averaged GPDs are defined by
\end{sloppypar}
\begin{equation}
\begin{aligned}
F^i_{ss'}={}\frac{1}{2P^+}\,\bar u_{s'}(p'_N)\Big[H^i\,\gamma^+
+E^i\,\frac{i\sigma^{+\alpha}\Delta_\alpha}{2M_N}\Big]u_s(p_N)\;,
\end{aligned}
\label{eq:param_gpd}
\end{equation}
where $i=q,g$, $P=(p_N+p'_N)/2$ and $\Delta=p'_N-p_N$. With no nucleon helicity flip, $H^i$ dominates, as $E^i$ is suppressed by $\mathcal O(\xi^2)$~\cite{Diehl:2003ny}. In the forward limit, $H^g(x,0,0)=x\,f_g(x)$ and $H^q(x,0,0)=f_q(x)$ for $x>0$. This is a property of the operator, not of the observable: the forward point is never reached, since $\xi$ is fixed by the kinematics, \ce{eq:xi}, and $t_{\rm min}\neq0$.

Through the Shuvaev transform~\cite{Shuvaev:1999ce,Shuvaev:1999fm}, $H^g$ can be related to the gluon PDF at small $\xi$. At LO, the imaginary part of the exclusive amplitude is proportional to $H^g(\xi,\xi,t)$, and $H^g(\xi,\xi,0)\simeq R_g\cdot(2\xi)\,f_g(2\xi)$, with $R_g$ the Shuvaev factor. The exclusive cross section is therefore proportional to $|R_g\,x f_g(x)|^2$ at $x=2\xi\simeq(Q^2+M_\Q^2)/W^2$, whereas the semi-inclusive one is linear in $f_g(x)$ at the same $x$.

\paragraph{Common parent} Keeping both $\bT\neq\mathbf{0}$ and $\Delta\neq0$ in the gluon correlator gives the gluon generalised TMD (GTMD), from which all three matrix elements follow as limits. The measured $\PQT$ is conjugate to the operator separation $\bT$ in the TMD case, and to the impact parameter (through $\PQT\simeq-\boldsymbol\Delta_\sT$) in the GPD case. The traceless structure of the gluon correlator corresponds to $h_1^{\perp g}$ in the TMD case, and to the gluon helicity-flip GPDs in the off-forward case.

\section{$2\to1$ kinematics with target-mass corrections}
\label{sec:kin_tmc}

We consider the process, as in Ref.~\cite{Bacchetta:2018ivt}, as a $2\to1$ process with $N(p_N)+\gamma^{*}(q)\to J/\psi(P_{\mathcal{Q}})+X(p_{X})$.
We parameterise the momenta as follows:
\begin{equation}
\begin{aligned}p_N^{\mu} & =p_N^{+}n^{\mu}+\frac{M^{2}_{N}}{2p_N^{+}}\bar{n}^{\mu}\;,\\
q^{\mu} & =-x_N\,p_N^{+}n^{\mu}+\frac{Q^{2}}{2x_N\,p_N^{+}}\bar{n}^{\mu}\;,\\
P^{\mu}_{\mathcal{Q}} & =\frac{x_N\,p_N^{+}M^{2}_{\mathcal{Q}T}}{zQ^{2}\zeta}n^{\mu}+\frac{zQ^{2}\zeta}{2x_N\,p_N^{+}}\bar{n}^{\mu}+P^{\mu}_{\mathcal{Q}T}\;.
\end{aligned}
\label{eq:2_1_momenta}
\end{equation}
In the above, we have introduced the usual variables:
\begin{equation}
x_{B}\equiv\frac{Q^{2}}{2p_N\cdot q}=\frac{Q^{2}}{W^{2}+Q^{2}-M^{2}_{N}}\quad\mathrm{and}\quad z\equiv\frac{p_N\cdot P_{\mathcal{Q}}}{p_N\cdot q}\;,
\end{equation}
where
\begin{equation}
Q^{2}\equiv-q^{2}\quad\mathrm{and}\quad W^{2}\equiv(p_N+q)^{2}\;.
\end{equation}
Mass corrections (the mass $M_{N}$ of the proton, and $M_{\mathcal{Q}}$
of the quarkonium) are parametrised with the help of the combinations:
\begin{equation}
\gamma\equiv\frac{2M_{N}x_{B}}{Q}\quad\mathrm{and}\quad\gamma_{\mathcal{Q}}\equiv\frac{M_{\mathcal{Q}T}}{zQ}\;,
\end{equation}
where $\gamma$ is small, but in contrast to SIDIS $\gamma_{\mathcal{Q}}$
is not. For the moment, we do not perform any expansion. The parameter
$x_N$ in (\ref{eq:2_1_momenta}) is the Nachtmann variable, equal to $x_B$ up to target-mass corrections:
\begin{equation}
\begin{aligned}x_N & \equiv x_{B}\times2\frac{\sqrt{1+\gamma^{2}}-1}{\gamma^{2}}\\
&=x_{B}\times\Big(1-\frac{\gamma^{2}}{4}+\mathcal{O}(\gamma^{4})\Big)\;,\end{aligned}
\end{equation}
and the parameter $\zeta$ is given by:
\begin{equation}
\begin{aligned}\zeta & \equiv\frac{\big(\sqrt{1+\gamma^{2}}-1\big)\Big(1+\sqrt{1-\gamma^{2}\gamma^{2}_{\mathcal{Q}}}\Big)}{\gamma^{2}}\;,\\
 & =1-\frac{1+\gamma^{2}_{\mathcal{Q}}}{4}\gamma^{2}+\mathcal{O}(\gamma^{4})\leq1\;.
\end{aligned}
\end{equation}
The momentum $p^{\mu}_{X}$ of all the final-state hadrons other than the quarkonium is given by:
\begin{equation}
\begin{aligned}p^{\mu}_{X} & =p_N^{\mu}+q^{\mu}-P^{\mu}_{\mathcal{Q}}\;,\\
 & =p_N^{+}\Big((1-x_N)-\frac{x_N M^{2}_{\mathcal{Q}T}}{zQ^{2}\zeta}\Big)n^{\mu}\\
 & +\frac{1}{2p_N^{+}}\Big(M^{2}_{N}+\frac{Q^{2}(1-z\zeta)}{x_N}\Big)\bar{n}^{\mu}-P^{\mu}_{\mathcal{Q}T}\;,
\end{aligned}
\end{equation}
and its invariant mass by:
\begin{equation}
\begin{aligned}M^{2}_{X}\equiv p_X^2 & =\Big((1-x_N)-\frac{x_N M^{2}_{\mathcal{Q}T}}{zQ^{2}\zeta}\Big)\\
 & \times\Big(M^{2}_{N}+\frac{Q^{2}(1-z\zeta)}{x_N}\Big)-\mathbf{P}^{2}_{\mathcal{Q}T}\;.\end{aligned}
\end{equation}
Expanding in the target-mass corrections and solving for $1-z$, we obtain
\begin{equation}
\begin{aligned}
1-z&\simeq\frac{\big(M_X^2-M_N^2\big)+\PQT^2}{W^2-M_N^2-M_{\Q\sT}^2/z}\;,\\
&=\frac{\big(M_X^2-M_N^2\big)+\PQT^2}{W^2}\,\Big[1+\mathcal{O}\Big(\frac{M_{\Q\sT}^2}{z W^2}\Big)\Big]\;.
\end{aligned}
\label{eq:zMX_full}
\end{equation}
In the exclusive limit $M_{X}=M_{N}$, this agrees with the result of Ref.~\cite{Lansberg:2024zap}, and with \ce{eq:zexcl} for $t\simeq-\mathbf{P}^2_{\mathcal{Q}T}$.

\section{The energy fraction $z$ in exclusive production, feed-down and target dissociation}
\label{sec:excl_z}

\subsection{Exclusive and target-dissociative kinematics}

Consider $\gamma^*(q)+N(p_N)\to\Q(P_\Q)+Y(P_Y)$, where $Y$ is the nucleon ($M_Y=M_N$) or a baryonic system of mass $M_Y$, and $t=(p_N-P_Y)^2=(P_\Q-q)^2$. From $M_Y^2=(p_N+q-P_\Q)^2$, together with $2p_N\cdot q=W^2+Q^2-M_N^2$ and $2q\cdot P_\Q=M_\Q^2-Q^2-t$, one finds, exactly,
\begin{equation}
z=1-\frac{M_Y^2-M_N^2-t}{W^2+Q^2-M_N^2}\;.
\label{eq:zY}
\end{equation}
In the exclusive case, $M_Y=M_N$, this is \ce{eq:zexcl}. At large $W$, $z=1+t/W^2+\mathcal{O}(1/W^4)$, which agrees with the exclusive limit of the $2\to1$ kinematics of \ref{sec:kin_tmc} for $t\simeq-\PQT^2$. For a low-mass excitation, such as the $N(1440)$, and $|t|\simeq0.2$~GeV$^2$, $1-z\simeq3.5\times10^{-3}$ at $W=20$~GeV, $1.5\times10^{-3}$ at $W=30$~GeV and $1.4\times10^{-4}$ at $W=100$~GeV.

The skewness of the GPDs, $\xi=-(\Delta\cdot q)/(2P\cdot q)$ with $P=(p_N+p'_N)/2$ and $\Delta=p'_N-p_N$, follows from the same invariants:
\begin{equation}
\xi=\frac{Q^2+M_\Q^2-t}{2(W^2-M_N^2)+Q^2+t-M_\Q^2}\;,
\label{eq:xi}
\end{equation}
so that $2\xi\simeq(Q^2+M_\Q^2)/W^2$ at large $W$. The minimal momentum transfer is $t_{\rm min}=-4\xi^2M_N^2/(1-\xi^2)$, and $t=t_{\rm min}-\boldsymbol{\Delta}_\sT^2(1-\xi^2)^{-1}$, with $\PQT\simeq-\boldsymbol{\Delta}_\sT$ in the frame of \ce{eq:momenta}.

\subsection{Feed-down: two-body decays}

In the decay of a parent state of mass $M_P$ into the observed quarkonium and a massless particle, e.g.\ $\chi_c\to\jpsi\gamma$, the Sudakov decomposition of the momenta in the parent rest frame,
\begin{equation}
\begin{aligned}
P^\mu_P & =\frac{M_P}{\sqrt{2}}\,n^\mu+\frac{M_P}{\sqrt{2}}\,\bar n^\mu\;,\\
P_\psi^\mu & =z\,\frac{M_P}{\sqrt{2}}\,n^\mu+\frac{M_\psi^2+\mathbf{P}_\sT^2}{\sqrt{2}\,z\,M_P}\,\bar n^\mu+P_\sT^\mu\;,
\end{aligned}
\end{equation}
gives, by momentum conservation, $\mathbf{P}_\sT^2=(1-z)(zM_P^2-M_\psi^2)$, hence
\begin{equation}
\frac{M_\psi^2}{M_P^2}\leq z\leq1\;.
\label{eq:zchi}
\end{equation}
For a fast parent, the same bound applies to the ratio of the energy fractions $z$ of the quarkonium and of its parent.

\subsection{Feed-down: $\psip\to\jpsi+X$}

For $\psip\to\jpsi+X$, with $X=\pi\pi$ of invariant mass $M_X$, the $\jpsi$ energy and momentum in the $\psip$ rest frame are
\begin{equation}
\begin{aligned}
E^*_\psi&=\frac{M_{\psi'}^2+M_\psi^2-M_X^2}{2M_{\psi'}}\;,\\
|\mathbf{p}^*_\psi|&=\frac{\lambda^{1/2}(M_{\psi'}^2,M_\psi^2,M_X^2)}{2M_{\psi'}}\;,
\end{aligned}
\end{equation}
with $\lambda$ the K\"all\'en function. Boosting to the nucleon rest frame, where $z=E_\Q/E_{\gamma^*}$,
\begin{equation}
\frac{z_\psi}{z_{\psi'}}=\frac{E^*_\psi+\beta_{\psi'}|\mathbf{p}^*_\psi|\cos\theta^*}{M_{\psi'}}\;,
\end{equation}
where $\theta^*$ is the decay angle in the $\psip$ rest frame with respect to the $\psip$ direction, and $\beta_{\psi'}$ the $\psip$ velocity. For $\beta_{\psi'}\to1$, the extreme values, at $\cos\theta^*=\mp1$, are
\begin{equation}
\frac{z_\psi}{z_{\psi'}}\bigg|_{\rm min,\,max}=\frac{E^*_\psi\mp|\mathbf{p}^*_\psi|}{M_{\psi'}}\;.
\end{equation}
With the PDG masses and $M_X=2m_\pi$, this gives $0.721\leq z_\psi/z_{\psi'}\leq0.979$, i.e.\ \ce{eq:zfeeddown}. Larger $M_X$ narrow this range; for $\psip\to\jpsi\eta$, it is $0.788\leq z_\psi/z_{\psi'}\leq0.896$. For $M_X\to0$, the lower bound reduces to $M_\psi^2/M_{\psi'}^2$, \ce{eq:zchi}.

The distribution within these bounds is governed by the distribution in $\cos\theta^*$ and by the $M_{\pi\pi}$ spectrum.

Unlike target dissociation, \ce{eq:zY}, this smearing is not suppressed by $1/W^2$. In an ideal detector, these events do not contribute to the exclusive peak. With a finite resolution in $z$, the upper tail of this distribution can migrate into the peak region. Conversely, the bulk of it lies in the region $1-z\sim v^2$ of the semi-inclusive colour-octet contribution.

\begin{figure}
    \centering
    \includegraphics[width=1\linewidth]{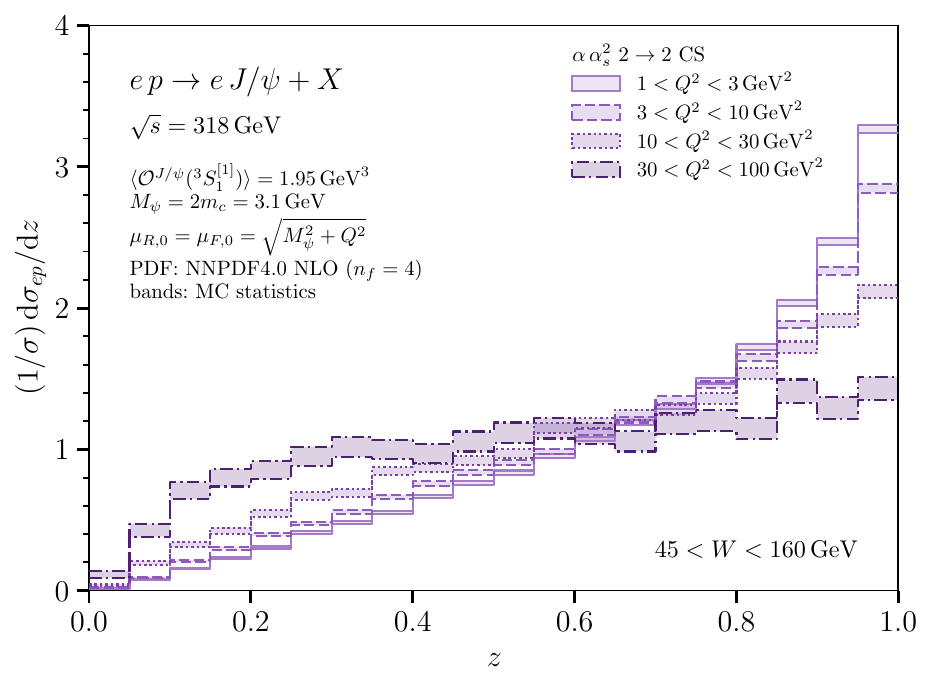}
    \caption{Normalised $z$ distribution of $J/\psi$ electroproduction through the colour-singlet channel at leading order at $\sqrt{s} = 318~\rm{GeV}$, with $45 < W<160~\rm{GeV}$, in four bins of $Q^2$. Each curve is normalised to unit area over $0 < z < 1$ (bins of width 0.05). The events are parton-level \texttt{MadGraph5\_aMC@NLO} events without parton shower, with $M_\psi = 2m_c = 3.1$~GeV and $\alpha_s$ taken from the same set. The bands show the Monte Carlo statistical uncertainty ($\pm 1\sigma$); scale variations are not included.}
    \label{fig:cs_lo_endpoint}
\end{figure}

\section{Dependence of the $Q^2$ comparison on the $z$ cut}
\label{app:zcut}

{The comparison of \cf{fig:Q2distribution_HERA} uses $z>0.9$ for the semi-inclusive $2\to1$ CO and $2\to2$ CS contributions. \cf{fig:Q2_zcuts} shows the same comparison with $z>0.7$, $0.8$ and $0.95$, all other settings being unchanged (Sec.~\ref{sec:q2_comparison}). The exclusive prediction and the HERA data do not depend on the cut, since exclusive production sits at $z\simeq1$.}

\begin{figure}[!hbt]
  \centering
  \includegraphics[width=0.5\textwidth]{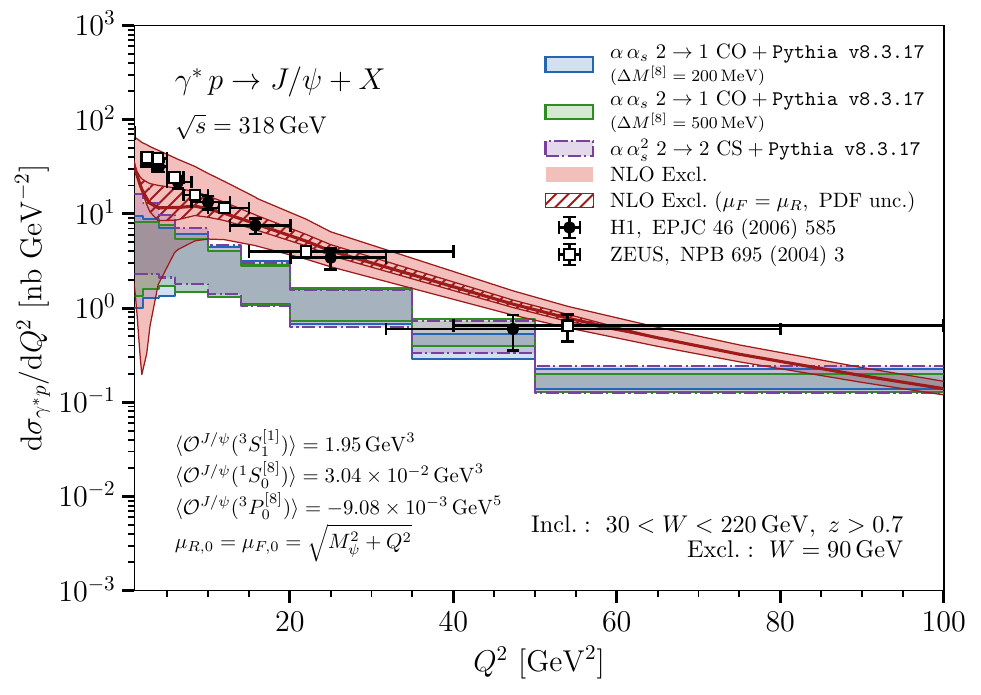}\\
  \includegraphics[width=0.5\textwidth]{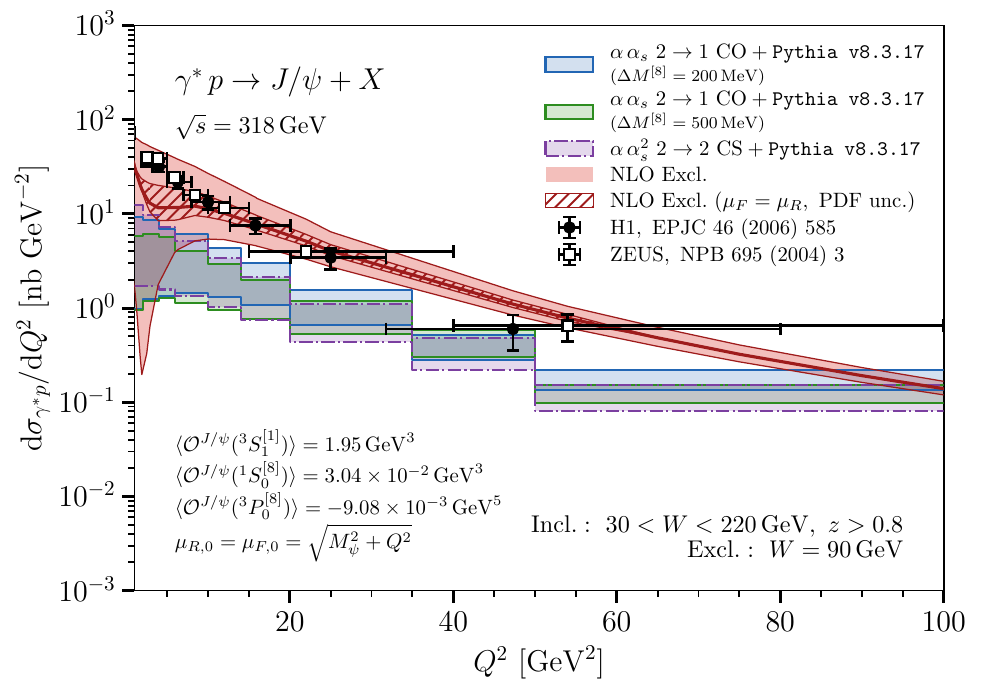}\\
  \includegraphics[width=0.5\textwidth]{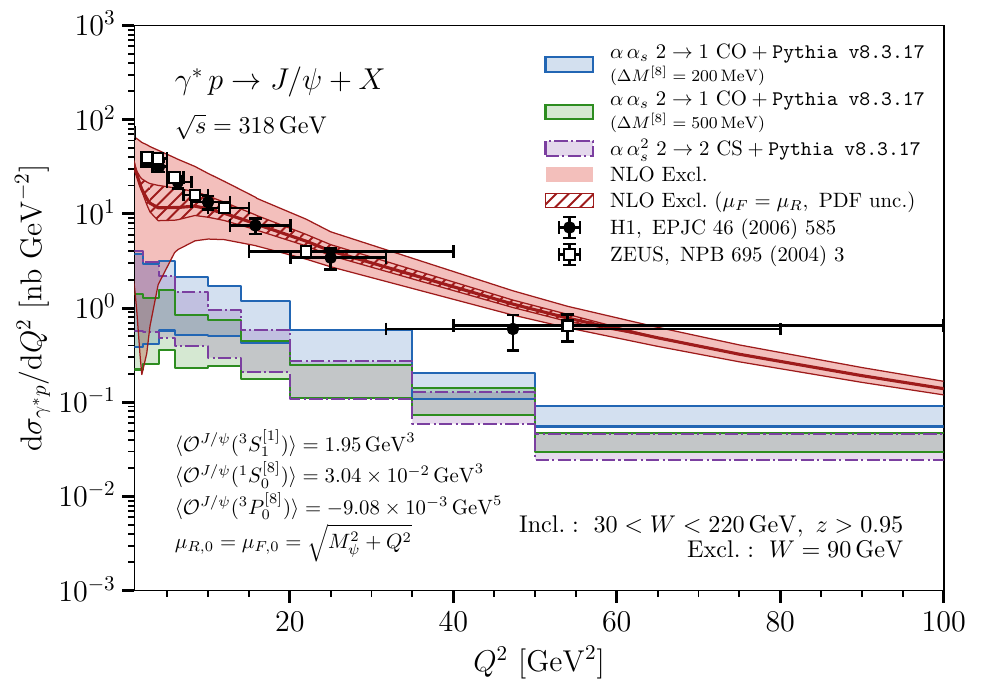}
  \caption{{As \cf{fig:Q2distribution_HERA}, with the semi-inclusive $2\to1$ CO and $2\to2$ CS contributions restricted to $z>0.7$ (top), $z>0.8$ (middle) and $z>0.95$ (bottom).}}
  \label{fig:Q2_zcuts}
\end{figure}

{Four features emerge. First, for $z>0.7$ and $z>0.8$, the two values of the CO mass shift give nearly the same result: the smearing of the $2\to1$ yield below $z=1$ discussed in Sec.~\ref{sec:z_mc} remains above these cuts, which thus retain essentially the whole $2\to1$ contribution. For $z>0.95$, instead, the $2\to1$ yield depends on $\Delta M^{[8]}$. It is smaller by a factor of about 2--3 for $\Delta M^{[8]}=500$~MeV than for $200$~MeV, since a larger shift moves more events below the cut. The $z>0.9$ result of \cf{fig:Q2distribution_HERA} lies between these two situations.
Moreover, as the z cut decreases, the contribution of CS relative to CO increases, since the z range over which CS dominates becomes wider.}

{Second, the CS contribution is of the same size as the CO one for every cut. For $z>0.7$, the two bands nearly coincide over the whole $Q^2$ range. For $z>0.8$, the CS contribution is slightly larger than the CO one at low $Q^2$ and slightly smaller above $Q^2\simeq50$~GeV$^2$. For $z>0.95$, it lies between the two CO predictions, close to the one with $\Delta M^{[8]}=500$~MeV. Tightening the cut from $z>0.7$ to $z>0.95$ reduces the CS contribution by about one order of magnitude, as expected from its support over $1-z=\mathcal{O}(1)$ (Sec.~\ref{sec:q2_semi}). Tightening the cut on $z$ therefore does not suppress the CS contribution relative to the CO one: for all the cuts considered, the semi-inclusive sample contains CO and CS contributions of similar size. Near $z=1$, the CS prediction is subject to the LO limitations discussed in Sec.~\ref{sec:q2_semi}.}

{Third, at $Q^2$ of a few GeV$^2$, where the cross section is concentrated, each semi-inclusive contribution lies about one order of magnitude below the exclusive one for $z>0.7$, within its large scale uncertainty, and up to two orders of magnitude below it for $z>0.95$.}

{Fourth, the gap narrows as $Q^2$ grows, as expected from the different twists and from the lifting of the LDME cancellation (Sec.~\ref{sec:q2_semi}). For $z>0.7$ and $z>0.8$, each semi-inclusive contribution is within a factor of about 2 of the exclusive one in the bin $50<Q^2<100$~GeV$^2$, and their sum reaches it towards $Q^2\simeq100$~GeV$^2$. For $z>0.95$, the semi-inclusive contributions remain several times below the exclusive one. Whatever the cut, the crossover thus lies at $Q^2\gtrsim100$~GeV$^2$, at the edge of the HERA range, where the rates are small (Table~\ref{tab:EIC_events} for the EIC).}

{In conclusion, a cut on $z$, however tight, leaves a sample dominated by quasi-exclusive production at the $Q^2$ where the cross section is concentrated.
This demonstrates that a cut on $M_X$, as implemented in the semi-inclusive predictions (Sec.~\ref{sec:experiment}), is needed to remove the quasi-exclusive signal.}

\bibliographystyle{utphys}
\bibliography{reference}

\end{document}